\documentclass[aps,prl,reprint,superscriptaddress,longbibliography,floatfix]{revtex4-2}
\usepackage[T1]{fontenc}
\usepackage[utf8]{inputenc}
\usepackage{textcomp}
\usepackage{newtxtext}
\usepackage{amsmath,amsthm}
\usepackage{newtxmath}
\ifdefined\pdfglyphtounicode
  \InputIfFileExists{glyphtounicode-cmr.tex}{}{}
  \InputIfFileExists{glyphtounicode-ntx.tex}{}{}
\fi
\usepackage[stretch=20,shrink=20]{microtype}
\DeclareMicrotypeSet{newtxtext}{encoding=T1,family=ntxtlf}
\UseMicrotypeSet{newtxtext}
\usepackage{graphicx,tikz}
\newcommand{\Dcat}{\mathsf D}
\newcommand{\RHom}{\mathbf R\!\operatorname{Hom}}
\newcommand{\Code}{\mathcal C}
\newcommand{\Prof}{\mathscr E}
\DeclareMathSizes{9.2}{9.2}{6}{5}
\usetikzlibrary{arrows.meta,cd}
\definecolor{ink}{HTML}{183449}
\definecolor{blueink}{HTML}{245C85}
\definecolor{teal}{HTML}{146556}
\definecolor{rust}{HTML}{993E2C}
\definecolor{muted}{HTML}{425667}
\definecolor{rulegray}{HTML}{B7C8D2}
\usepackage[hypertexnames=false,colorlinks=true,linkcolor=blue,citecolor=blue,urlcolor=blue]{hyperref}
\hypersetup{pdftitle={When Do Topological Z-N CSS Codes Decompose into Toric Codes?},pdfauthor={Hao Song}}
\newtheorem{theorem}{Theorem}
\newtheorem{proposition}{Proposition}
\newtheorem{lemma}{Lemma}
\newtheorem{corollary}{Corollary}

\DeclareMathOperator{\Tor}{Tor}
\DeclareMathOperator{\im}{im}
\DeclareMathOperator{\coker}{coker}
\DeclareMathOperator{\Ext}{Ext}
\DeclareMathOperator{\Hom}{Hom}
\newcommand{\Z}{\mathbb Z}
\newcommand{\Rprim}{R_{\mathrm{prim}}} % Native ring before grouping cells.
\newcommand{\F}{\mathscr F}
\newcommand{\TC}{\operatorname{TC}}
\newcommand{\GSD}{\operatorname{GSD}}
\begin{document}
% All references are typeset inline, with no external BibTeX database.
\makeatletter
\let\auto@bib@innerbib\@empty
\makeatother
% Keep the Letter out of the supplemental table of contents.
\let\FullSavedContentsLine\addcontentsline
\renewcommand{\addcontentsline}[3]{}

% =======================================================================
% LETTER
% =======================================================================
\title{When Do Topological \texorpdfstring{$\mathbb Z_N$}{Z-N} CSS Codes Decompose into Toric Codes?}
\author{Hao Song}
\email{songhao@itp.ac.cn}
\affiliation{Institute of Theoretical Physics, Chinese Academy of Sciences,
Beijing 100190, China}
\date{December 31, 2026}
\begin{abstract}
Under what conditions can a finite-depth local unitary (FDLU) circuit convert a
translation-invariant topological Calderbank--Shor--Steane (CSS) code on
cyclic $\Z_N$ qudits into decoupled toric codes?
We prove that whenever a stable decomposition exists, one can
be chosen in which all circuit rounds and all toric factors
preserve translations after a common finite coarse graining.
Neither the original circuit nor the toric factors need be
periodic. Such a decomposition exists if and only if every
excitation layer in one Pauli sector is finite.
A prescribed unit cell admits a translation-preserving
decomposition precisely when its translations fix every
excitation type and the integral excitation profile in one
sector splits. We test this condition by comparing logical
groups on two tori. Once translations fix all excitation types,
we also determine the minimum universal cell volume for every $N$.
More generally, matching integral profiles in one sector suffice
for stable translation-invariant FDLU equivalence via on-site
basis permutations and local modular additions.
Yet the converse fails: a translation-preserving FDLU connects
two six-dimensional qubit codes whose integral profiles differ
even when both sectors are combined.
\end{abstract}
\maketitle
\pdfbookmark[0]{Letter}{letter}

\textit{Introduction.}---%
To what extent are toric codes~\cite{kitaev2003,dennis2002}
the building blocks of topological order in
Calderbank--Shor--Steane (CSS)
codes~\cite{calderbankshor1996,steane1996}?
A familiar example is color-code
unfolding~\cite{bombin2006,kubica2015,aloshious2018}.
In two dimensions, toric codes underlie broad classes
of stabilizer codes~\cite{bombin2012,bombin2014,haah2021}.
For translation-invariant topological qubit CSS codes,
retaining only translations that fix every anyon type
suffices for decomposition~\cite{wang2026}, while anyon
permutations can cause finite-size frustration~\cite{chen2025}.
When does such a decomposition exist in higher
dimensions~\cite{watson2015,bombin2007} and for cyclic
$\Z_N$ qudits of arbitrary $N$?
We address this question through finite-depth local
unitaries (FDLUs)~\cite{aguadovidal2008,chenguwen2010}
with product-state ancillas.
How much translation symmetry can a decomposition preserve?
Can abandoning periodicity altogether make one possible?

Our approach builds on the excitation profiles introduced
in Ref.~\cite{song2026}, which record how excitations fuse,
transform under translations, and couple across dimensions.
Under a finite-resolution hypothesis, these profiles
classify topological CSS codes on cyclic prime-power qudits
up to stable translation-invariant CSS-preserving Clifford
equivalence~\cite[Sec.~VIII]{song2026}.
Li and Williamson established toric equivalence for
certain length-$D$ complexes~\cite{liwilliamson2026}.
For prime qudits, He \emph{et al.}~\cite{he2026} obtained
an exact Clifford decomposition criterion, explicit
circuits, and optimal coarse graining for up to two
nonzero excitation layers.
Related results extend to non-Abelian lattice
symmetries~\cite{essery2026}.

Composite dimensions introduce two difficulties.
First, relations among stabilizer checks can themselves
obey relations indefinitely, violating the finite-resolution
hypothesis. Even a one-dimensional $\Z_{p^2}$ CSS chain
with a vanishing excitation profile can require non-Clifford
gates to disentangle~\cite[App.~F]{song2026}.
Second, regrouping ancillary and data qudits into larger
registers can remove couplings between excitation layers
while preserving the layers themselves.

We overcome these difficulties using non-Clifford digit
rotations and an \emph{integral} excitation profile.
Matching integral profiles in one sector suffice for
stable translation-preserving FDLU equivalence, although
we disprove the converse in six dimensions.
In concurrent work, Wickenden \emph{et al.}~\cite{wickenden2026}
obtained a complete classification by fusion theories
under CSS equivalence, which allows type-preserving
Clifford circuits, CSS product-state ancillas, and qudit
padding. They also established the sufficiency of full
mobility for toric decomposition after coarse graining.

We prove that full mobility is necessary even when
neither the circuit nor the toric factors are periodic.
Consequently, whenever a stable toric decomposition
exists, a periodic one exists after finite coarse graining.
We characterize the admissible cells by a two-torus test
and determine the minimum universal cell volume for every $N$.

Cell shape can matter more than volume.
For a three-dimensional four-level ($\Z_4$) code with ground-state
degeneracy $64$ on every rectangular torus,
a $2\times1\times1$ cell admits a cell-preserving decomposition,
whereas a $1\times4\times4$ cell fails despite being
eight times as large. The obstruction is visible in
the logical operators: a logical sheet can square
to a winding line.

\emph{Setup.}
The input is a translation-invariant CSS code on $\Z^D$.
Each primitive cell carries finitely many cyclic $N$-level
qudits and a finite set of check generators of bounded range.
Write $\Lambda\cong\Z^D$ for the
chosen cell translations and use the rings
\begin{equation}
 \underbrace{R=\Z_N[\Lambda]}_{\text{native}},\qquad
 \underbrace{S=\Z[\Lambda]}_{\text{integral}}.
\end{equation}
Here $S_n=S/nS=\Z_n[\Lambda]$ and $R=S_N$ ($R_\Lambda$ in Ref.~\cite{song2026}).
Laurent maps $\varphi_X,\varphi_Z$ over $R$ give phase-free checks~\cite{hostens2005,haah2013}.
The bar inverts translations and $\dagger$ also transposes. A CSS code is \emph{topological} if, on the infinite lattice,
\begin{equation}
 \im\varphi_X=\ker\varphi_Z^\dagger,\qquad
 \im\varphi_Z=\ker\varphi_X^\dagger .
 \label{eq:exactness}
\end{equation}
Local exactness rules out nontrivial finitely supported logical
Paulis. The commuting checks have a unique common $+1$
state, the vacuum. No finite-resolution hypothesis is needed.

\emph{Stable FDLU equivalence.}
Both systems live on the same physical lattice $\Z^D$.
We may add pure product-state ancillas to match local dimensions.
Even after stabilization, the Hilbert space of every bounded
region is finite dimensional.
An FDLU has depth $\ell<\infty$,
\begin{equation}
 U=U_\ell\cdots U_1,\qquad
 U_j=\bigotimes_{x\in\Lambda}U_{j,x}.
\end{equation}
Gates in each round act on disjoint registers. Each $U_{j,x}$
acts within a common physical radius $r_0<\infty$ of cell $x$.

Write $\Code\sim_{\mathrm{st}}\Code'$ if an FDLU $U$ maps the
stabilized vacuum of $\Code$ to that of $\Code'$; equivalently,
\begin{equation}
 \langle UsU^\dagger\rangle_{\Code'}=1
 \quad\text{for every check }s\text{ of }\Code,
 \label{eq:equivalence}
\end{equation}
where $\langle\cdot\rangle_{\Code'}$ is the expectation on the
$\Code'$ vacuum and $s$ includes all translates and ancilla checks
[Supplemental Material (SM)~\cite{supp}, Sec.~\ref{sm:vacuum}].
Each $UsU^\dagger$ is local but need not be Pauli.

Stable FDLUs preserve intrinsic topological
order~\cite{chenguwen2010}. For translation-symmetry-enriched
topological order~\cite{wen2003,essinhermele2013,songhermele2015}, we
fix the cell and write $\Code\sim_{\mathrm{st},\Lambda}\Code'$ when
ancilla states and $O\mapsto UOU^\dagger$ preserve $\Lambda$ (rounds
$U_j$ need not). We call $U$ \emph{$\Lambda$-invariant} if each
$U_{j,x}$ is the translate of $U_{j,0}$ by $x$, implying the existence
of a $\Lambda$-invariant local unitary evolution.

% 1. Excitation profiles and equivalence circuits
\textit{From excitation profiles to equivalence circuits.}---%
For $\sigma=X,Z$, let $M_\sigma=\coker\varphi_\sigma$.
In the computational basis, an $X$ check adds a column of $\varphi_X$.
Thus $M_X$ records local shifts modulo $X$ checks.
The \emph{native excitation profile} over $R$ is~\cite{song2026}
\begin{equation}
 \Prof_\sigma(\Code):=\tau_{\ge1}\RHom_R(\overline{M_\sigma},R).
 \label{eq:profile}
\end{equation}
It records the excitation layers $E_\sigma^j=H^j(\Prof_\sigma)$~\cite{rubayang2024}
and how they are glued together. Such gluing can make a
logical sheet square to a line. We write $\simeq_T$ for
isomorphism in the derived category of $T$-modules.

When both $X$-check cokernels have finite free resolutions,
a stable Clifford circuit connects codes with matching $X$
profiles~\cite[Sec.~VIII]{song2026}.
We add ancillas to end an infinite hierarchy of $X$-check
relations without changing the register size or native profile.
The Chinese remainder theorem decouples the code and its profile
on site into coprime prime-power factors $p^m$ (SM, Sec.~\ref{sec:join}):
for $m=1$ a finite free resolution already exists, whereas for
$m\ge2$ torsion such as $S_4/(2)$ has an infinite $2$-periodic
resolution (SM, Sec.~\ref{sec:alg-step}).

We identify $\mathbb C^{p^m}$ with $(\mathbb C^p)^{\otimes m}$ via the base-$p$
representation
\begin{equation}
 z=(z_{m-1}\cdots z_0)_p,\qquad
 |z\rangle=|z_{m-1},\ldots,z_0\rangle.
 \label{eq:base-p-digits}
\end{equation}
The cyclic shift $X=X_{p^m}$ adds one with carries, whereas
$X_p^{(i)}$ increments only $z_i$ modulo $p$, so $X^{p^i}=X_p^{(i)}$
holds only for the most significant digit $i=m-1$.

\begin{proposition}[Finite-resolution enlargement]
\label{prop:enlargement}
Let $\Code_0$ be a topological CSS code on $\Z_{p^m}$ qudits,
$m\ge2$. Fix $\sigma\in\{X,Z\}$. There is a finite sequence
$\Code_0,\ldots,\Code_s$ of such codes linked by stable
$\Lambda$-invariant FDLUs. Each step preserves the profile,
\begin{equation}
 \Prof_\sigma(\Code_i)\simeq_R\Prof_\sigma(\Code_{i-1}),
 \quad 1\le i\le s .
 \label{eq:step-profile-letter}
\end{equation}
Write $M_i=M_\sigma(\Code_i)$. The final cokernel $M_s$
has a finite free resolution over $R=S_{p^m}$.
\end{proposition}

% One ancilla coupling, then the two paths to the common stabilized code.
\begin{figure}[t]
\centering
\resizebox{\columnwidth}{!}{%
\begin{tikzpicture}[x=1pt,y=1pt,inner sep=0pt,outer sep=0pt,
  text=ink,font=\fontsize{9.2}{11}\selectfont,>=Stealth,
  heading/.style={anchor=west,font=\fontsize{10}{12}\selectfont\bfseries},
  code/.style={draw=muted!65,fill=muted!4,rounded corners=2pt,
    minimum width=29pt,minimum height=19pt},
  rotation/.style={draw=blueink,fill=blueink!6,text=blueink,
    minimum width=29pt,minimum height=18pt},
  addition/.style={draw=teal,fill=teal!6,text=teal,
    minimum width=32pt,minimum height=18pt}]
\path[use as bounding box] (0,0) rectangle (246,166);
\node[heading] at (1,158) {(a) One enlargement step $U_c$};
\node[anchor=west] at (1,136) {Data};
\node[anchor=west] at (1,107) {Ancilla};
\node at (39,136) {$v$};
\node at (39,107) {$z$};
\draw[ink,semithick] (46,136)--(183,136);
\draw[ink,semithick] (46,107)--(183,107);
\node[rotation] at (67,107) {$U_\rho$};
\node[rotation] at (162,107) {$U_\rho^\dagger$};
\draw[teal,thick] (114.5,107)--(114.5,136);
\fill[teal] (114.5,107) circle (2.1pt);
\node[anchor=south,text=blueink] at (97,110) {$\rho(z)$};
\node[addition] at (114.5,136) {$A_{-c}$};
\node[anchor=west] at (189,136) {$v'=v-c\,\rho(z)$};
\node[anchor=west] at (189,107) {$z$};
\draw[rulegray,line width=.55pt] (1,89)--(245,89);
\node[heading] at (1,78) {(b) Equivalence at fixed register size $p^m$};
\node[code] (C) at (16,54) {$\Code$};
\node[code] (D) at (16,12) {$\Code'$};
\node[code,draw=blueink!70,fill=blueink!5] (Cs) at (116,54) {$\Code_s$};
\node[code,draw=blueink!70,fill=blueink!5] (Csp) at (116,12) {$\Code'_{s'}$};
\node[text=muted,font=\small] at (116,33) {finite free resolutions};
\node[code,draw=teal,fill=teal!6,minimum width=32pt] (L) at (229,33) {$\Code_L$};
\draw[->,blueink,semithick] (C.east)--node[above=2.5pt]{couple $s$ ancillas}(Cs.west);
\draw[->,blueink,semithick] (D.east)--node[above=2.5pt]{couple $s'$ ancillas}(Csp.west);
\draw[->,teal,semithick] (Cs.east)--node[above=2.5pt,sloped]{Clifford additions}(L.170);
\draw[->,teal,semithick] (Csp.east)--node[below=2.5pt,sloped]{Clifford additions}(L.190);
\end{tikzpicture}}
\caption{(a) $U_c$ couples one fresh ancilla per cell
[Eq.~\eqref{eq:gate-letter}]. For $m\ge2$, the digit rotations (blue)
are non-Clifford. $A_{-c}$ (green) takes one Clifford round per term
of $c$. (b) Repeating (a) gives $X$-check cokernels with finite free
resolutions. If the native profiles match, follow the upper path to
$\Code_L$ and the lower path in reverse.}
\label{fig:circuit}
\end{figure}
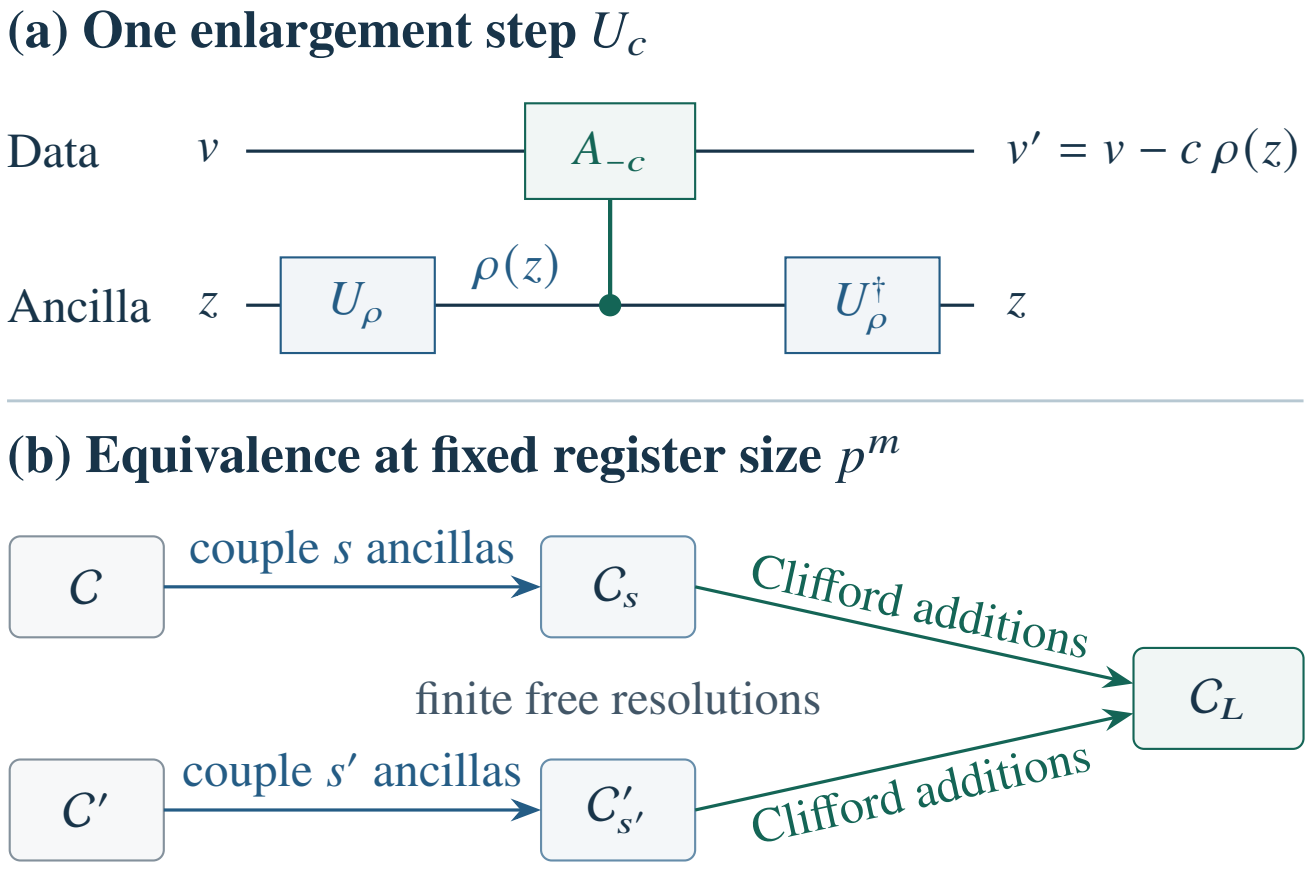

\begin{proof}
It suffices to consider $\sigma=X$. Applying SM Lemma~\ref{lem:finite-chain}
(a purely algebraic result for any finitely generated $R$-module) to
\mbox{$M_0=M_X(\Code_0)$} gives a finite chain
\begin{equation}
 M_0\subset M_1\subset\cdots\subset M_s,\qquad
 M_{i+1}/M_i\cong S_p,
 \label{eq:filtration-letter}
\end{equation}
where $M_s$ has a finite free $R$-resolution.
Since $M_{i+1}/M_i\cong S_p$ and $\Ext^j_R(S_p,R)=0$ for $j>0$,
each inclusion preserves $\Prof_X$ (SM, Lemma~\ref{lem:extension-checks}).

Given $\Code_i$ with $M_X(\Code_i)\cong M_i$,
choose $w\in M_{i+1}$ lifting $1\in S_p=R/pR$, and let $c$ be a column vector
over $R$ whose class $[c]\in M_X(\Code_i)$ corresponds to $pw\in M_i$.
We construct $\Code_{i+1}$ in two stages, changing $\varphi_X$ as
\begin{equation}
 \varphi_{i,X}
 \xrightarrow{\;\text{add }|\Omega\rangle\;}
 \underbrace{\begin{pmatrix}\varphi_{i,X}&0\\0&p\end{pmatrix}}_
 {\displaystyle\varphi_{i,X}\oplus p}
 \xrightarrow{\;U_c\;}
 \underbrace{\begin{pmatrix}\varphi_{i,X}&-c\\0&p\end{pmatrix}}_
 {\displaystyle\varphi_{i+1,X}}.
 \label{eq:extension-letter}
\end{equation}
First, add a $p^m$-level ancilla per cell in
$|\Omega\rangle=|+,\ldots,+,0\rangle$, uniquely fixed by
$X_{\mathrm a}^p$ and $Z_{\mathrm a}^{p^{m-1}}$. Second, apply the
$\Lambda$-invariant FDLU [Fig.~\ref{fig:circuit}(a)]
\begin{equation}
 U_c=U_\rho^\dagger A_{-c}U_\rho,\qquad
 U_\rho=\bigotimes\nolimits_{x\in\Lambda}U_{\rho,x},
 \label{eq:gate-letter}
\end{equation}
where $U_{\rho,x}|z\rangle=|\rho(z)\rangle$ rotates the ancilla digits
at cell $x$ by $\rho(z)=(z_0 z_{m-1}\cdots z_1)_p$, and
$A_{-c}|v,z\rangle=|v-cz,z\rangle$ shifts the computational-basis state
$v$ of $\Code_i$ (Clifford generalized CNOTs).
Sending $[(u,b)]\mapsto[u]+bw$ identifies
$M_X(\Code_{i+1})\cong M_{i+1}$, and SM Lemma~\ref{lem:extension-checks}
supplies local $Z$ checks making $\Code_{i+1}$ topological.

For Eq.~\eqref{eq:equivalence}, $U_c$ commutes with all old $X$
checks, while conjugating $X_{\mathrm a}^p$ shifts the ancilla by $p$
and the data by $-c[\rho(z+p)-\rho(z)]$. Here $\rho(z+p)-\rho(z)$ equals
$1$, or $1-p^{m-1}$ when the upper $m-1$ digits of $z$ wrap to zero,
confirming that $U_\rho$ is non-Clifford. Hence
\begin{equation}
 U_c X_{\mathrm a}^p U_c^\dagger
 = X_{\mathrm d}^{-c}X_{\mathrm a}^p\Bigl[
   \underbrace{I-\Pi_{\mathrm{wrap}}}_{\text{no wrap}}
   +\underbrace{X_{\mathrm d}^{p^{m-1}c}\Pi_{\mathrm{wrap}}}_{\text{wrap}}
 \Bigr],
 \label{eq:wrap-letter}
\end{equation}
where $\Pi_{\mathrm{wrap}}=(|p-1\rangle\langle p-1|)^{\otimes(m-1)}\otimes I_p$
selects wrapping inputs and $X_{\mathrm d}^{-c}$ shifts the data by $-c$.
Since \mbox{$p^{m-1}[c]=p^mw=0$}, the extra data shift is an old
$X$ stabilizer; on the common $+1$ eigenspace of the old $X$ checks,
the bracket collapses to $I$, leaving $X_{\mathrm d}^{-c}X_{\mathrm a}^p$
[Eq.~\eqref{eq:extension-letter}].
Similarly, $U_c$ maps the $Z$-check constraints of $\Code_i$ and the
ancillas onto those of $\Code_{i+1}$, realizing
Eq.~\eqref{eq:equivalence} (SM, Lemma~\ref{lem:carry-circuit}).
Iterating gives $\Code_s$ (see SM Sec.~\ref{sec:checks} for a
four-level toric example); for $\sigma=Z$, exchange the checks and
work in the $X$ basis.
\end{proof}

\begin{corollary}[Native-profile sufficiency]
\label{cor:native}
For topological CSS codes on $\Z_N$ qudits at the same
cell and either choice \mbox{$\sigma=X$ or $Z$},
\begin{equation}
 \Prof_\sigma(\Code)\simeq_R\Prof_\sigma(\Code')
 \ \Longrightarrow\
 \Code\sim_{\mathrm{st},\Lambda}\Code'.
 \label{eq:native-sufficiency}
\end{equation}
A $\Lambda$-invariant FDLU of on-site basis permutations and
local modular additions suffices. On every compatible torus it
transports the \emph{sector projectors} $\Pi_X$ and $\Pi_Z$
separately, each imposing all checks of its type.
\end{corollary}

\begin{proof}
For each prime-power factor $p^m$, apply
Proposition~\ref{prop:enlargement} to both codes if $m\ge2$ and take
$s=s'=0$ if $m=1$. The cokernels $M_s$ and $M'_{s'}$ now have
finite free resolutions and matching profiles.

The application of Yoshino's theorem~\cite{yoshino1993} in
Ref.~\cite[Sec.~VIII]{song2026} identifies them up to free summands. Local additions bring both
codes to a common code $\Code_L$ [Fig.~\ref{fig:circuit}(b)]. Reverse the second
circuit and recombine the factors. Each stage transports $\Pi_X$
and $\Pi_Z$ separately. For each monomial in a matrix entry, all
translated additions act on disjoint pairs, forming one
$\Lambda$-invariant round.
For $\sigma=Z$, exchange the checks and work in the $X$ basis
(SM, Sec.~\ref{sec:proof}).
\end{proof}

Allowing non-Clifford gates, Corollary~\ref{cor:native}
removes the finite-resolution hypothesis for Clifford circuits in
Ref.~\cite{song2026}.

Stable FDLU equivalence is not tied to a fixed Pauli structure or
register size. To compare different sizes, or enlarge registers at
fixed $\Lambda$, append a $|0\rangle_{n_2}$ ancilla to each
$n_1$-level qudit and join them on site via
$J(|x\rangle_{n_1}|y\rangle_{n_2})=|x \cdot n_2+y\rangle_N$ with
$N=n_1 \cdot n_2$ ($0\le x<n_1$, $0\le y<n_2$).
Setting $y=0$ gives the embedding~\cite{gkp2001,wickenden2026}
\begin{equation}
 V:\quad
 \underbrace{|x\rangle_{n_1}}_{\text{data}}
 \longrightarrow
 \underbrace{|x\rangle_{n_1}|0\rangle_{n_2}}_{\text{data + ancilla}}
 \xrightarrow{\ J\ }
 \underbrace{|x\cdot n_2\rangle_{N}\rlap{.}}_{\text{enlarged register}}
 \label{eq:embedding}
\end{equation}
The new check $Z_N^{\,n_1}$ fixes $y=0$, while shifts and phase checks
obey $X_N^{\,n_2}V=V X_{n_1}$ and $Z_N V=V Z_{n_1}$.

For $n_2=p$, the relation $X_N^p V=V X_{n_1}$ expresses each old
generator of $M_X$ as $p$ times a new one, as in Proposition~\ref{prop:enlargement}. For any $n_2$,
the embedded code $\widehat\Code$ satisfies
$\Prof_\sigma(\widehat\Code)\simeq_{S_N}\Prof_\sigma(\Code)$,
with $S_N$ acting on the right via reduction
$S_N\twoheadrightarrow S_{n_1}$ (SM, Sec.~\ref{sec:embedding-profile}).
Viewing the profile over the larger ring $S_N$ keeps the layers
and their translation action, but can remove gluing.

Since every $S_N$ is a quotient of $S=\Z[\Lambda]$, restriction
of scalars along \mbox{$S\twoheadrightarrow S_{n_1}$} defines the
\emph{integral excitation profile}
\begin{equation}
 \F_\sigma(\Code):=\operatorname{Res}_S\Prof_\sigma(\Code).
 \label{eq:integralprofile}
\end{equation}
Up to regrading, it represents the $\sigma$-sector fusion
theory~\cite{shirley2026,wickenden2026}. Because
$S\twoheadrightarrow S_{n_1}$ factors through every $S_N$ with
$n_1\mid N$, agreement at a common size implies agreement over $S$.
Conversely, an explicit finite register size always suffices.

\begin{proposition}[Finite coefficient witness]
\label{prop:witness}
Let $\Code,\Code'$ be topological CSS codes on the lattice
$\Lambda$ with $\Z_{N_1}$ and $\Z_{N_2}$ qudits, and set
$L=\operatorname{lcm}(N_1,N_2)$. For any multiple $N$ of $L$, let $S_N$
act via $S_N\twoheadrightarrow S_{N_1}$ and
$S_N\twoheadrightarrow S_{N_2}$. For $\sigma\in\{X,Z\}$,
\begin{alignat}{2}
 &\F_\sigma(\Code)\simeq_S\F_\sigma(\Code')\notag\\
 \iff &\Prof_\sigma(\Code)\simeq_{S_N}\Prof_\sigma(\Code')
     &\quad&\text{for some }N\text{ with }L\mid N
 \label{eq:witness-letter}\\
 \iff &\Prof_\sigma(\Code)\simeq_{S_N}\Prof_\sigma(\Code')
     &&\text{for all }N\text{ with }N_1 N_2\mid N.\notag
\end{alignat}
\end{proposition}

Proposition~\ref{prop:witness} (proved in SM
Sec.~\ref{sec:coefficient}) lets us embed two codes with matching
integral profiles to the common size $N=N_1 N_2$ and apply
Corollary~\ref{cor:native}. Taking $N=L$ can fail: in SM
Sec.~\ref{sm:finite-coefficient-witness}, a four-level code ($N_1=4$)
and a qubit toric pair ($N_2=2$) share integral profiles,
yet their profiles disagree over $S_4$ and first match over $S_8$.

\begin{theorem}[Integral-profile sufficiency]
\label{thm:integral}
Let $\Code,\Code'$ be topological CSS codes on $\Z^D$ with
$\Z_{N_1}$ and $\Z_{N_2}$ qudits and a common choice of cell $\Lambda$.
For either choice $\sigma=X$ or $Z$,
\begin{equation}
 \F_\sigma(\Code)\simeq_S\F_\sigma(\Code')
 \ \Longrightarrow\
 \Code\sim_{\mathrm{st},\Lambda}\Code'.
 \label{eq:sufficiency}
\end{equation}
Again, a $\Lambda$-invariant FDLU of on-site basis permutations
and local modular additions suffices, transporting $\Pi_X$ and
$\Pi_Z$ separately on every compatible torus.
\end{theorem}

\begin{proof}
Set $N=N_1 N_2$ and embed $\Code$ and $\Code'$ into $N$-level
registers via Eq.~\eqref{eq:embedding}. Their native profiles now match
over $S_N$ by Proposition~\ref{prop:witness}, so
Corollary~\ref{cor:native} supplies the circuit. Split the output
registers back with $J^\dagger$. The on-site permutations match both
sector projectors and repeat identically in every cell
(SM, Sec.~\ref{sec:integral-proof}).
\end{proof}

Theorem~\ref{thm:integral} holds for finite or infinite
$|E_\sigma^j|$ (excitation types).
Wickenden \emph{et al.}~\cite{wickenden2026} showed that
$\F_X$ completely characterizes a more restrictive CSS equivalence
generated by layerwise type-preserving Clifford circuits, CSS product-state
ancillas, and $X$- or $Z$-padding. For general
translation-preserving FDLUs, integral-profile isomorphism is
sufficient but not necessary: in our six-dimensional
\emph{Toffoli-twisted pair} of qubit CSS codes $(\Code_0,\Code_1)$
(SM, Prop.~\ref{sm:e:counterexample}), an ancilla-free circuit
transports $\Pi_X$ and $\Pi_Z$ separately yet changes
$\Prof_X\oplus\Prof_Z$ and even $\F_X\oplus\F_Z$. However,
remarkably, $\F_\sigma$ gives a necessary and sufficient condition for
toric decomposition.

% 2. Toric decomposition
\textit{Toric decomposition.}---%
For $D\ge2$ and $1\le j<D$, let $\TC_j(A)$ be the untwisted toric code
with a finite abelian group $A$ on oriented $j$-cells
of the cubical lattice $\Lambda$~\cite{vranafarkas2019}.
Its integral $X$ profile is $A[-j]$ (SM, Sec.~\ref{sm:b:torictarget}).
Cell $\Lambda$ decomposes $\Code$ if
$\Code\sim_{\mathrm{st},\Lambda}\mathcal T$ for a possibly empty
toric stack on $\Lambda$.

To test $\Lambda$ without constructing a circuit, define for any
finite-index period lattice $\Gamma\subseteq\Lambda$ the periodic
logical $Z$ group
\begin{equation}
 G(\Gamma)=\ker((\varphi_X^\dagger)_{\Gamma})/\im((\varphi_Z)_{\Gamma}),
 \label{eq:logical-letter}
\end{equation}
whose order is the ground-state degeneracy (GSD) and whose cyclic
factors record the orders of logical operators.

\begin{theorem}[Fixed-cell decomposition]
\label{thm:recognition}
For a topological CSS code $\Code$, choose $\sigma=X$ or $Z$.
Suppose all layers $E_\sigma^j$ are finite and
$\Lambda$ acts trivially on each.
A stable toric decomposition $\Code\sim_{\mathrm{st},\Lambda}\mathcal T$
exists if and only if $\F_\sigma$ splits,
\begin{equation}
 \F_\sigma(\Code)\simeq_S
 \bigoplus_{j=1}^{D-1}E_\sigma^j[-j].
 \label{eq:splitting}
\end{equation}
Equivalently, the logical groups on two tori agree,
\begin{equation}
 G(\Lambda)\cong G(N\Lambda).
 \label{eq:twotoritest}
\end{equation}
When these conditions hold, a $\Lambda$-invariant FDLU suffices.
\end{theorem}

\begin{proof}[Proof sketch]
Take $\sigma=X$ and write $E^j=E_X^j$.
Local exactness restricts the nonzero layers to $1\le j<D$
(SM, Sec.~\ref{sm:b:torictarget}).
If Eq.~\eqref{eq:splitting} holds, $\mathcal T_E=\bigotimes_j\TC_j(E^j)$
has the integral $X$ profile of Eq.~\eqref{eq:splitting}; embedding
every cyclic factor into $\Z_N$ via Eq.~\eqref{eq:embedding} turns
$\mathcal T_E$ into a single $\Z_N$ code (trivial if all $E^j=0$), so
Theorem~\ref{thm:integral} gives a $\Lambda$-invariant FDLU from
$\Code$ to $\mathcal T_E$.

Conversely, suppose $\Code\sim_{\mathrm{st},\Lambda}\mathcal T$
(only the full circuit need preserve $\Lambda$). Although a non-Clifford
FDLU need not preserve $\F_X$ on the infinite lattice, locality and
$\Lambda$-symmetry transfer Eq.~\eqref{eq:equivalence} to every
sufficiently large torus $r\Lambda$, mapping the full ground space onto
that of $\mathcal T$ (SM, Sec.~\ref{sm:vacuum}). Enlarging supports by a
bounded distance, the torus unitary and its inverse identify the logical
algebras on coordinate slabs~\cite{haah2016}; slab intersections and
translation characters on complementary cycles recover
$G\oplus\widehat G$ (with character group $\widehat G$)
and hence $G$, forcing $G(r\Lambda)$ to stay constant for all large $r$
(SM, Sec.~\ref{sm:b:slabs}). When $N\mid r$, restriction to $r\Lambda$
eliminates all gluing (SM, Sec.~\ref{sm:c:restriction}), giving the
split logical group $W=\bigoplus_{j=1}^{D-1}(E^j)^{\oplus\binom Dj}$. For
$r$ coprime to $N$, however, the first nonzero gluing acquires an
invertible power of $r$ on a coordinate cycle and strictly lowers either
$|G(r\Lambda)|$ or a prime-power torsion count relative to $W$
(SM, Secs.~\ref{sm:a:logicalgroup}--\ref{em:periods}). Matching $W$ at
large coprime $r$ thus forces Eq.~\eqref{eq:splitting}, which conversely
yields $G(r\Lambda)\cong W$ for all $r\ge1$; hence testing $r=1$ against
$r=N$ suffices.
\end{proof}

Equation~\eqref{eq:twotoritest} compares one cell with $N$ cells
along each axis without constructing any circuit; under the
regularity assumptions of SM, Sec.~\ref{sm:gapped-cell},
Eq.~\eqref{eq:splitting} remains necessary along a uniformly gapped path
of $\Lambda$-invariant finite-range Hamiltonians to a toric stack on
$\Lambda$. Both the trivial $\Lambda$-action and the toric target in
Theorem~\ref{thm:recognition} are essential: if $\Lambda$ permutes
finite layers nontrivially, $G(r\Lambda)$ varies with $r$ and rules out
$\Lambda$-preserving decomposition (SM, Sec.~\ref{em:periods}), while
our Toffoli-twisted pair has identical finite layers fixed by $\Lambda$
yet changes the nonsplit gluing.

For prime $N=p$ (including qubits, $N=2$), by contrast,
non-Clifford gates give no advantage for toric decomposition:
under the hypotheses of Theorem~\ref{thm:recognition},
$\Code\sim_{\mathrm{st},\Lambda}\mathcal T$ holds if and only if the
native profile $\Prof_\sigma$ splits over $\mathbb F_p[\Lambda]$
(SM, Sec.~\ref{sm:gapped-cell}), equivalently
$\log_p\GSD(\Lambda)=\sum_{j=1}^{D-1}\binom{D}{j}\dim_{\mathbb F_p}E_\sigma^j$,
where a $\Lambda$-invariant CSS-preserving Clifford FDLU
suffices~\cite{he2026}. For $N=4$, the code in
SM, Sec.~\ref{sm:finite-coefficient-witness}, has a nonsplit native
profile yet unfolds into two qubit toric codes at its primitive cell;
under the cyclic $\Z_4$ embedding~\eqref{eq:embedding}, no stable
$\Lambda$-preserving $\Z_4$-Clifford circuit can realize this
decomposition, even mixing sectors.

\begin{figure}[t]
 \centering
 \resizebox{\columnwidth}{!}{%
\begin{tikzpicture}[x=1pt,y=1pt,inner sep=0pt,outer sep=0pt,
                    text=ink,font=\fontsize{9.2}{11}\selectfont,
                    heading/.style={anchor=west,font=\fontsize{10}{12}\selectfont\bfseries}]
% Use one lattice-unit scale for every block, in both panels.
\newcommand{\blockcell}[6]{%
 \begin{scope}[shift={(#1,#2)}]
 \begin{scope}[x={(10pt,0pt)},y={(5pt,3.9pt)},z={(0pt,10pt)},
     shift={(-#3/2,-#4/2,-#5/2)},draw=#6,line width=.56pt,line join=round]
   \fill[#6!6] (0,0,0)--(#3,0,0)--(#3,0,#5)--(0,0,#5)--cycle;
   \fill[#6!19] (#3,0,0)--(#3,#4,0)--(#3,#4,#5)--(#3,0,#5)--cycle;
   \fill[#6!11] (0,0,#5)--(#3,0,#5)--(#3,#4,#5)--(0,#4,#5)--cycle;
   \foreach \i in {0,...,#3}
     \draw[#6] (\i,0,0)--(\i,0,#5)--(\i,#4,#5);
   \foreach \j in {0,...,#4}
     \draw[#6] (0,\j,#5)--(#3,\j,#5)--(#3,\j,0);
   \foreach \k in {0,...,#5}
     \draw[#6] (0,0,\k)--(#3,0,\k)--(#3,#4,\k);
   \draw[#6,line width=.88pt] (0,0,0)--(#3,0,0)--(#3,#4,0)
     --(#3,#4,#5)--(0,#4,#5)--(0,0,#5)--cycle;
 \end{scope}
 \end{scope}}
\path[use as bounding box] (0,0) rectangle (246,276);
\node[heading] at (1,268) {(a) Minimum universal cells for $D=3$};
\foreach \x/\n/\a/\b/\c/\vol in {38/2/1/2/2/4,120/4/2/2/2/8,202/8/2/4/4/32}{
 \node at (\x,252) {$N=\n$};
 \blockcell{\x}{217}{\a}{\b}{\c}{blueink}
 \node at (\x,181) {$\a\times\b\times\c$};
 \node[text=blueink] at (\x,168) {$V_{\rm univ}=\vol$};
}
\draw[rulegray,line width=.55pt] (1,157)--(245,157);
\node[heading] at (1,146) {(b) Same degeneracy, different logical groups};
% Keep the axes and both data columns aligned with the three columns in (a).
\blockcell{120}{108}{1}{4}{4}{rust}
\blockcell{202}{108}{2}{1}{1}{teal}
\begin{scope}[shift={(25,98)},>=Stealth]
 \draw[->,ink,line width=.93pt] (0,0)--(25,0) node[right=3pt] {$1$};
 \draw[->,muted,line width=.74pt] (0,0)--(13.5,10.5) node[above right=1.8pt] {$2$};
 \draw[->,muted,line width=.74pt] (0,0)--(0,21) node[above=2pt] {$3$};
\end{scope}
\begin{scope}[every node/.append style={anchor=base}]
\node at (38,69) {Cell $\Lambda$};
\node at (120,69) {$1\times 4\times 4$};
\node at (202,69) {$2\times 1\times 1$};
\draw[rulegray,line width=.45pt] (1,64)--(245,64);
\node at (38,52) {$G(\Lambda)$};
\node at (38,37) {$G(4\Lambda)$};
\node at (38,21) {GSD};
\node[text=rust] at (120,52) {$\Z_2^{\oplus 2}\oplus\Z_4^{\oplus 2}$};
\node[text=teal] at (202,52) {$\Z_2^{\oplus 6}$};
\foreach \x in {120,202}{
 \node at (\x,37) {$\Z_2^{\oplus 6}$};
 \node at (\x,21) {$64$};
}
\draw[rulegray,line width=.45pt] (1,16)--(245,16);
\node at (38,4) {Result};
\node[text=rust,font=\fontsize{9.2}{11}\selectfont\bfseries] at (120,4) {obstructed};
\node[text=teal,font=\fontsize{9.2}{11}\selectfont\bfseries] at (202,4) {decomposes};
\end{scope}
\end{tikzpicture}%
}
\caption{(a) Minimum-volume universal cells (Theorem~\ref{thm:universal}).
(b) Two cells for the same $\Z_4$ code. Only the smaller cell has
isomorphic logical $Z$ groups on the two tori [Eq.~\eqref{eq:twotoritest}].}
\label{fig:cells}
\end{figure}

Theorem~\ref{thm:recognition} tests a prescribed cell.
What if neither the circuit nor its target has a period?
A \emph{toric decomposition} is a stable FDLU equivalence
to a possibly empty stack
\begin{equation}
 \Code\sim_{\mathrm{st}}\mathcal T,\quad
 \mathcal T=\bigotimes_{i\in I}\TC_{j_i}(\mathcal K_i;\Z_{N_i}).
\end{equation}
Each factor uses its own straight triangulation or cubical
grid $\mathcal K_i$ of $\mathbb R^D$, with qudits on $j_i$-cells,
$1\le j_i<D$ (SM, Sec.~\ref{sm:finite-stack}). We allow infinitely
many factors but require finitely many qudits per bounded region.

\begin{theorem}[Periodic toric decompositions suffice]
\label{thm:periodic}
Let $\Code$ be a translation-invariant topological CSS code on
$\Z^D$, \mbox{$D\ge2$}. Suppose $\Code$ admits a stable toric
decomposition with no symmetry requirement on the circuit
or the toric factors.

\noindent(i) Every such decomposition has only finitely many
nontrivial $D$-dimensional toric factors.

\noindent(ii) For some finite-index sublattice $\Lambda\subseteq\Z^D$,
$\Code\sim_{\mathrm{st},\Lambda}\mathcal T'$ with all factors on $\Lambda$
and a $\Lambda$-invariant FDLU.
\end{theorem}

\begin{proof}[Proof sketch]
An elementary toric $Z$ check has expectation one, yet every
nonempty proper subproduct has expectation zero; since local exactness
of $\Code$ and circuit locality force expectations to factorize at large
separations, its faces cannot split far apart. With at most $2D$
faces per check, this uniformly bounds all cell diameters, so one ball
about the origin contains a qudit from every factor, proving (i)
(SM, Sec.~\ref{sm:finite-stack}). Local additions then move all factors
onto the unit lattice while the full circuit may stay aperiodic (SM, Lemma~\ref{lem:change-toric-grid}).

For any region $B$, let $\Pi$ project onto states satisfying the
checks in $B$ and a fixed buffer, and count linearly independent
$\Pi O\Pi$ with $O$ supported in $B$. In a three-dimensional stack of
two-dimensional toric codes on horizontal planes, each plane contributes
a loop around the walls of a square tube whose hole outruns the buffer,
so the count grows with tube height. For the finite stack
of $D$-dimensional codes, by contrast, this count is uniformly
bounded on unions of at most $2D$ boxes, and locality plus
Eq.~\eqref{eq:equivalence} transfers the bound to $\Code$ at the cost of
a fixed buffer increase (SM, Sec.~\ref{sm:periodic-transport}). Forming
a shell of $2D$ boxes around a cube bounds the distinct
boundary-cycle characters induced by excitation types deep inside
independently of cube size, forcing every excitation layer of $\Code$
to be finite
(SM, Sec.~\ref{sm:periodic-count}, Lemma~\ref{lem:finite-invariant}).

Some finite-index $\Lambda_0\subseteq\Z^D$ thus fixes every
excitation type. Restricting to $N\Lambda_0$ kills all gluing
(SM, Theorem~\ref{sm:c:upper-bound}), and Theorem~\ref{thm:recognition}
gives a new stack and $(N\Lambda_0)$-invariant circuit.
\end{proof}

Consequently, a stable toric decomposition exists exactly
when every layer in one sector is finite. This is equivalent to
\emph{full mobility}~\cite[Cor.~6.12]{shirley2026}. Each excitation
type in that sector can then move a nonzero distance along each
axis without changing type (SM, Sec.~\ref{sm:existence}).
The sufficiency of full mobility was established in
Ref.~\cite[Theorem~6.5]{wickenden2026}; here we prove its
necessity without assuming periodicity of the circuit or toric
factors.

% 3. Optimal universal coarse graining
\textit{Optimal universal coarse graining.}---%
Once cell translations fix every type, take their lattice
as $\Z^D$. Any finite-index $\Lambda\subseteq\Z^D$ (including skew cells) has
side lengths $d_1\mid\cdots\mid d_D$ in a suitable basis of $\Z^D$
(its Smith factors), with relative volume
$[\Z^D:\Lambda]=d_1\cdots d_D$ and $S=\Z[\Lambda]$ in
Eq.~\eqref{eq:splitting}.

The proof of Theorem~\ref{thm:periodic} gives a single cell,
$N\Z^D$, that works for \emph{every} such code (with
code-dependent circuit and target); call such a cell \emph{universal}.
How small can a universal cell be?
In two dimensions $\Z^2$ suffices as there is at most one layer.

\begin{theorem}[Optimal universal coarse graining]
\label{thm:universal}
Let $N=p^m$ and $D\ge3$. Set
$(h,k)=(p^{(m-1)/2},p^{(m+1)/2})$ for odd $m$ and
$(p^{m/2},p^{m/2})$ for even $m$. A cell $\Lambda\subseteq\Z^D$ with
Smith factors $d_1\mid\cdots\mid d_D$ is universal for the codes
satisfying the hypotheses of Theorem~\ref{thm:recognition} on $\Z^D$ if
and only if
\begin{equation}
 h\mid d_1,\qquad k\mid d_2 .
 \label{eq:cellcriterion}
\end{equation}
Consequently, the unique minimum-volume Smith factors are
$(h,k,\ldots,k)$, with minimum universal cell volume
\begin{equation}
 V_{\rm univ}(p^m,D)=hk^{D-1}=
 \begin{cases}
  p^{D(m+1)/2-1}, & m\text{ odd},\\
  p^{Dm/2}, & m\text{ even}.
 \end{cases}
 \label{eq:universalvolume}
\end{equation}
\end{theorem}

Thus one side of the minimal cell is shorter by a factor of $p$
for odd $m$, whereas for even $m$ the cubic sublattice $p^{m/2}\Z^D$ is
unique: prime $N=p$ gives volume $p^{D-1}$, and $N=8$ at $D=3$ gives
$2\times4\times4=32$ cells in place of $8^3=512$
[Fig.~\ref{fig:cells}(a)]. For general $N$, universality holds if and
only if Eq.~\eqref{eq:cellcriterion} holds at every prime power
$p^m\parallel N$, multiplying the optimal Smith factors and volume prime
by prime,
\begin{equation}
 V_{\rm univ}(N,D)=\prod_{p^m\parallel N}V_{\rm univ}(p^m,D),
 \label{eq:universalvolume-general}
\end{equation}
where $p^m\parallel N$ ($m\ge1$) means $p^m\mid N$ and $p^{m+1}\nmid N$.

\begin{proof}[Proof sketch]
At each prime power $p^m\parallel N$, since $d_1\mid d_2$ and
$hk=p^m$, Eq.~\eqref{eq:cellcriterion} is equivalent to
$p^m\mid d_1d_2$ and $h\mid d_1$: indeed, $p^m\mid d_1d_2$ implies
$p^m\mid d_2^2$ and hence $k\mid d_i$ for all $i\ge2$, while
$h\mid d_1$ and $k\mid d_2$ multiply to $p^m\mid d_1d_2$.
For the upper bound, a coupling along two independent directions
acquires a factor $d_i d_j$ under restriction, made divisible by $p^m$
by $p^m\mid d_1d_2$, while a coupling between layers of smaller
cyclic order can involve one direction ($d_i$) and is handled by
$h\mid d_1$; the restriction bound (SM, Sec.~\ref{sm:c:restriction})
controls products of couplings through intermediate layers as well,
so $\F_X$ splits for every code and
Theorem~\ref{thm:recognition} supplies the circuit.

Conversely, necessity of $p^m\mid d_1d_2$ already forces the volume bound and optimal factors.
Consider a two-layer code with $E^1=E^2=\Z_{p^m}$ in the Smith basis
(SM, Sec.~\ref{sm:d:free-witness}), where a unit sheet in directions 1
and 2 contributes one unit of charge per plaquette. For a sheet
carrying label $b\in\Z_{p^m}$, vanishing total charge requires
\begin{equation}
 r^2d_1d_2\,b=0\pmod{p^m}.
 \label{eq:sheet-charge}
\end{equation}
At multiples of $p^m$ every $b$ is allowed, whereas at periods coprime
to $p$ fewer labels survive unless $p^m\mid d_1d_2$, changing the GSD
and ruling out $\Lambda$-preserving toric decomposition.
This already forces $k\mid d_i$ ($i\ge2$) and
$hk^{D-1}=p^m k^{D-2}\mid d_1\cdots d_D=[\Z^D:\Lambda]$, with equality
forcing $d_i=k$ ($i\ge3$), then $d_2=k$ and $d_1=h$;
$h\mid d_1$ is established at fixed GSD even for larger cells in
SM Sec.~\ref{sm:d:constant-gsd}.
\end{proof}

Finally, for the four-level code in the Introduction
($E^1=E^2=\Z_2$; SM, Sec.~\ref{sm:d:constant-gsd}), $2\times1\times1$
gives $G(r\Lambda)\cong\Z_2^{\oplus6}$ for all $r$, whereas
$1\times4\times4$ gives $\Z_2^{\oplus2}\oplus\Z_4^{\oplus2}$ for odd $r$
and $\Z_2^{\oplus6}$ for even $r$ at fixed $\GSD=64$
[Fig.~\ref{fig:cells}(b)]. By Theorem~\ref{thm:recognition},
$2\times1\times1$ unfolds into $\TC_1(\Z_2)\otimes\TC_2(\Z_2)$ while
$1\times4\times4$ fails Eq.~\eqref{eq:twotoritest} ($r=1$ versus $r=4$).
Neither cell is universal (both have $d_1=1$): Theorem~\ref{thm:universal}
requires $2\mid d_1$ for $N=4$, giving minimal universal cell $2\times2\times2$.

% Outlook
\textit{Outlook.}---%
Our Toffoli-twisted pair (SM, Sec.~\ref{sm:scope}) shows that a
translation-preserving FDLU can change how excitation layers are
glued together, even in the total integral profile $\F_X\oplus\F_Z$.
Yet for codes with finite excitation layers fixed pointwise by
$\Lambda$, Theorem~\ref{thm:recognition} implies that stable
$\Lambda$-preserving FDLUs cannot turn a nonsplit integral profile
into a split one. Which other features of the gluing are protected
by translation symmetry?

Without a symmetry requirement on the circuit, isomorphic finite
excitation layers in one sector suffice for stable FDLU equivalence.
Indeed, a suitable common finite coarse graining removes all gluing
(SM, Sec.~\ref{sm:existence}), making the integral profiles
isomorphic, so Theorem~\ref{thm:integral} applies.

We find, however, that constructions similar to our Toffoli-twisted
pair yield topological CSS codes with infinite excitation layers
whose total integral profiles remain inequivalent under every
finite coarse graining, even though a translation-preserving FDLU
connects them. When some excitation layers are infinite,
can any feature of the gluing distinguish intrinsic topological
orders?

% Note added
\textit{Note added.}---%
While we were completing this manuscript, Wickenden
\emph{et al.}~\cite{wickenden2026} classified
translation-invariant CSS codes by fusion theories
under CSS equivalence. Their classification implies
the circuit-existence result of Theorem~\ref{thm:integral},
which we obtained independently, and the sufficiency
direction of Theorem~\ref{thm:recognition}.
Our proof uses non-Clifford digit rotations to overcome
the finite-resolution hypothesis of
Ref.~\cite[Sec.~VIII]{song2026}.

\begin{acknowledgments}
This work is supported by the National Natural Science Foundation of China
(Grants No.~12522502, No.~12474145, and No.~12447101) and the Strategic
Priority Research Program of the Chinese Academy of Sciences (Grant
No.~XDB1680200).
\end{acknowledgments}

% =======================================================================
% REFERENCES
% =======================================================================

% =======================================================================
% SUPPLEMENTAL MATERIAL
% =======================================================================
\onecolumngrid
\clearpage
\let\addcontentsline\FullSavedContentsLine
\setcounter{section}{0}
\setcounter{equation}{0}
\setcounter{theorem}{0}
\setcounter{lemma}{0}
\setcounter{proposition}{0}
\setcounter{corollary}{0}
\setcounter{figure}{0}
\setcounter{table}{0}
\renewcommand{\thetheorem}{S\arabic{theorem}}
\renewcommand{\thelemma}{S\arabic{lemma}}
\renewcommand{\theproposition}{S\arabic{proposition}}
\renewcommand{\thecorollary}{S\arabic{corollary}}
\renewcommand{\theequation}{S\arabic{equation}}
\renewcommand{\thesection}{\Alph{section}}
\renewcommand{\thesubsection}{\thesection.\arabic{subsection}}
% The displayed subsection number already contains the section letter.
\makeatletter
\let\p@subsection\@empty
\makeatother
\setcounter{secnumdepth}{2}
\setcounter{tocdepth}{2}

\pdfbookmark[0]{Supplemental Material}{supplement}
\thispagestyle{titlepage}
\begingroup
\centering
{\large\bfseries Supplemental Material for\\
When Do Topological $\mathbb Z_N$ CSS Codes Decompose into Toric Codes?\par}
\vspace{10pt}
Hao Song\par
{\small\itshape Institute of Theoretical Physics, Chinese Academy of Sciences,
Beijing 100190, China\par}
{\small (Dated: December 31, 2026)\par}
\endgroup
% Reset only after the SM title has forced REVTeX to ship the last Letter page.
\setcounter{page}{1}
\vspace{5pt}

\begingroup
\makeatletter
\let\l@subsubsection\@gobbletwo
\def\l@f@section{\addpenalty{\@secpenalty}\addvspace{1.1pt}}
\makeatother
\tableofcontents
\endgroup

% =======================================================================
% A. Proof of Proposition 1
% =======================================================================
\section{Proof of Proposition 1 --- Finite-resolution enlargement}
\label{sec:fixed}

We work in the $X$ sector. Lemma~\ref{lem:finite-chain} gives the chain in Eq.~\eqref{eq:filtration-letter}.
At each step, Lemma~\ref{lem:extension-checks} supplies the local $Z$ checks for
Eq.~\eqref{eq:extension-letter} and proves profile preservation.
Lemma~\ref{lem:carry-circuit} verifies the circuit in Eq.~\eqref{eq:gate-letter}.
Fix a prime $p$ and $m\ge2$. Write
\begin{equation}
 R=S_{p^m}=\Z_{p^m}[\Lambda],\qquad S_p=R/pR.
\end{equation}
For an $R$-module $M$, write $\Prof_R(M)=\tau_{\ge1}\RHom_R(\overline M,R)$,
where the bar inverts translations. Thus $\Prof_\sigma(\Code)=\Prof_R(M_\sigma)$
for $M_\sigma=\coker\varphi_\sigma$.

An \emph{$S_p$-step} is an inclusion $M\subset M'$ of $R$-modules with
$M'/M\cong S_p$. Choose $w\in M'$ lifting $1\in S_p$ and put $u=pw\in M$.
Then $p^{m-1}u=0$. Since $bw\in M$ forces $b\in pR$, the only new relation is $pw=u$,
\begin{equation}
 M'\cong(M\oplus R)\,\Big/\,R\binom{-u}{p},
 \qquad w=\left[\binom{0}{1}\right].
 \label{sm:filtered-hull}
\end{equation}
Conversely, any $u\in M$ with $p^{m-1}u=0$ gives such a step.
Indeed, $b(-u,p)\in M\oplus0$ implies $b\in p^{m-1}R$ and hence $bu=0$.
Thus $M$ embeds, and modulo $M$ only $pw=0$ remains.

\subsection{Reaching a finite free resolution}
\label{sec:filtration}

\begin{lemma}[Finite sequence of extensions]\label{lem:finite-chain}
Every finitely generated $R$-module $M$ admits a finite chain of
$S_p$-steps
\begin{equation}
 M=M_0\subset M_1\subset\cdots\subset M_s,\qquad M_{i+1}/M_i\cong S_p ,
 \label{sm:filtered-chain}
\end{equation}
where $M_s$ has a finite free $R$-resolution of length at most $D$.
\end{lemma}

We write $M\leadsto M_s$ for the chain in Eq.~\eqref{sm:filtered-chain};
in general, $U\leadsto V$ denotes a finite (possibly empty) chain of $S_p$-steps.

\newtheorem{chainclaim}{Claim}
\begin{chainclaim}[Initial resolution]\label{clm:chain-start}
Every finitely generated $R$-module $M$ admits an exact sequence
\begin{equation}
 0\longrightarrow L_\ell\longrightarrow\cdots\longrightarrow L_0
 \longrightarrow M\longrightarrow0,\qquad
 \ell\le D,\qquad 0\leadsto L_\ell,\qquad L_j\cong R^{n_j}\ (j<\ell).
\end{equation}
\end{chainclaim}

\begin{chainclaim}[Enlargement to a free module]\label{clm:chain-free}
If $R^r\leadsto A$ for some finite $r$, then $A\leadsto R^{r'}$ for some finite $r'$.
\end{chainclaim}

\begin{chainclaim}[Preserving exactness under enlargement]\label{clm:chain-pair}
Suppose the top row is exact. Given one $S_p$-step $J\subset J'$ adjoining $w$,
we can pair it with one $S_p$-step $K\subset K'$ adjoining $w'$.
With all other terms fixed, the diagram commutes and the bottom row is exact.
\[
\begin{tikzcd}[row sep=1.55em,column sep=2.5em]
 \cdots \arrow[r] & I \arrow[r,"\alpha"] \arrow[d,phantom,"{=}"{marking,xscale=1.5}]
 & J \arrow[r,"\partial"] \arrow[d,hook]
 & K \arrow[r,"\beta"] \arrow[d,hook]
 & L \arrow[r] \arrow[d,phantom,"{=}"{marking,xscale=1.5}] & \cdots \\
 \cdots \arrow[r] & I \arrow[r,"\alpha'"']
 & J' \arrow[r,"\partial'"'] & K' \arrow[r,"\beta'"']
 & L \arrow[r] & \cdots
\end{tikzcd}
\qquad\qquad
\begin{aligned}
 \text{Given step}\quad    & pw=u,\qquad u\in J,\quad p^{m-1}u=0,\\
 \text{Matching step}\quad & pw'=\partial u,\\
 \text{Extended maps}\quad & \partial'w=w',\qquad \beta'w'=0.
\end{aligned}
\]
\end{chainclaim}

\begin{proof}[Proof of Lemma~\ref{lem:finite-chain}]
Work from left to right in the exact sequence of Claim~\ref{clm:chain-start}.
Since $0\leadsto L_\ell$, Claim~\ref{clm:chain-free} with $r=0$ gives
$L_\ell\leadsto F_\ell$ with $F_\ell$ free.
Claim~\ref{clm:chain-pair} pairs each $S_p$-step with one on the next term
to the right, preserving exactness.
For $j<\ell$, the matching steps give $R^{n_j}\cong L_j\leadsto L'_j$.
Although $L'_j$ need not be free, Claim~\ref{clm:chain-free} now gives
$L'_j\leadsto F_j$ with $F_j$ free.
Each box marks the term just made free. In this example, three paired steps
on the left give the second row on the right, with $L'_1=L_1^{(3)}$.
\[
\begingroup
\setlength{\fboxsep}{1.6pt}
\begin{array}{@{}c@{\qquad\qquad}c@{}}
 \text{\emph{First stage in detail}} & \text{\emph{Full construction for $\ell=2$}}\\[.65em]
\begin{tikzcd}[column sep={3.88em,between origins},row sep={3.21em,between origins},
 same/.style={phantom,labels={marking,xscale=1.35}}]
 0 \arrow[r] & L_2 \arrow[r] \arrow[d,hook] & L_1 \arrow[r] \arrow[d,hook]
 & L_0 \arrow[r] \arrow[d,same,"{=}"] & M \arrow[r] \arrow[d,same,"{=}"] & 0\\
 0 \arrow[r] & L_2^{(1)} \arrow[r] \arrow[d,hook] & L_1^{(1)} \arrow[r] \arrow[d,hook]
 & L_0 \arrow[r] \arrow[d,same,"{=}"] & M \arrow[r] \arrow[d,same,"{=}"] & 0\\
 0 \arrow[r] & L_2^{(2)} \arrow[r] \arrow[d,hook] & L_1^{(2)} \arrow[r] \arrow[d,hook]
 & L_0 \arrow[r] \arrow[d,same,"{=}"] & M \arrow[r] \arrow[d,same,"{=}"] & 0\\
 0 \arrow[r] & \boxed{F_2} \arrow[r] & L_1^{(3)} \arrow[r] & L_0 \arrow[r] & M \arrow[r] & 0
\end{tikzcd}
&
\begin{tikzcd}[column sep={3.88em,between origins},row sep={3.21em,between origins}]
 0 \arrow[r] & L_2 \arrow[r] & L_1 \arrow[r] & L_0 \arrow[r] & M \arrow[r] & 0\\
 0 \arrow[r] & \boxed{F_2} \arrow[r] & L'_1 \arrow[r] & L_0 \arrow[r] & M \arrow[r] & 0\\
 0 \arrow[r] & F_2 \arrow[r] & \boxed{F_1} \arrow[r] & L'_0 \arrow[r] & M \arrow[r] & 0\\
 0 \arrow[r] & F_2 \arrow[r] & F_1 \arrow[r] & \boxed{F_0} \arrow[r] & M_s \arrow[r] & 0
\end{tikzcd}
\end{array}
\endgroup
\]
At $L_0$, the matching steps give $M\leadsto M_s$. The resulting sequence
is a free resolution of $M_s$ of length $\ell\le D$.
Only the steps on $M$ require ancillary registers.
\end{proof}

\begin{proof}[Proof of Claim~\ref{clm:chain-start}]
We can combine sequences of equal length for a submodule and its quotient.
Apply the horseshoe lemma~\cite[Lemma~2.2.8]{weibel1994} to the free terms,
stopping at the $\ell$th kernel. This kernel is an extension of the two
original kernels. Follow the first kernel's chain, then take preimages
of the second kernel's chain.

In $0\subseteq p^{m-1}M\subseteq\cdots\subseteq pM\subseteq M$ every successive
quotient $G$ is killed by $p$. It suffices to treat each $G$. Over
$S_p=\mathbb F_p[\Lambda]$ it has a free resolution of length $D$, padding
with zeros if needed. Clear denominators in a finite presentation,
apply Hilbert's syzygy theorem and invert the variables.

To convert this resolution to the stated form, induct on its length
$\ell$. For $\ell=0$, $G$ is a sum of copies of $S_p$.
For $\ell>0$, precompose the first surjection $S_p^r\twoheadrightarrow G$
with $R^r\twoheadrightarrow S_p^r$.
The kernels satisfy
\begin{equation}
 0\longrightarrow pR^r\longrightarrow\ker(R^r\to G)
 \longrightarrow\ker(S_p^r\to G)\longrightarrow0 .
\end{equation}
The $S_p$-resolution on the right is one term shorter. On the left the kernels
alternate between $p^{m-1}R^r$ and $pR^r$, built from zero one power of $p$
and one coordinate at a time. Combine the two sequences of length $\ell-1$ and append $R^r\to G$.
\end{proof}

\begin{proof}[Proof of Claim~\ref{clm:chain-free}]
Induct on the number of steps. An empty chain ends at $R^r$.
Let the last step adjoin $pw=u$ to $U$, giving $A$. By induction
$U\leadsto P$ with $P$ free. Repeat these steps inside $A$.
Adjoining the same generator and relation to both modules preserves
the inclusion and quotient. We now have $P$ with one extra relation,
$pw=u$. Since $p^{m-1}u=0$, write $u=pz$ coefficientwise in $P$.
Then $w_1=w-z$ gives $P\oplus S_p w_1$. Enlarge the last summand via
\begin{equation}
 S_p w_1\subset S_{p^2}w_2\subset\cdots\subset R w_m,\qquad
 pw_{a+1}=w_a,\quad p^{m-1}w_a=0\quad(1\le a<m).\qedhere
\end{equation}
\end{proof}

\begin{proof}[Proof of Claim~\ref{clm:chain-pair}]
The rule $\partial'w=w'$ forces $pw'=\partial'(pw)=\partial u$.
This gives one $S_p$-step on $K$ since $p^{m-1}\partial u=0$.
We may set $\beta'w'=0$ since $\beta\partial u=0$.
Compose $\alpha$ with $J\hookrightarrow J'$ to obtain $\alpha'$.
On the quotients, $[w]\mapsto[w']$ identifies $J'/J$ and $K'/K$,
both copies of $S_p$. Thus the quotient sequence is exact,
and so is the bottom row.
\end{proof}

\subsection{Extending the checks without changing the profile}
\label{sec:alg-step}

Let $\Code$ be a topological CSS code and $M=M_X(\Code)\subset M'$
an $S_p$-step. Choose $w\in M'$ lifting $1\in M'/M\cong S_p$ and a
column $c$ representing $pw$. Then $p^{m-1}c\in\im\varphi_X$, so
$p^{m-1}\varphi_Z^\dagger c=0$. Since $\ker(p^{m-1})=pR$ on $R$,
choose Laurent columns $k,e$ with
\begin{equation}
 p^{m-1}c=\varphi_X k,\qquad \varphi_Z^\dagger c=pe .
 \label{sm:coupling-identities}
\end{equation}

\begin{lemma}[Extending the checks]\label{lem:extension-checks}
Every $S_p$-step $M\subset M'$ preserves the native profile,
\begin{equation}
 0\longrightarrow M\longrightarrow M'\longrightarrow S_p\longrightarrow0,
 \qquad \Prof_R(M')\simeq_R\Prof_R(M).
 \label{sm:one-extension}
\end{equation}
For $\Code$ topological as above, the checks
\begin{equation}
 \varphi'_X=\begin{pmatrix}\varphi_X&-c\\0&p\end{pmatrix},\qquad
 (\varphi'_Z)^\dagger=\begin{pmatrix}\varphi_Z^\dagger&e\\0&p^{m-1}\end{pmatrix}
 \label{eq:extensionmatrices}
\end{equation}
define a topological CSS code $\Code'=(\varphi'_X,\varphi'_Z)$ with $M_X(\Code')\cong M'$.
\end{lemma}

\begin{proof}
The quotient $S_p$ has the periodic free resolution
\begin{equation}
 \cdots\xrightarrow{p}R\xrightarrow{p^{m-1}}R\xrightarrow{p}R
 \longrightarrow S_p\longrightarrow0 .
\end{equation}
Its dual is exact in positive degrees since $\ker p=p^{m-1}R$ and $\ker(p^{m-1})=pR$.
Thus $\Ext_R^j(\overline{S_p},R)=0$ for $j>0$.
By the long exact $\Ext$ sequence, the induced map of profiles is an isomorphism on cohomology, proving Eq.~\eqref{sm:one-extension}.

The last $X$ column imposes $pw=[c]$, giving $M_X(\Code')\cong M'$ by Eq.~\eqref{sm:filtered-hull}.
The checks commute because $-\varphi_Z^\dagger c+pe=0$. For local exactness
[Eq.~\eqref{eq:exactness}], suppose $(\varphi'_Z)^\dagger(v,z)=0$.
Then $p^{m-1}z=0$ gives $z=pt$, so $\varphi_Z^\dagger(v+ct)=0$.
Hence $v+ct=\varphi_X r$ and $(v,z)=(\varphi_X r-ct,pt)\in\im\varphi'_X$.
In the other sector, $(\varphi'_X)^\dagger(y,z)=0$ gives
$y=\varphi_Z r$ and $pz=c^\dagger\varphi_Z r=pe^\dagger r$.
Thus $(y,z)=(\varphi_Z r,e^\dagger r+p^{m-1}s)\in\im\varphi'_Z$.
Commutation gives both reverse inclusions.
\end{proof}

After exchanging sectors, Eq.~\eqref{eq:extensionmatrices} has the triangular
form in Ref.~\cite{wickenden2026}, Lemma~5.13.

\emph{The four-level example.}
Over $S_4$, tensoring the resolution above with $M$ gives
$\Tor_j^{S_4}(S_2,M)\cong\ker(2:M\to M)/2M$ for every $j>0$.
A finite free resolution would force $\ker 2=2M$, which fails for $M=S_4/(2)$.

\emph{The other sector.}
Forgetting the last coordinate maps $M'_Z=\coker\varphi'_Z$ onto $M_Z$.
By Eq.~\eqref{eq:extensionmatrices} the kernel is generated by $a=[(0,1)]$ with $p^{m-1}a=0$.
The last row of $(\varphi'_X)^\dagger$ defines $f([(y,z)])=pz-c^\dagger y$
with $f(a)=p$, so $ba=0$ forces $b\in p^{m-1}R$. Thus the kernel is $R/p^{m-1}R$.
Interchanging $p$ and $p^{m-1}$ above gives $\Ext_R^j(\overline{R/p^{m-1}R},R)=0$ for $j>0$.
Every map $\overline{R/p^{m-1}R}\to R$ sends $1$ to some $bp$ and extends by $b\overline f$.
The long exact $\Ext$ sequence therefore gives
$\Prof_Z(\Code)\simeq_R\Prof_Z(\Code')$ via the projection.

\subsection{How the circuit transports both projectors}
\label{sec:one-register}

On a torus, let $\Pi_X$ and $\Pi_Z$ be the sector projectors onto the common $+1$ eigenspaces of the
$X$ and $Z$ checks, respectively. Corollary~\ref{cor:native} requires both projectors
to transform separately. We use Eq.~\eqref{eq:wrap-letter} for $X$ and the low digit of each ancilla for $Z$.

\emph{Ancillary digits.} In the basis of Eq.~\eqref{eq:base-p-digits}, write
\begin{equation}
 z=pt+z_0,\qquad 0\le t<p^{m-1},\quad 0\le z_0<p .
 \label{eq:ancillary-digits}
\end{equation}
The check $X^p$ cycles $t$ at fixed $z_0$, while $Z^{p^{m-1}}$ fixes $z_0=0$.
Their common $+1$ state is
\begin{equation}
 |\Omega\rangle=p^{-(m-1)/2}\sum_{0\le t<p^{m-1}}|pt\rangle
 =|+\rangle_p^{\otimes(m-1)}\otimes|0\rangle_p,\qquad
 |+\rangle_p=\frac1{\sqrt p}\sum_{a=0}^{p-1}|a\rangle_p .
 \label{sm:omega}
\end{equation}
If $\Pi_+,\Pi_0$ project onto $|+\rangle_p,|0\rangle_p$, respectively, the two check projectors are
\begin{equation}
 \Pi_X(\Omega)=\Pi_+^{\otimes(m-1)}\otimes I_p,\qquad
 \Pi_Z(\Omega)=I_p^{\otimes(m-1)}\otimes \Pi_0 .
 \label{eq:primepins}
\end{equation}
The rotation in Eq.~\eqref{eq:gate-letter} moves the low digit to the top, so
\begin{equation}
 \rho(z)=p^{m-1}z_0+t,\qquad p\rho(z)=z-z_0\pmod{p^m}.
 \label{eq:rotation}
\end{equation}

\begin{lemma}[One-register coupling]\label{lem:carry-circuit}
For data and ancilla configurations $v,z$, define the $\Lambda$-invariant FDLU
\begin{equation}
 U_c=U_\rho^\dagger A_{-c}U_\rho,\qquad
 U_c|v,z\rangle=|v-c\,\rho(z),z\rangle .
 \label{eq:gate}
\end{equation}
On every finite periodic quotient, $U_c$ maps the common $+1$ eigenspace
of the uncoupled checks onto that of the coupled checks in
Eq.~\eqref{eq:extensionmatrices}, separately for the $X$ and $Z$
sectors, and realizes Eq.~\eqref{eq:equivalence} on the infinite
lattice.
\end{lemma}

\begin{proof}
We specify the local gates on the infinite lattice~\cite[Sec.~2.1]{haah2013}.
Between the two on-site rotations [Fig.~\ref{fig:circuit}(a)], implement
each term $a x^\delta$ in entry $i$ of $c$ by $\mathrm{SUM}_{p^m}^{-a}$
from the ancilla in cell $j$ to data register $i$ in cell $j+\delta$.
For fixed $i$ and $\delta$, these pairs are disjoint as $j$ varies.
All translates of the gate thus form one $\Lambda$-invariant round.
The rotation itself is non-Clifford. A Clifford permutation fixing zero is
additive because it sends shifts to shifts, whereas $\rho(p)=1\ne p\rho(1)=0$.

\emph{$X$ checks.} The old $X$ checks commute with $U_c$, so $U_c$
leaves their common $+1$ eigenspace $V_X$ invariant.
Equation~\eqref{eq:wrap-letter} holds on the full Hilbert space.
Because $p^{m-1}c=\varphi_X k$, the extra operator $X_{\mathrm d}^{p^{m-1}c}$
is a product of old $X$ checks; it acts on the data alone, hence commutes
with $\Pi_{\mathrm{wrap}}$, and acts as the identity on $V_X$.
On $V_X$, the bracket in Eq.~\eqref{eq:wrap-letter} therefore collapses to $I$,
so $U_c X_{\mathrm a}^p U_c^\dagger$ and $X_{\mathrm d}^{-c}X_{\mathrm a}^p$
coincide identically in every cell. The common $+1$ eigenspaces of the
conjugated uncoupled $X$ checks and of the coupled $X$ checks thus agree.

\emph{$Z$ checks.} Using $\varphi_Z^\dagger c=pe$ and Eq.~\eqref{eq:rotation}
componentwise, we obtain
\begin{equation}
 (\varphi'_Z)^\dagger\binom{v-c\,\rho(z)}{z}
 =\binom{\varphi_Z^\dagger v+e[z-p\rho(z)]}{p^{m-1}z}
 =\binom{\varphi_Z^\dagger v+e z_0}{p^{m-1} z_0}.
 \label{sm:coupled-z-test}
\end{equation}
The last row vanishes exactly when $z_0=0$ in every cell.
The first row then reduces to the old test $\varphi_Z^\dagger v=0$.

\emph{Periodic quotients.} For any finite-index $\Gamma\subseteq\Lambda$,
reduce the Laurent matrices modulo $\Gamma$, adding coefficients when translates
coincide. Both identities in Eq.~\eqref{sm:coupling-identities} still hold.
The common $+1$ eigenspaces thus match separately in each sector, giving
\begin{equation}
 U_c\bigl(\Pi_\lambda(\Code;\Gamma)\otimes \Pi_\lambda(\Omega;\Gamma)\bigr)U_c^\dagger
 =\Pi_\lambda(\Code';\Gamma),\qquad \lambda=X,Z .
 \label{sm:both-projectors}
\end{equation}
This equality holds on the full Hilbert space and requires no exactness on the torus;
Sec.~\ref{sm:vacuum} then gives Eq.~\eqref{eq:equivalence} on the infinite lattice.
\end{proof}

\emph{Fixed register size.} Take one data register in $|\Omega\rangle$,
add an ancilla in $|\Omega\rangle$, and set $c=1$.
The new check $X_1^{-1}X_2^p$ has order $p^m$, while every input Pauli stabilizer
has order at most $p^{m-1}$. Thus no Clifford on these two cyclic registers implements
this change. For $m=2$, this single step $pw=[1]$ makes the
cokernel free; for $m=3$, one more step $pw'=w$ suffices.

% =======================================================================
% B. Proof of Corollary 1
% =======================================================================
\section{Proof of Corollary 1 --- Native-profile sufficiency}
\label{sec:proof}

\subsection{Matching the two codes}
\label{sec:matching}

\emph{Ancillary projectors.}
For decoupled factors we tensor the projectors of each type separately.
By Eq.~\eqref{eq:primepins}, the ancillary digits in $|0\rangle_p$
and $|+\rangle_p$ contribute
\begin{equation}
 (\Pi_X,\Pi_Z)_0=(I_p,\Pi_0),\qquad (\Pi_X,\Pi_Z)_+=(\Pi_+,I_p).
 \label{eq:digitpins}
\end{equation}
The ordered ranks distinguish the two preparations. For example,
Fourier transforms on the high digits take $|0\rangle_{p^m}$ to
$|\Omega\rangle$, but the projector ranks are $(p^m,1)$ and $(p,p^{m-1})$,
respectively. We will choose lists of ancillary digits $\mathcal A,\mathcal B$,
the same in every cell and independent of $\Gamma$, so that
\begin{equation}
 U_{\Gamma}\bigl(\Pi_\lambda(\Code;\Gamma)\otimes
 \Pi_\lambda(\mathcal A;\Gamma)\bigr)U_{\Gamma}^\dagger
 =\Pi_\lambda(\Code';\Gamma)\otimes \Pi_\lambda(\mathcal B;\Gamma),
 \qquad \lambda=X,Z.
 \label{eq:mainphysical}
\end{equation}
These are identities on the full Hilbert space.
Intermediate projectors need not be CSS.

\emph{Reaching the same module.}
Let $\Code_0=\Code$ and $\Code'_0=\Code'$ have matching native $X$ profiles
over $R$ for $N=p^m$. For $m\ge2$, apply Proposition~\ref{prop:enlargement}
to the two codes in $s$ and $s'$ steps, respectively. For $m=1$, take $s=s'=0$ since the
original cokernels already have finite free resolutions by Hilbert's syzygy
theorem (Sec.~\ref{sec:filtration}). In either case, $\Code_s$ and $\Code'_{s'}$
have matching native $X$ profiles, and their $X$-check cokernels
$M_s$ and $M'_{s'}$ have finite free resolutions. Yoshino's
theorem~\cite[Theorem~1.6]{yoshino1993} identifies their classes in
the stable module category. As in Ref.~\cite{song2026}, Sec.~VIII,
we can therefore add free summands to obtain an isomorphism
\begin{equation}
 L=M_s\oplus R^u\cong M'_{s'}\oplus R^v .
 \label{sm:commonmodule}
\end{equation}
For each added copy of $R$, append one $p^m$-level register per
cell in $|0\rangle$, with no $X$ shift and a full $Z$ check.

The code--module dictionary~\cite[Sec.~VII~A, Remark~8]{song2026}
now gives a stable $\Lambda$-invariant Clifford circuit. We spell it
out to track both projectors and the $\Lambda$-invariant rounds.
Let $\pi:F\to L$ and
$\pi':F'\to L$ be the two resulting free presentations of $L$.
Lift the images of basis vectors to choose Laurent maps
$f:F'\to F$ and $f':F\to F'$ with $\pi f=\pi'$ and $\pi'f'=\pi$.
Use the two banks $F\oplus F'$, putting plus pins on the unused
bank on each side. Apply the following two additions on the respective sides,
\begin{equation}
 (v,z)\longmapsto(v-fz,z),\qquad
 (v,z)\longmapsto(v,z-f'v).
 \label{sm:matching-shears}
\end{equation}
The two $X$ images start as $\ker\pi\oplus F'$ and $F\oplus\ker\pi'$.
Both become $\ker(\pi,\pi')$, since $\pi v+\pi'z=0$ is equivalent
to $v+fz\in\ker\pi$ and to $z+f'v\in\ker\pi'$.
The $Z$ images transform by the inverse adjoints and agree by
local exactness. Each Laurent check list generates the other, so
the column identities descend to every torus, even when reducing
a kernel and taking a kernel do not commute.
Because controls and targets occupy separate banks $F,F'$ and
$x\mapsto x+\delta$ permutes the cells on every torus, each monomial in
an entry of $f$ or $f'$ acts on disjoint register pairs and forms one
$\Lambda$-invariant round.

Call the common code $\Code_L$. Let $A,A'$ be the two additions
in Eq.~\eqref{sm:matching-shears}, and $U,U'$ the couplings of
Sec.~\ref{sec:one-register}. Suppressing product ancillas, Fig.~\ref{fig:circuit}(b) gives
\begin{equation}
 \Code\xrightarrow{\ U\ }\Code_s
 \xrightarrow{\ A\ }\Code_L
 \xleftarrow{\ A'\ }\Code'_{s'}
 \xleftarrow{\ U'\ }\Code',
 \qquad V_{\Gamma}=(U')^\dagger(A')^\dagger A U .
 \label{eq:join}
\end{equation}
Each arrow transports the two sector projectors separately.
Here $A,A'$ are Clifford on the cyclic registers. The digit
rotations in $U,U'$ need not be Clifford.

\subsection{Extension to arbitrary \texorpdfstring{$N$}{N}}
\label{sec:join}

\begin{proof}[Proof of Corollary~\ref{cor:native}]
Take $\sigma=X$. For a prime power $N=p^m$, use Eq.~\eqref{eq:join}
with $U=U'=I$ when $m=1$. Equations~\eqref{eq:primepins}
and~\eqref{sm:both-projectors} account for each ancillary register and
both sector projectors in Eq.~\eqref{eq:mainphysical}.
Each factor in Eq.~\eqref{eq:join} is a $\Lambda$-invariant FDLU.
One local gate rule gives Eq.~\eqref{eq:mainphysical} on every torus
and hence Eq.~\eqref{eq:equivalence} on the infinite lattice
(Sec.~\ref{sm:vacuum}).

\emph{Arbitrary $N$.}
Write $N=\prod_i N_i$ with coprime prime powers $N_i$. The Chinese
remainder theorem gives the on-site permutation $x\mapsto(x\bmod N_i)_i$.
Shifts reduce componentwise. In factor $i$, phase labels are multiplied
by the unit $(N/N_i)^{-1}\bmod N_i$, preserving the check image.
The coefficient idempotents split both check images on every torus
and the resolutions, duals and truncations defining the profiles.
Thus an isomorphism over $R$ gives an isomorphism over each
$S_{N_i}$. Since the input--output ancilla difference equals
the difference in data registers per cell, it is the same in every
factor; padding each factor on both sides with trivial $|0\rangle_{N_i}$
ancillas therefore equalizes ancilla counts across factors. Tensoring
the factor circuits and undoing the on-site permutation then returns
all registers to $\Z_N$: each factor's digit rotations remain on-site
basis permutations, and its additions become local modular additions on
$\Z_N$ weighted by the corresponding coefficient idempotent.
Run the factor circuits in succession to keep the $\Z_N$ registers
disjoint within each round.

For $\sigma=Z$, exchange the checks and work in the $X$ basis.
The change $(X,Z)\mapsto(Z,X^{-1})$ preserves the Pauli commutation
relation, and inverting a check leaves its projector unchanged.
To keep the original computational basis instead, use
Corollary~\ref{cor:sector-comparison} to obtain matching native $X$ profiles.
\end{proof}

% =======================================================================
% C. Proof of Proposition 2
% =======================================================================
\section{Proof of Proposition 2 --- Finite coefficient witness}
\label{sm:embeddings}

Fix a finite-index sublattice $\Lambda\subseteq\Z^D$.
Write $S=\Z[\Lambda]$ and $S_n=S/nS=\Z_n[\Lambda]$.
Whenever $n_1\mid N$, the reductions $S\twoheadrightarrow S_N\twoheadrightarrow S_{n_1}$
let $S$ and $S_N$ act on any complex of $S_{n_1}$-modules.

\subsection{Checks, profiles, and change of rings}\label{sec:result}

For a topological CSS code with $\nu$ registers of dimension $N\ge2$ per cell,
the check matrices over $R=S_N$ satisfy
\begin{equation}
 \varphi_X:R^r\longrightarrow R^\nu,\qquad
 \varphi_Z:R^s\longrightarrow R^\nu,\qquad
 \im\varphi_X=\ker\varphi_Z^\dagger,\qquad
 \im\varphi_Z=\ker\varphi_X^\dagger .
 \label{eq:strong}
\end{equation}
Following the code--module dictionary~\cite[Sec.~VII~A, Remark~8]{song2026},
set $M_\sigma=\coker\varphi_\sigma$ on the infinite lattice for $\sigma=X,Z$.
For an $R$-module $M$, write
\begin{equation}
 \Prof_R(M)=\tau_{\ge1}\RHom_R(\overline M,R),\qquad
 \Prof_\sigma(\Code)=\Prof_R(M_\sigma),\qquad
 \F_\sigma(\Code)=\operatorname{Res}_S\Prof_\sigma(\Code).
 \label{sm:profile-prime}
\end{equation}
The bar inverts translations, and $\operatorname{Res}_S$ denotes
restriction of scalars along $S\twoheadrightarrow R$. The subscript $R$ specifies the ring for
the dual, while $\sigma$ specifies the checks. Without a subscript,
$\Prof=\Prof_X\oplus\Prof_Z$ and $\F=\F_X\oplus\F_Z$ include both sectors.
We write $\simeq_T$ for isomorphism in $\Dcat(T)$, with
$H^i(E[t])=H^{i+t}(E)$.

\emph{Changing the cell at fixed $N$.}
The model is defined on $\Z^D$, with primitive translation ring
$\Rprim=\Z_N[\Z^D]$ and Laurent variables $x_i$.
Choose one representative of each coset of $\Lambda$ in $\Z^D$ to form a cell.
Translating this cell by $\Lambda$ partitions the original lattice.
A basis $\lambda_1,\ldots,\lambda_D$ of $\Lambda$ gives variables $y_i=x^{\lambda_i}$, so
$R=\Z_N[\Lambda]=\Z_N[y_1^{\pm1},\ldots,y_D^{\pm1}]\subseteq \Rprim$.
For $\Lambda=\Z^D$ the cell is primitive and $R=\Rprim$.
Grouping cells restricts the native profile from $\Rprim$ to $R$.
Indeed, $\Rprim$ is finite free over $R$. Projection $\pi_0:\Rprim\to R$ onto
the identity coset gives a perfect pairing $(u,v)\mapsto\pi_0(uv)$
since each coset pairs with its inverse. Composing with $\pi_0$ identifies
the restricted $\Rprim$-dual of a free resolution with its $R$-dual.
After truncation, restriction along $S\twoheadrightarrow R\hookrightarrow \Rprim$
gives the integral profile in Eq.~\eqref{eq:integralprofile} at the chosen cell.

\emph{Addition before and after embedding.}
Let $\mathrm{SUM}_q$ add the first label to the second modulo $q$.
Under Eq.~\eqref{eq:embedding}, $x n_2+y n_2\equiv [(x+y)\bmod n_1]n_2\pmod{N}$, so
\begin{equation}
 \mathrm{SUM}_N V^{\otimes2}=V^{\otimes2}\mathrm{SUM}_{n_1} .
\end{equation}
This identity specifies the action on the embedded inputs. To see what happens
on the full digit space, take $n_1=n_2=2$.
For $x=x_0+2x_1$ and $y=y_0+2y_1$, adding $x$ to $y$ gives
\begin{equation}
 y'_1=y_1+x_1+x_0y_0\pmod2 .
\end{equation}
On the embedded inputs $x_0=y_0=0$, this reduces to a CNOT on the high bits.
On all four qubits the carry makes the permutation nonaffine, hence non-Clifford.
The same addition is Clifford on the two cyclic four-level registers~\cite{song2026}.

\emph{Changing the coefficient ring.}
Write $\mathbb D_T C=\RHom_T(\overline C,T)$ for the dual with translations inverted.
Resolving $R$ by multiplication by $N$ on $S$ gives
$\RHom_S(R,S)\simeq_R R[-1]$. Thus for any bounded complex $C$ of
finitely generated $R$-modules, derived adjunction gives
\begin{equation}
 \mathbb D_S(\operatorname{Res}_S C)
 \simeq_S(\operatorname{Res}_S\mathbb D_R C)[-1].
 \label{eq:change-rings}
\end{equation}

\subsection{Comparing profiles over a common ring}
\label{sec:coefficient}

\emph{Why the profile is bounded.}
A free resolution of $M=M_\sigma$ may continue indefinitely.
Proposition~\ref{prop:witness} only needs a complex with finitely many
nonzero terms. Since $S$ has global dimension $D+1$, Eq.~\eqref{eq:change-rings}
gives $\Ext_R^j(\overline M,R)\cong\Ext_S^{j+1}(\overline M,S)=0$ for $j>D$.
Let $C^\bullet$ be the dual of a free $R$-resolution of $\overline M$
of finite rank in each degree. The profile, including its gluing, is represented by
\begin{equation}
 \tau_{\le D}\tau_{\ge1} C^\bullet .
 \label{eq:boundedrep}
\end{equation}
These are good truncations. At degree one we divide out $\im d^0$,
and at degree $D$ we take the kernel of the outgoing differential.
Since $R$ is Noetherian, the remaining terms are finitely generated.
They need not be free.

\begin{lemma}[Finite coefficients for bounded complexes]\label{lem:witness}
Let $E$ and $E'$ be bounded complexes of finitely generated modules
over $S_{N_1}$ and $S_{N_2}$, respectively ($N_1,N_2\ge1$), and set
$L=\operatorname{lcm}(N_1,N_2)$. For any multiple $N$ of $L$, let $S_N$
act through the quotients $S_N\twoheadrightarrow S_{N_1}$ and
$S_N\twoheadrightarrow S_{N_2}$. Then
\begin{equation}
 \begin{alignedat}{2}
 E\simeq_S E'
 &\quad\Longleftrightarrow\quad E\simeq_{S_N}E'
 &\quad&\text{for some }N\text{ with }L\mid N\\
 &\quad\Longleftrightarrow\quad E\simeq_{S_N}E'
 &&\text{for all }N\text{ with }N_1 N_2\mid N .
 \end{alignedat}
 \label{eq:witness}
\end{equation}
\end{lemma}

\begin{proof}
Represent the isomorphism over $S$ by quasi-isomorphisms
$E\xleftarrow{\,f\,}P^\bullet\xrightarrow{\,g\,}E'$.
Choose $f$ degreewise surjective from a bounded-above complex of finite
free $S$-modules. This choice ensures that the composite of $f$ with
the isomorphism is represented by a chain map $g$~\cite{weibel1994}.

We will realize this comparison modulo $N_1 N_2$.
Let $K=\ker f$.
Since $N_1 E=0$, we have $N_1 P^\bullet\subseteq K$.
Since $N_2 E'=0$, both maps vanish on $N_2 K$.
The complex $K$ is acyclic, and multiplication by $N_2$
is injective on $P^\bullet$. Thus $N_2 K$ is acyclic as well.
Passing to the quotient gives
\begin{equation}
 Q^\bullet=P^\bullet/N_2K,\qquad
 N_1 N_2Q^\bullet=0 .
\end{equation}
Both maps descend to quasi-isomorphisms over $S_{N_1 N_2}$. A good
truncation below the lowest terms of $E,E'$ makes $Q^\bullet$
bounded. Restriction along $S_N\twoheadrightarrow S_{N_1 N_2}$ gives the same
isomorphism for every multiple $N$ of $N_1 N_2$. Conversely, an isomorphism at any
multiple $N$ of $L$ gives an integral isomorphism by restriction
along $S\twoheadrightarrow S_N$.
\end{proof}

For a related finite-coefficient comparison of morphisms, see
Ref.~\cite{wickenden2026}, Proposition~A.12.

\begin{proof}[Proof of Proposition~\ref{prop:witness}]
Fix $\sigma\in\{X,Z\}$. Equation~\eqref{eq:boundedrep} represents
$\Prof_\sigma(\Code)$ and $\Prof_\sigma(\Code')$ by bounded complexes
of finitely generated modules over $S_{N_1}$ and $S_{N_2}$,
respectively. Over $S$, the same complexes represent $\F_\sigma(\Code)$
and $\F_\sigma(\Code')$. Applying Lemma~\ref{lem:witness} gives
Eq.~\eqref{eq:witness-letter}.
\end{proof}

\emph{Changing coefficients at fixed module.}
Proposition~\ref{prop:witness} changes the ring acting on a profile.
The next lemma lets us compute the dual over the new ring with $M$ held fixed.
Section~\ref{sec:thickening} treats the change in $M_X$ under the physical embedding.

\begin{lemma}[Compatibility of the profiles]\label{lem:coinduction}
Let $N=n_1 n_2$ ($n_1,n_2\ge1$), and let $S_N$ act on an
$S_{n_1}$-module $M$ via $S_N\twoheadrightarrow S_{n_1}$. Then
\begin{equation}
 \RHom_{S_N}(\overline M,S_N)
 \simeq_{S_N}\RHom_{S_{n_1}}(\overline M,S_{n_1}),
 \qquad
 \Prof_{S_N}(M)\simeq_{S_N}\Prof_{S_{n_1}}(M).
 \label{eq:coinduction}
\end{equation}
The first identity holds for bounded complexes as well.
\end{lemma}

\begin{proof}
The case $n_2=1$ is immediate. For $n_2>1$, the free resolution of
$S_{n_1}$ over $S_N$ alternates multiplication by $n_1$ and $n_2$.
Dualizing gives
\begin{equation}
 \Ext_{S_N}^{i>0}(S_{n_1},S_N)=0,\qquad
 \Hom_{S_N}(S_{n_1},S_N)=n_2 S_N\cong S_{n_1} .
\end{equation}
The last identification sends $u\in S_{n_1}$ to $n_2\widetilde u$
for any lift $\widetilde u\in S_N$. Take an injective resolution
$I^\bullet$ of $S_N$. Then $J^\bullet=\Hom_{S_N}(S_{n_1},I^\bullet)$
is a complex of injective $S_{n_1}$-modules representing $S_{n_1}$ with
the precomposition action. Termwise adjunction gives
\begin{equation}
 \Hom_{S_N}(\overline M,I^\bullet)
 =\Hom_{S_{n_1}}(\overline M,J^\bullet).
\end{equation}
The same adjunction works termwise for bounded complexes.
Positive truncation gives the second identity~\cite{weibel1994,coinduction}.
\end{proof}

% =======================================================================
% D. Proof of Theorem 1
% =======================================================================
\section{Proof of Theorem 1 --- Integral-profile sufficiency}
\label{sm:b:sufficiencysection}

Proposition~\ref{prop:witness} compares two profiles over a common ring.
To apply Corollary~\ref{cor:native} we need two codes on registers of that size.
We now show that $V$ produces exactly the profiles used in that comparison.
For the circuit existence result in the fusion-theory formulation, see
Ref.~\cite{wickenden2026}, Theorem~5.1 and Proposition~4.15.

\subsection{Matching the register sizes by on-site embedding}
\label{sec:thickening}

Choose a common register size $N=N_1 N_2$ using Proposition~\ref{prop:witness}.
For a code $\Code$ with $\nu$ registers of size $n_1\mid N$ per cell, set
$n_2=N/n_1$, so $N=n_1 n_2$. The native ring changes from $S_{n_1}$ to $S_N$.
The embedding $V$ sends $x$ to $x n_2$. Each old unit shift now takes $n_2$ steps,
and the new check $J(I_{n_1}\otimes Z_{n_2})J^\dagger=Z_N^{\,n_1}$ fixes the remainder to zero.
Thus the embedded checks are
\begin{equation}
 \widehat{\varphi}_X=n_2\widetilde{\varphi}_X,\qquad
 \widehat{\varphi}_Z=(\,\widetilde{\varphi}_Z\quad n_1I_\nu\,),\qquad
 \widehat\Code=(\widehat{\varphi}_X,\widehat{\varphi}_Z).
 \label{eq:thickening}
\end{equation}
Tildes denote arbitrary lifts from $S_{n_1}$ to $S_N$. Changing a lift adds
multiples of $n_1$, which vanish after multiplication by $n_2$ in
$\widehat{\varphi}_X$ and are already generated by $n_1 I_\nu$ in $\widehat{\varphi}_Z$.

\begin{lemma}[Local exactness after embedding]\label{lem:strongthick}
If $\Code$ is a topological CSS code, so is $\widehat\Code$.
Reduction modulo $n_1$ identifies $M_Z(\widehat\Code)$ with $M_Z(\Code)$.
The $X$-check cokernels fit into the exact sequence
\begin{equation}
 0\longrightarrow M_X(\Code)\xrightarrow{\ \times n_2\ }M_X(\widehat\Code)
 \xrightarrow{\ \bmod n_2\ }(S_N/n_2 S_N)^\nu\longrightarrow0 .
\end{equation}
\end{lemma}

\begin{proof}
Let $\pi:S_N^\nu\to S_{n_1}^\nu$ reduce modulo $n_1$ and let
$\iota:S_{n_1}^\nu\hookrightarrow S_N^\nu$ send $u$ to $n_2\widetilde u$.
The extra $Z$ columns generate $\ker\pi$. Since $n_2 t=0$ in $S_N$ exactly
when $t\in n_1 S_N$, local exactness of $\Code$ gives
\begin{equation}
 \im\widehat{\varphi}_Z=\pi^{-1}(\im\varphi_Z)
 =\pi^{-1}(\ker\varphi_X^\dagger)=\ker\widehat{\varphi}_X^\dagger .
 \label{eq:preimages}
\end{equation}
This also identifies the $Z$-check cokernels. Conversely, the extra rows of
$\widehat{\varphi}_Z^\dagger$ impose $n_1 v=0$, so $v=\iota(u)$. The remaining
rows test $\varphi_Z^\dagger u=0$. Hence
\begin{equation}
 \ker\widehat{\varphi}_Z^\dagger=\iota(\ker\varphi_Z^\dagger)
 =\iota(\im\varphi_X)=\im\widehat{\varphi}_X .
\end{equation}
Hence $\iota$ embeds $M_X(\Code)$ into $M_X(\widehat\Code)$.
Quotienting by these old shifts leaves $S_N^\nu/n_2 S_N^\nu$.
\end{proof}

\emph{What happens to the wave function?}
On a torus with $\ell$ original registers, use $J^\dagger$ to split each enlarged register,
\begin{equation}
 J^\dagger|x n_2+y\rangle_N=|x\rangle_{n_1}|y\rangle_{n_2},\qquad
 J^\dagger V|x\rangle_{n_1}=|x\rangle_{n_1}|0\rangle_{n_2} .
 \label{eq:digit}
\end{equation}
At every fixed $y$, the embedded $X$ checks shift $x$ through its original
orbit. The new $Z$ checks require $y=0$, where the remaining phase tests
reduce to the original tests on $x$. Let $\Pi_{0,n_2}=|0\rangle\langle0|_{n_2}$.
On the entire Hilbert space this gives
\begin{equation}
 \begin{split}
 J^\dagger \Pi_X(\widehat\Code)J
 &=\Pi_X(\Code)\otimes I_{n_2}^{\otimes\ell},\\
 J^\dagger \Pi_Z(\widehat\Code)J
 &=\Pi_Z(\Code)\otimes \Pi_{0,n_2}^{\otimes\ell} .
 \end{split}
 \label{eq:thickprojectors}
\end{equation}

\subsection{How the embedding acts on the profiles}
\label{sec:embedding-profile}

\emph{Embedding one digit at a time.}
For $n_2=p$, let $v_i$ and $w_i$ denote the old and new unit shifts.
View $M_X(\Code)$ as an $S_N$-module by reduction modulo $n_1$. Then
\begin{equation}
 M_X(\widehat\Code)\cong
 \frac{M_X(\Code)\oplus\bigoplus_{i=1}^{\nu}S_Nw_i}
 {\langle pw_i-v_i\mid 1\le i\le\nu\rangle_{S_N}}.
\end{equation}
Eliminating the $v_i$ gives $p\widetilde{\varphi}_X$ in Eq.~\eqref{eq:thickening}.
The old relations $n_1 v_i=0$ become $N w_i=0$, automatic over $S_N$.
When $N=p^m$ and $n_1=p^{m-1}$, adjoining each $w_i$ is a step of Eq.~\eqref{sm:filtered-hull}.
For general $n_2$, the quotient in Lemma~\ref{lem:strongthick} is $(S_N/n_2 S_N)^\nu$.
The alternating maps $n_2,n_1$ resolve $S_N/n_2 S_N$ over $S_N$, so its higher
$\Ext$ into $S_N$ vanishes. Dualizing the exact sequence gives the first
isomorphism below. Lemma~\ref{lem:coinduction} gives the second,
\begin{equation}
 \Prof_X(\widehat\Code)\simeq_{S_N}\Prof_{S_N}(M_X(\Code))
 \simeq_{S_N}\Prof_X(\Code).
 \label{eq:thickprofile}
\end{equation}
For $Z$ use $M_Z(\widehat\Code)\cong M_Z(\Code)$.

\subsection{From integral profiles to a circuit}
\label{sec:integral-proof}

\begin{proof}[Proof of Theorem~\ref{thm:integral}]
Choose the same sector $\sigma$ for $\Code$ and $\Code'$, and set
$N=N_1 N_2$. Apply $V$ to $\Code$ (with $n_1=N_1$, $n_2=N_2$) and to
$\Code'$ (with $n_1=N_2$, $n_2=N_1$) to obtain two topological CSS codes
on $N$-level registers. By Proposition~\ref{prop:witness} and
Sec.~\ref{sec:embedding-profile}, their native $\sigma$ profiles agree
over $S_N$. Corollary~\ref{cor:native} applies even if an embedded check
cokernel has no finite free resolution.

Use $J$ on the input and $(J')^\dagger$ on the output, with ancilla
sizes $N_2$ and $N_1$, respectively.
Equation~\eqref{eq:thickprojectors} identifies both sector projectors,
including the ancillary zero registers, on the whole Hilbert space.
Repeating each on-site permutation in every cell adds two
$\Lambda$-invariant rounds.
The full circuit realizes
$\Code\sim_{\mathrm{st},\Lambda}\Code'$ by Sec.~\ref{sm:vacuum}.
\end{proof}

\subsection{Examples of the one-register circuit}\label{sec:checks}

\emph{A qubit toric code in four levels.}
Take $\Lambda=\Z^2$, $R=S_4=\Z_4[x^{\pm1},y^{\pm1}]$, $d=(x-1,y-1)^{\mathsf T}$
and $r=(1-y,x-1)$, so $rd=0$. The qubit checks are $d$ and $r^\dagger$
modulo two. Embedding by $V$ gives
$\widehat{\varphi}_X=2d$ and $\widehat{\varphi}_Z^\dagger=\binom{r}{2I_2}$.
The old shifts already satisfy $v_i=2z_i$ in the new generators $z_1,z_2$.
Yet $[d]$ in $M_0=R^2/R(2d)$ is killed by two and is nonzero modulo two.
By Sec.~\ref{sec:alg-step}, this cokernel has no finite free resolution.

One more register per cell suffices. Impose $2w=-[d]$ by choosing $c=-d$.
Indeed $2c=-2d$ is an old check and $\widehat{\varphi}_Z^\dagger c=\binom{0}{-2d}$.
Prepare the register in $(|0\rangle+|2\rangle)/\sqrt2$ and apply Eq.~\eqref{eq:gate},
\begin{equation}
 (z,w)\longmapsto (z+d\,\rho(w),w),
 \qquad \rho(w_0+2w_1)=w_1+2w_0 .
 \label{sm:qubit-toric-gates}
\end{equation}
The old $X$ column is twice the new one. Removing it from
Eq.~\eqref{eq:extensionmatrices} leaves
\begin{equation}
 \varphi'_X=\begin{pmatrix}d\\2\end{pmatrix},\qquad
 (\varphi'_Z)^\dagger=\begin{pmatrix}r&0\\2I_2&-d\\0&2\end{pmatrix}.
\end{equation}
Adding two to $w$ changes $\rho(w)$ by $\pm1$. The two data shifts differ
by the old check $2d$. Both codes require even $w$. Then $2\rho(w)=w$,
so the output phase tests reduce to $rz=0$ and $2z=0$ since $rd=0$.
Since $x-1$ is a nonzerodivisor, $\varphi'_X$ is injective. The new cokernel
$M_1=\coker\varphi'_X$ has the free resolution
\begin{equation}
 0\longrightarrow R\xrightarrow{\, (x-1,\,y-1,\,2)^{\mathsf T}\,}
 R^3\longrightarrow M_1\longrightarrow0 .
\end{equation}

\emph{Why only one cokernel?}
Dualizing the column gives $0\to I_Z\to R^3\to R\to\Z_2\to0$,
where $I_Z=H^0(\mathbb D_R M_1)$ is the image of the final $Z$ checks
by local exactness. If $M'_Z=\coker\varphi'_Z$ had a finite free resolution, then
$I_Z=\ker(R^3\to M'_Z)$ would have finite projective dimension.
The sequence would then give $\Z_2$ finite projective dimension over
$\Z_4$, since $R$ is free over $\Z_4$. Yet multiplication by two gives
a periodic resolution with $\Tor_i^{\Z_4}(\Z_2,\Z_2)\cong\Z_2$ for every $i>0$.

\emph{Why the gate can be non-Clifford.}\label{sm:b:phantoms}
For $\Lambda=\Z$ take $R=S_{p^2}=\Z_{p^2}[x^{\pm1}]$,
$u=x^{-1}-1$, and start with two ancillary registers in the
state of Eq.~\eqref{sm:omega} per cell. Use the second as the
control and set $c=-u$. Equations~\eqref{eq:extensionmatrices}
and~\eqref{eq:gate} give
\begin{equation}
 \varphi'_X=\begin{pmatrix}p&u\\0&p\end{pmatrix},
 \qquad
 (\varphi'_Z)^\dagger=\begin{pmatrix}p&-u\\0&p\end{pmatrix},
 \qquad
 (v,z)\longmapsto\bigl(v+u\rho(z),z\bigr)\pmod{p^2}.
 \label{eq:examplechecks}
\end{equation}
This is the chain of Ref.~\cite{song2026}, Appendix~F. On a
two-cell ring take $v=0$, $z_1=(p-1,0)$ and $z_2=(1,0)$.
The separate corrections sum to zero modulo $p^2$, whereas their
combined input gives $u(1,0)\ne0$. The permutation fixes the origin
and fails additivity. A permutation normalizing the cyclic Pauli
group must be affine, so this gate is non-Clifford.

The same chain is easy to disentangle in prime digits. Listing low digits
first within each register, write $v=a+pb$ and $z=f+pg$. The $X$ orbits fix $f$ and $a-ug$ modulo
$p$ and vary $b,g$ freely. The phase tests set these two fixed
labels to zero. Thus
\begin{equation}
 (a,b,f,g)\longmapsto(a-ug,b,f,g)\pmod p
 \label{sm:b:phantomchaingate}
\end{equation}
transports both projectors to those of two independent
$|0\rangle_p\otimes |+\rangle_p$ pairs. One on-site addition
and one neighboring subtraction suffice.

% =======================================================================
% E. Proof of Theorem 2
% =======================================================================
\section{Proof of Theorem 2 --- Fixed-cell decomposition}
\label{sm:recovery}
\label{em:recovery}
Fix $\Lambda\subseteq\Z^D$ of finite index with $D\ge2$. Take $\sigma=X$
and assume the layers $E^j=E_X^j$ are finite and fixed pointwise by $\Lambda$.
Write $R=\Z_N[\Lambda]$ and $S=\Z[\Lambda]$. Let $G(r\Lambda)$ be the logical $Z$ group
in Eq.~\eqref{eq:logical-letter}. Exchanging $X$ and $Z$ leaves the test
unchanged. The Pauli commutator pairs the two logical groups perfectly,
so they have the same cyclic factors on each torus. The target also
remains a toric stack, since exchanging the checks interchanges boundaries
and coboundaries on complementary cells of the dual lattice.
The split target is $\mathcal T_E=\bigotimes_{j=1}^{D-1}\TC_j(E^j)$,
with logical group $W=\bigoplus_{j=1}^{D-1}(E^j)^{\oplus\binom Dj}$.

Suppose $\Code\sim_{\mathrm{st},\Lambda}\mathcal T$ with all factors on the
cell lattice $\Lambda$. Each nontrivial factor contributes a register to
every cell, so only finitely many can occur.
Section~\ref{sm:vacuum} gives exact transport of the joint ground-space
projector on every sufficiently large torus $\Z^D/(r\Lambda)$. The unitary
and its inverse enlarge supports by a distance independent of $r$.
These are the only circuit properties used for necessity.

\subsection{Constructing the toric stack}
\label{sm:b:torictarget}

\emph{Which layers can occur?}
By local exactness, $\varphi_Z^\dagger$ induces an embedding of $M_X$ into a free module.
Let $K$ be the cokernel of this embedding over $R$.
Then $\Ext_R^D(\overline{M_X},R)\cong\Ext_R^{D+1}(\overline K,R)=0$
by Sec.~\ref{sec:coefficient}. Hence only degrees $1\le j<D$ occur.

\emph{One toric factor per layer.}
For a cyclic factor $A=\Z_{p^t}$ of $E^j$, the checks of $\TC_j(A)$
are the cellular coboundary $\partial^{j-1}$ and $(\partial^j)^\dagger$.
The cellular cochain complex over $S_{p^t}$ is Koszul on the regular
sequence $x_i^{-1}-1$. Its segment through degree $j<D$ resolves
$\coker\partial^{j-1}$. Inverting translations and dualizing gives
sole positive cohomology $A$ in degree $j$, with trivial translations.
Since $N$ kills $E^j$, each cyclic order $p^t$ divides $N$.
Embedding every factor $\TC_j(\Z_{p^t})$ into $\Z_N$ via $V$
(Secs.~\ref{sec:thickening}--\ref{sec:embedding-profile}) and taking
their block-diagonal check sum (or the trivial $\Z_N$ product code
with $\varphi_X=0,\varphi_Z=I_R$ if all $E^j=0$) produces a single
$\Z_N$ topological CSS code $\widehat{\mathcal T}_E$ stably equivalent
to $\mathcal T_E$ with $\F_X(\widehat{\mathcal T}_E)\simeq_S\bigoplus_j E^j[-j]$.
If $\F_X(\Code)$ splits, Theorem~\ref{thm:integral} gives a $\Lambda$-invariant
FDLU from $\Code$ to $\widehat{\mathcal T}_E$. Applying $J^\dagger$ to all embedded
factors in one final $\Lambda$-invariant round yields
$\Code\sim_{\mathrm{st},\Lambda}\mathcal T_E$.

\subsection{Recovering the logical group from coordinate slabs}
\label{sm:b:slabs}

For a region $\Omega$, let $\mathcal A(\Omega)$ be the linear span of
operators supported in $\Omega$, compressed to the ground space.
For a CSS code the Paulis on $\Omega$ span all local operators.
Those violating a check compress to zero. The rest span the algebra
of logical Paulis with representatives in $\Omega$.
Logical Paulis form an orthogonal operator basis, and each normalizes
every regional algebra. Product ancillas contribute only scalar
expectation values.

\begin{lemma}[Logical-group recovery]
\label{lem:recovery}
Suppose a CSS code and a fixed untwisted toric stack are related by
exact stabilized projector transport on a torus large compared with the support
expansion of the implementing unitary and its inverse. Their abstract logical $Z$
groups are isomorphic.
\end{lemma}

\begin{proof}
Write $[D]=\{1,\ldots,D\}$ and combine the target groups in degree $j$
into $B_j$. Label the target logical registers by the nonempty proper
subsets $K\subset[D]$, with register $\mathbb C[B_{|K|}]$.
This follows by splitting each circle chain complex into contractible
pairs, a vertex, and a full loop, and tensoring the splittings.
On register $K$ denote all character operators by $Z_K$ and all shifts
by $X_K$.

The logical algebra of a slab normal to direction $i$ is
\begin{equation}
 \mathcal A_i=
 \operatorname{alg}\{Z_K:i\notin K;\ X_K:i\in K\}.
 \label{em:slab}
\end{equation}
Characters act on coordinate cycles along $K$, and shifts have
dual representatives along the complementary directions. Each listed
operator can be placed inside the slab or translated entirely outside it.
The listed operators generate a maximal abelian algebra, one diagonal
algebra per register in the character or Fourier basis. Exterior
representatives force every compressed interior operator to commute with
that algebra, proving Eq.~\eqref{em:slab}.

Choose the slab width greater than the support expansion in both
directions, including cell offsets. Inverse conjugation carries narrow
target representatives into the source slab. Forward conjugation maps
the source slab into a wider target slab with the same algebra.
Consequently, all source slab algebras are identified simultaneously
with Eq.~\eqref{em:slab}.

The transported source logical Paulis form another orthogonal basis
$P_a$ of target logical operators, labeled by
$\mathcal P=G\oplus\widehat G$, where
$\widehat B=\Hom(B,U(1))$. Each $\mathcal A_i$ is spanned by a subset
of this basis, and every $P_a$ normalizes every $\mathcal A_i$.
For a proper subset $I\subset[D]$, set
\begin{align}
 \mathcal A(I)&=\bigcap_{i\notin I}\mathcal A_i,&
 H_I&=\{a:P_a\in\mathcal A(I)\},\label{em:intersection}\\
 L_J&=B_{|J|}\oplus\widehat B_{D-|J|},
 &&\varnothing\ne J\subseteq I.
\end{align}
Intersections correspond to intersections of basis subsets. In the source
basis $\mathcal A(I)$ is spanned by $H_I$. In the target basis it is
generated by $Z_J,X_{J^c}$ for nonempty $J\subseteq I$, and is the full
function algebra on variables $x_J\in L_J$. No complementary pair occurs
twice because $I$ is proper. Use compatible origins for these variables.

For $a\in H_I$, let $f_a$ be the unit-modulus function representing
$P_a$. If $i\in J$, the operators $X_J$ and $Z_{J^c}$ belong to
$\mathcal A_i$ and implement every shift $T$ of $x_J$ alone. Hence
\begin{equation}
 P_aTP_a^{-1}T^{-1}\in
 \mathcal A_i\cap\mathcal A(I)=\mathcal A(I\setminus\{i\}).
 \label{em:ratio}
\end{equation}
The function ratio on the left is independent of $x_J$. Setting the other
variables to zero therefore gives a character after normalization.
The resulting homomorphism is
\begin{equation}
 \begin{split}
 \theta_I:H_I&\longrightarrow
          \prod_{\varnothing\ne J\subseteq I}\widehat L_J,\\
 a&\longmapsto
 \left(\frac{f_a(0,\ldots,x_J,\ldots,0)}{f_a(0)}\right)_J.
 \end{split}
 \label{em:characters}
\end{equation}
The ratio removes the scalar ambiguity of Pauli representatives.

For nonempty $I$, the restrictions of the $f_a$ span all functions
of $x_I$. Since distinct characters are linearly independent,
the $J=I$ component is onto. On $H_J$ for $J\subsetneq I$,
the map is $\theta_J$ extended by trivial characters. Induction from
$H_\varnothing=0$ gives surjectivity onto the full product. Its order
equals $\dim\mathcal A(I)=|H_I|$, so $\theta_I$ is an isomorphism.

Let $T_J\subseteq H_J$ be the inverse image of the $\widehat L_J$
factor alone. Compatibility makes each $H_I$ the direct sum of $T_J$
over nonempty $J\subseteq I$. All slabs together generate the full
matrix algebra, since both $K$ and $K^c$ are nonempty. Thus the $T_J$
generate $\mathcal P$. Their orders multiply to the square of the
target ground-space dimension, equal to $|\mathcal P|$, so
we obtain the direct sum
\begin{equation}
 G\oplus\widehat G
 \cong\bigoplus_{\varnothing\ne J\subsetneq[D]}\widehat L_J
 \cong G_{\mathcal T}\oplus\widehat G_{\mathcal T}.
 \label{em:doublegroup}
\end{equation}
A finite abelian group and its dual have the same cyclic factors.
Halving every prime-power multiplicity proves
$G\cong G_{\mathcal T}$.
\end{proof}

% =======================================================================
% E. Continued. Logical groups and splitting
% =======================================================================
\subsection{The logical group as derived coinvariants}
\label{sm:a:logicalgroup}
\label{sm:a:detector}

On the torus $\Z^D/(r\Lambda)$, grouping sites into cells indexed by
$\Lambda/(r\Lambda)$ simply relabels the checks. Section~\ref{sec:result}
identifies the profile of the grouped code with the restricted profile.

Set $T_r=\Z[\Lambda/(r\Lambda)]$. For an integral complex $Y$, define
\begin{equation}
 \Phi_r(Y)=T_r\otimes^{\mathbf L}_S Y,
 \label{sm:a:coinvariants}
\end{equation}
viewed as a complex of abelian groups. Since $S$ is free over
$\mathbb Z[r\Lambda]$ and
$T_r\cong S\otimes_{\mathbb Z[r\Lambda]}\mathbb Z$,
this amounts to restricting $Y$ to $r\Lambda$ and taking derived
coinvariants.

For the grouped code we claim that
\begin{equation}
 G(r\Lambda)\cong H^0\Phi_r(\F_X).
 \label{sm:a:logicalformula}
\end{equation}
Resolve the grouped $X$-check cokernel by free modules over
$R$ and apply the dual with translation inversion.
The resulting cochain complex $C^\bullet$ starts in degree zero with
$\varphi_X^\dagger$, satisfies $H^0(C^\bullet)=\operatorname{im}\varphi_Z$
by local exactness, and has positive truncation $\F_X$ after
restriction to $S$.

Choose a basis $x_1,\ldots,x_D$ of $\Lambda$.  The Koszul resolution of
$T_r$ on $x_1^r-1,\ldots,x_D^r-1$ has length $D$.  This sequence is
regular both over $S$ and modulo $N$ because each successive relation
is monic in a new Laurent variable, with invertible constant term.
Tensoring the resolution with a free term of $C^\bullet$ therefore
has only its ordinary periodic reduction as homology in degree zero.
The finite Koszul width justifies this termwise computation even if
the free resolution defining $C^\bullet$ is unbounded.  Applying
$\Phi_r$ to the truncation triangle gives the exact sequence
\begin{equation}
 (\operatorname{im}\varphi_Z)\otimes_S T_r
 \longrightarrow \ker\bigl((\varphi_X^\dagger)_{r\Lambda}\bigr)
 \longrightarrow H^0\Phi_r(\F_X)
 \longrightarrow 0.
 \label{sm:a:actualimages}
\end{equation}
The first map has exactly the actual periodic $Z$-check image.
This proves Eq.~\eqref{sm:a:logicalformula} without assuming that
kernels commute with periodic reduction.

\subsection{A coprime period detects splitting}
\label{sm:a:coprimeperiod}

\begin{lemma}[Detection at a coprime period]
\label{sm:a:coprimelemma}
Let $Y\in\mathsf D(S)$ have cohomology $E^j$ only in degrees
$1\le j<D$.  Assume that these groups are finite, killed by $N$, and
have trivial $\Lambda$ action.  Set
\begin{equation}
 W=\bigoplus_{j=1}^{D-1}(E^j)^{\oplus\binom Dj}.
 \label{sm:a:splitgroup}
\end{equation}
If $H^0\Phi_r(Y)\cong W$ for one positive integer $r$ coprime to $N$,
then $Y\simeq\bigoplus_j E^j[-j]$ in $\mathsf D(S)$.
\end{lemma}

\begin{proof}
We first record two Koszul calculations.  For trivial $\Lambda$-modules
$U,V$ that are finite as abelian groups, put
$\Lambda^\vee=\operatorname{Hom}_{\mathbb Z}(\Lambda,\mathbb Z)$.  For
$b\ge1$,
\begin{align}
 \operatorname{Ext}^{b}_S(U,V)
 &\cong
 \left(\bigwedge^b\Lambda^\vee\otimes_{\mathbb Z}
       \operatorname{Hom}_{\mathbb Z}(U,V)\right)
 \notag\\[-2pt]
 &\quad\oplus
 \left(\bigwedge^{b-1}\Lambda^\vee\otimes_{\mathbb Z}
       \operatorname{Ext}^{1}_{\mathbb Z}(U,V)\right),
 \label{sm:a:extdecomposition}\\
 \Phi_r(U)
 &\simeq\bigoplus_{a=0}^D
       \left(\bigwedge^a(r\Lambda)\otimes_{\mathbb Z}U\right)[a].
 \label{sm:a:layercoinvariants}
\end{align}
Tensor the spatial Koszul resolution with a two-term free integer
resolution of $U$.  The spatial differential vanishes after mapping
to $V$ or taking coinvariants over the appropriate lattice, which
gives both formulas.

Restriction from $\Lambda$ to $r\Lambda$ multiplies an exterior-degree-$a$
class by $r^a$ in the corresponding bases.  Indeed, the comparison
of resolutions sends the $i$th generator to
$(1+x_i+\cdots+x_i^{r-1})$ times the original generator and extends by
exterior products. On a trivial target each coefficient acts by $r$.
After coinvariants, a basis form $\omega$ acts by contraction
$\iota_\omega$ tensored with the associated integer morphism.
Explicitly, lift the latter to a closed map $f$ of degree
$\epsilon=0$ or $1$ between the two-term integer resolutions.  With
the spatial factor first, its action on exterior degree $l$ is
$(-1)^{\epsilon l}\iota_\omega\otimes f$, up to the orientation of
$\omega$.  Contractions anticommute with the Koszul boundary, so this
map is closed, and augmentation gives the class in
Eq.~\eqref{sm:a:extdecomposition}.

These contraction maps detect every coefficient on exterior degree
$j$ whenever $a\le j\le D$.  Given an $a$-element index set $I$,
choose a disjoint $(j-a)$-element set $J$.  The matrix entry from
$I\cup J$ to $J$ isolates the coefficient indexed by $I$, up to sign.

Now set
\begin{equation}
 Y_j=\tau_{\le j}Y,\qquad L_j=H^0\Phi_r(Y_j),\qquad
 W_j=(E^j)^{\oplus\binom Dj}.
\end{equation}
Apply $\Phi_r$ to each truncation triangle
\begin{equation}
 Y_{j-1}\longrightarrow Y_j\longrightarrow E^j[-j]
 \xrightarrow{\delta_j}Y_{j-1}[1].
 \label{sm:a:truncationtriangle}
\end{equation}
The long exact sequence expresses $L_j$ as an extension of a
subgroup of $W_j$ by a quotient of $L_{j-1}$.  Hence
$|L_j|\le |L_{j-1}||W_j|$.  Since $L_0=0$ and
$L_{D-1}\cong W$, every bound is saturated.  The adjacent connecting
maps vanish, and each step is a short exact sequence
\begin{equation}
 0\longrightarrow L_{j-1}\longrightarrow L_j
 \longrightarrow W_j\longrightarrow0.
 \label{sm:a:extension}
\end{equation}
For every prime power $t$, left exactness of taking elements killed
by $t$ gives
$|L_j[t]|\le |L_{j-1}[t]||W_j[t]|$.  The final isomorphism with $W$
again forces equality at every step.  Decompose $W_j$ into cyclic
prime-power summands.  Each generator of order $t$ lifts to an element
of $L_j[t]$, and these lifts define a section of
Eq.~\eqref{sm:a:extension}.  Thus these abelian extensions split.

Inductively suppose that $Y_{j-1}$ splits over the original ring
$S$.  The component of $\delta_j$ landing in $E^i[1-i]$ has
degree $b=j-i+1$, where $2\le b\le j$.  Its exterior-degree-$b$
part in Eq.~\eqref{sm:a:extdecomposition} maps $W_j$ to the
exterior-degree-$(i-1)$ summand of $H^1\Phi_r(Y_{j-1})$. This map
vanishes by Eq.~\eqref{sm:a:extension}.  Its exterior-degree-$(b-1)$
part is the corresponding component of the abelian extension class
of that sequence.  To see the latter assertion, pull the triangle
after coinvariants back along
$W_j[0]\to\Phi_r(E^j[-j])$ and push it out along
$\Phi_r(Y_{j-1})\to L_{j-1}[0]$, using the lower splitting.  Both
operations induce the identity on the two ends of the degree-zero
short exact sequence and therefore an isomorphism in its middle.
The resulting triangle represents Eq.~\eqref{sm:a:extension}, whose
class is zero.

The contraction test therefore kills every coefficient of $\delta_j$
after multiplication by $r^b$ or $r^{b-1}$.  These powers are
invertible on the relevant Hom and Ext groups, which are killed by
$N$.  Hence $\delta_j=0$ already over $S$.  Induction proves
the lemma.
\end{proof}

\subsection{Necessity and the two-torus test}
\label{em:periods}

For a split profile, the Koszul differential vanishes on each layer.
Equations~\eqref{sm:a:logicalformula} and~\eqref{sm:a:layercoinvariants}
then give $G(r\Lambda)\cong W$ at every period. Even for a nonsplit
profile at $\Lambda$, we have
\begin{equation}
 N\mid r\quad\Longrightarrow\quad G(r\Lambda)\cong W.
 \label{sm:multiple-period}
\end{equation}
Indeed, apply Theorem~\ref{sm:c:upper-bound} with $\Lambda$ as the starting
lattice. In any basis of $\Lambda$, the cell $N\Lambda$ has all Smith factors
equal to $N$, so the integral $X$ profile splits there. For $N\mid r$ it
remains split upon restriction to $r\Lambda\subseteq N\Lambda$. Taking
derived coinvariants gives Eq.~\eqref{sm:multiple-period}.

Suppose a stable decomposition exists at $\Lambda$.
By Sec.~\ref{sm:vacuum} and Lemma~\ref{lem:recovery}, the logical
group $G(r\Lambda)$ is then constant up to isomorphism for all sufficiently large $r$.
A large multiple of $N$ identifies this group with $W$. At a large
period coprime to $N$, Eq.~\eqref{sm:a:logicalformula} and
Lemma~\ref{sm:a:coprimelemma} force $\F_X$ to split.

Taking $r=1$ in Lemma~\ref{sm:a:coprimelemma} and $r=N$ in
Eq.~\eqref{sm:multiple-period} gives the two-torus test for $\F_X$.
Corollary~\ref{cor:simultaneous-splitting} extends the test to $\F_Z$
and to the total profile. For either $\sigma=X$ or $Z$,
\begin{equation}
 \F(\Code)\text{ splits}
 \quad\Longleftrightarrow\quad
 \F_\sigma(\Code)\simeq_S\bigoplus_j E_\sigma^j[-j]
 \quad\Longleftrightarrow\quad G(\Lambda)\cong W
 \quad\Longleftrightarrow\quad G(\Lambda)\cong G(N\Lambda).
 \label{sm:finite-test}
\end{equation}
The two small tori enter only the calculation of $G$.
The circuit in Theorem~\ref{thm:recognition} acts on the infinite lattice.

\emph{What if translations permute excitation types?}
Suppose only that the $X$ layers are finite. Choose $q\ge1$ so that
$q\Lambda$ fixes them pointwise. Applying Sec.~\ref{sm:b:torictarget} at
that cell gives the same degree range $1\le j<D$, and
Eq.~\eqref{sm:multiple-period} gives $G(r\Lambda)\cong W$ whenever $qN\mid r$.
Applying $\Phi_r$ to the successive truncation triangles of $\F_X$ gives, by Eq.~\eqref{sm:a:logicalformula},
\begin{equation}
 |G(r\Lambda)|\le\prod_j |H^{-j}\Phi_r(E^j)|
 \le\prod_j |E^j|^{\binom Dj}=|W|.
\end{equation}
Each middle factor counts the homology of the Koszul complex on $x_i^r-1$
at exterior degree $j$. Now take $r\equiv1\pmod q$. If some $x_i$ acts
nontrivially on $E^j$, then $x_i^r-1=x_i-1\ne0$ on this layer.
The outgoing differential on a $j$-tuple
containing $i$ is nonzero, so the second inequality is strict.
The two sequences of periods then have different degeneracies, ruling out
a fixed toric target. In particular, $G(\Lambda)\cong G(qN\Lambda)$
forces trivial action by taking $r=1$. Once the action is trivial,
Eqs.~\eqref{sm:multiple-period} and~\eqref{sm:finite-test} make this a necessary and sufficient test.

\subsection{Prime qudits and gapped paths at a fixed cell}
\label{sm:gapped-cell}

\emph{Why Clifford gates suffice for prime qudits.}
Take $\sigma=X$ in Theorem~\ref{thm:recognition}, so
$\Code\sim_{\mathrm{st},\Lambda}\mathcal T$ is equivalent to the
two-torus test~\eqref{eq:twotoritest}. For $N=p$ prime,
$G(\Gamma)$ is an $\mathbb F_p$-vector space for every period lattice $\Gamma$.
By Eq.~\eqref{sm:multiple-period}, Eq.~\eqref{eq:twotoritest}
therefore reduces to
\begin{equation}
 \log_p\GSD(\Lambda)=\sum_{j=1}^{D-1}\binom Dj\dim_{\mathbb F_p} E_X^j .
\end{equation}
By Corollary~1 and Theorem~1 of Ref.~\cite{he2026}, this maximal count is
equivalent both to native splitting over $\mathbb F_p[\Lambda]$
and to stable CSS-preserving Clifford
decoupling at $\Lambda$. Exchanging the two check types gives the $Z$ version.

\smallskip
\emph{Which paths?}
For any $N$, fix the same cell $\Lambda$ throughout. After adding periodic
product ancillas, let $H_t$, $0\le t\le1$, be a $\Lambda$-invariant path of
uniformly bounded interactions of common finite range. A branch $\omega_t$
joins the two infinite-lattice vacua. We impose the regularity conditions of
Ref.~\cite{btw2025}, Definition~3.1, including continuous differentiability of
the interaction and a uniform derivative bound on the states. The bulk gap
means that for some $g>0$, all $t$, and every local $A$,
\begin{equation}
 \omega_t(A^\dagger[H_t,A])\ \ge\
 g\big(\omega_t(A^\dagger A)-|\omega_t(A)|^2\big).
\end{equation}
Local observables form a core for finite-range interactions.
The bulk hypothesis requires no information about gaps on finite tori.

\smallskip
\emph{Transport to large tori.}
The spectral flow of Ref.~\cite{btw2025}, Theorem~3.2, transports the vacua.
Its generator respects $\Lambda$ since it filters the evolution of $\dot H_t$
under $H_t$. Differences of successive local approximations give translated
terms on boxes $B_l(x)$ of radius $l$ with norms decaying faster than any
power of $l$. On the $r^D$-cell torus, keep radii $l<r/8$ and repeat the
terms periodically. This defines a torus unitary $U_r$ carrying states forward.
Set $s=\lfloor\sqrt r\rfloor$.

In either direction the Lieb--Robinson bound~\cite[Thm.~3.1 and Cor.~4.4]{nsy2019}
allows us to truncate the image of any norm-one operator on $X$ to its
$s$-neighborhood with error $O(r^{-\infty})$, meaning faster than any inverse
power of $r$. The support factors grow at most polynomially in $r$.
For a fixed check, the bulk and torus evolutions agree to this accuracy.
Compare both with the evolution in the same radius-$s$ box around the check. With the check at the origin, an omitted term in Duhamel's formula
either has $l\ge s/4$ or lies at distance at least $s/3$ for large $r$.
The interaction tails and the commutator estimate bound its contribution by
$C_k(1+l)^{-k}(1+\operatorname{dist}(0,B_l(x)))^{-k}$ for every $k$.
Summing over the omitted terms gives $O(r^{-\infty})$.

\smallskip
\emph{Recover the entire ground space.}
Let $P_r,Q_r$ be the input and target ground projectors. Every torus code
state agrees with the bulk vacuum on an $O(s)$ box. Indeed, the argument
of Sec.~\ref{sm:vacuum} still applies since the box and all checks meeting
it lift together. Any Pauli there either violates a check or lifts to a
finite product of checks up to phase, an identity that descends modulo the periods.
Thus each transported input check projector $p_a$ has expectation
$1-O(r^{-\infty})$ on every target ground vector. Since $1-P_r\le\sum_a(1-p_a)$,
\begin{equation}
 \|(1-U_rP_rU_r^\dagger)Q_r\|^2
 \le\sum_a\|Q_rU_r(1-p_a)U_r^\dagger Q_r\|=O(r^{-\infty}).
\end{equation}
The inverse gives $\|(1-Q_r)U_rP_r\|=O(r^{-\infty})$. Hence
$P'=U_rP_rU_r^\dagger$ satisfies $\|P'-Q_r\|=O(r^{-\infty})$.
Multiplying $U_r$ on the left by the unitary polar factor of
$Q_rP'+(1-Q_r)(1-P')$ gives exact transport with an $O(r^{-\infty})$ correction.

\smallskip
\emph{Recover the group.}
The common ground dimension $b$ is constant. If $G(r\Lambda)\not\cong
G_{\mathcal T}$ for infinitely many $r$, choose a subsequence with a fixed
abstract input group $G$ of order $b$. Identify the input ground space with
$\mathbb C[\widehat G]$ in the CSS coset basis and use the toric coordinates
of Lemma~\ref{lem:recovery} on the target. Each input slab algebra of width
$r/4$ is spanned by a subset of $b^2$ logical Weyl operators.
Pass to a subsequence on which all $D$ subsets are fixed and the corrected
logical unitaries converge in $U(b)$. Since $s/r\to0$, each source slab algebra
maps up to vanishing error into the corresponding target algebra of width $r/2$, and the target
generators of width $r/8$ pull back into the source slab to the same accuracy.
The target algebras are independent of these widths. The limiting unitary
therefore identifies all $D$ slab algebras simultaneously. The algebraic part of
Lemma~\ref{lem:recovery} gives $G(r\Lambda)\cong G_{\mathcal T}$ on this
subsequence, a contradiction. Section~\ref{em:periods} now forces splitting.

\smallskip
\emph{Constructing a gapped path from splitting.}
Give each violated check unit energy, including the ancilla checks.
First conjugate $H_{\Code}$ by the continuous $\Lambda$-invariant evolution $V_t$ of Theorem~\ref{thm:integral}.
At $V=V_1$ the full ground projector is $Q_r$ on every compatible torus.
Both endpoint Hamiltonians of the following interpolation annihilate $Q_r$, and
\begin{equation}
 (1-u)VH_{\Code}V^\dagger+uH_{\mathcal T}\ \ge\ 1-Q_r,
 \qquad 0\le u\le1 .
\end{equation}
For local $A$, this proves the bulk gap since $Q_r A Q_r=\omega_1(A)Q_r$
for all sufficiently large $r$. Both segments have uniformly finite range
and preserve $\Lambda$ (Sec.~\ref{sm:vacuum}). Smooth the time parameters at the join.

% =======================================================================
% F. Proof of Theorem 3
% =======================================================================
\section{Proof of Theorem 3 --- Periodic toric decompositions suffice}
\label{sm:periodic}

Suppose $\Code\sim_{\mathrm{st}}\mathcal T$. We first show that locality
forces the toric stack $\mathcal T$ to be finite.
A stable Clifford circuit puts the factors on the unit lattice.
The composite circuit may still be aperiodic.
We then construct a periodic decomposition $\Code\sim_{\mathrm{st},\Lambda}\mathcal T'$.
Both the circuit and the stack may change. We omit trivial factors throughout.

\subsection{Why the toric stack is finite}
\label{sm:finite-stack}

\emph{Toric factors.}
A finite abelian label group gives one factor per cyclic summand.
The code $\TC_j(\mathcal K;\Z_n)$ realizes untwisted $\Z_n$ $j$-form gauge theory~\cite{pacewen2023}.
Place one $n$-level qudit on each $j$-cell and orient each cell once. The $Z$ and $X$ checks are the columns of
$\partial_{j+1}$ and $\partial_j^{\mathsf T}$, respectively~\cite{vranafarkas2019}.
For $1\le j<D$, the finite-support logical groups vanish since
$H_j(\mathbb R^D;\Z_n)=H_c^j(\mathbb R^D;\Z_n)=0$, where $c$ denotes compact support.
Thus the vacuum is unique (Sec.~\ref{sm:vacuum}).

\smallskip
\emph{Geometry.}
Each $\mathcal K_i$ is a locally finite straight triangulation of $\mathbb R^D$
or the image of the cubical grid under a homeomorphism of $\mathbb R^D$ with each
cell in the convex hull of its vertices. Place each qudit at its face barycenter
for simplices or at its base vertex in grid coordinates for cubes, up to a common
rounding error $\delta$ on $\Z^D$. No period or bound on cell diameters is assumed.

\smallskip
Could we fit infinitely many toric codes on increasingly sparse lattices?
Indeed, the grids $2^{n-1}e_1+2^n\Z^D$, $n\ge1$, use disjoint sets of sites.
We show why an FDLU cannot produce this arrangement.

\smallskip
\emph{Factorization at large distances.}
Let $d$ bound the diameters of the input checks and $r$ the propagation
radius of the circuit in both directions. Use the maximum norm on the physical lattice.
Consider two input Paulis on finite supports more than $d$ apart.
No check meets both supports. If a check detects one of the Paulis,
it also detects their product. Both then have zero expectation. Otherwise each Pauli
is a stabilizer up to phase by Eq.~\eqref{eq:exactness}.
In either case the expectation of the product factorizes.
Expansion in Paulis extends this conclusion to all local observables,
and product-state ancillas preserve it.

The output vacuum is the product of the toric vacua and the ancillary states.
Pulling local observables back through the circuit using Eq.~\eqref{sm:vacuum-equality} gives
\begin{equation}
 \langle O_1 O_2\rangle_{\mathcal T}
 =\langle O_1\rangle_{\mathcal T}\langle O_2\rangle_{\mathcal T}
 \quad\text{if}\quad
 \operatorname{dist}(\operatorname{supp}O_1,\operatorname{supp}O_2)>d+2r .
\end{equation}

\smallskip
\emph{An elementary check cannot split into distant pieces.}
In a factor $\TC_j(\mathcal K;\Z_n)$, take the $Z$ check on the boundary of an elementary
$(j+1)$-cell, with exponents $\pm1$ fixed by orientation.
The full check has expectation one. Every nonempty proper
subproduct has expectation zero. Indeed, the face adjacency graph is connected,
so an included and an omitted $j$-face share a $(j-1)$-face. At that face
the two incidence signs no longer cancel, so the corresponding $X$ check
detects the subproduct.

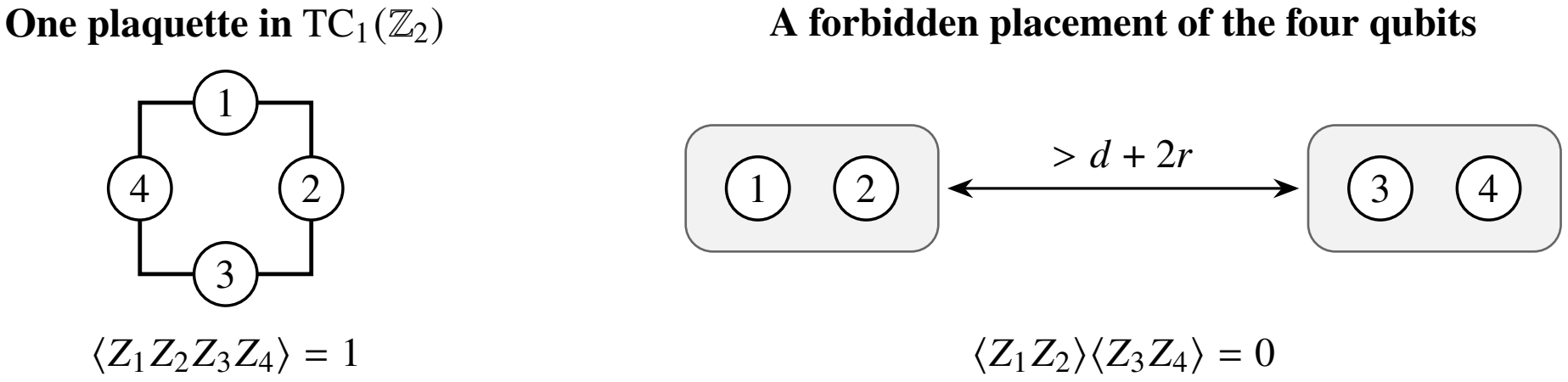
\begin{center}
\colorlet{checkink}{.}
\begin{tikzpicture}[x=1pt,y=1pt,draw=checkink,text=checkink,
  font=\small,>=Stealth,
  q/.style={circle,draw=checkink,line width=.65pt,fill=white,
            inner sep=0pt,minimum size=14pt},
  pair/.style={rounded corners=6pt,draw=checkink!60,
               fill=checkink!5,line width=.5pt}]
 \node[font=\small\bfseries] at (0,36) {One plaquette in $\TC_1(\Z_2)$};
 \draw[line width=.9pt] (-19,-19) rectangle (19,19);
 \node[q] at (0,19) {1};
 \node[q] at (19,0) {2};
 \node[q] at (0,-19) {3};
 \node[q] at (-19,0) {4};
 \node at (0,-37) {$\langle Z_1Z_2Z_3Z_4\rangle=1$};
 \begin{scope}[shift={(199,0)}]
  \node[font=\small\bfseries] at (0,36) {A forbidden placement of the four qubits};
  \draw[pair] (-97,-14) rectangle (-41,14);
  \draw[pair] (41,-14) rectangle (97,14);
  \node[q] at (-81,0) {1};
  \node[q] at (-57,0) {2};
  \node[q] at (57,0) {3};
  \node[q] at (81,0) {4};
  \draw[<->,line width=.6pt] (-39,0) -- (39,0)
     node[midway,above=1pt] {$>d+2r$};
  \node at (0,-37) {$\langle Z_1Z_2\rangle\langle Z_3Z_4\rangle=0$};
 \end{scope}
\end{tikzpicture}
\end{center}

In general, join two registers of this check when their physical distance
is at most $\xi=d+2r$. A disconnected graph would force the full
expectation to vanish. Thus a check on $b$ registers has diameter at most $(b-1)\xi$.

\smallskip
\emph{From register positions to cell diameters.}
Every edge $uv$ lies in a $(j+1)$-cell since $j<D$.
For a simplex the $j+2$ facets carry the check. The barycenters of the
facets omitting $u$ and $v$ differ by $(v-u)/(j+1)$. Thus
\begin{equation}
 \|u-v\|_\infty\le (j+1)\big[(j+1)\xi+2\delta\big].
\end{equation}
For a cubical grid choose the $(j+1)$-cube based at the lower endpoint
of the edge. Two opposite $j$-faces are based at $u$ and $v$.
The check has $2(j+1)$ registers, giving
$\|u-v\|_\infty\le(2j+1)\xi+2\delta$.
A simplex has the diameter of its vertex set, and any two vertices of a
cube are joined by at most $D$ edges. In either case all cell diameters
are bounded by $H=D[(2D-1)\xi+2\delta]$, independently of the factor.

\smallskip
\emph{One ball meets every factor.}
In each factor, choose a closed $D$-cell containing the origin.
Any $j$-face of that cell contributes a qudit to the ball of radius
$H+\delta$ about the origin. Distinct factors use distinct qudits.
Local finiteness in this one ball proves Theorem~\ref{thm:periodic}(i).

\subsection{Putting the toric factors on the unit lattice}
\label{sm:change-toric-grid}

\begin{lemma}[Changing the cellulation]\label{lem:change-toric-grid}
Let $\mathcal K,\mathcal L$ be locally finite regular cellulations of $\mathbb R^D$
with uniformly bounded cell diameters. Place each qudit within a uniformly
bounded distance of its cell. For $1\le j<D$, a stable Clifford FDLU maps
$\TC_j(\mathcal K;\Z_n)$ to $\TC_j(\mathcal L;\Z_n)$, taking the $X$ and $Z$
stabilizer groups separately to their counterparts.
\end{lemma}

For triangulated surfaces, Ref.~\cite[Theorem~1]{lavasani2019} uses Pachner moves
under bounds on relative simplex densities. Here the number of cells per unit
volume can be unbounded.

\begin{proof}
We match $Z$ labels one degree at a time, from vertices to $j$-cells.
Write $\mathcal Z_k=\ker\partial_k$ for the finitely supported cellular
$k$-cycles of $\mathcal K$ over $\Z_n$, with $\partial_0$ summing vertex
coefficients. Use primes for $\mathcal L$. Contractibility gives
$\mathcal Z_k=\im\partial_{k+1}$, so $\mathcal Z_j$ is the group of $Z$-stabilizer
labels. Adding $|0\rangle$ or $|+\rangle$ ancillas near the cells appends a full
or zero block of $Z$ labels, respectively.

\smallskip
\emph{Matching kernels.}
Let $\pi:F\to V$ and $\pi':F'\to V$ have the same image, with $F,F'$ free
modules of register labels. Choose lifts $\pi f=\pi'$ and $\pi'f'=\pi$.
On $(v,z)\in F\oplus F'$, the two additions in Eq.~\eqref{sm:matching-shears}
implement Schanuel's lemma~\cite[App.~D]{song2026},
\begin{equation}
 \ker\pi\oplus F'
 \xrightarrow{\ v\gets v-fz\ }
 \ker[\,\pi\ \pi'\,]
 \xleftarrow{\ z\gets z-f'v\ }
 F\oplus\ker\pi' .
\end{equation}
Follow the first arrow and reverse the second. For $\pi=\partial_0$ and
$\pi'=\partial'_0$, choose both lifts by sending each vertex to a nearby
vertex of the other grid. This gives a map $T_0$ matching the stabilized
vertex cycles. Bounded cell diameters give a uniform range for $T_0$ and its inverse.

\smallskip
\emph{From $(k-1)$-cycles to $k$-cycles.}
List the cycle block first on each side. Suppose the preceding map $T_{k-1}$
has bounded range in both directions and satisfies
\begin{equation}
 T_{k-1}(\mathcal Z_{k-1}\oplus P\oplus 0)=\mathcal Z'_{k-1}\oplus P'\oplus 0 ,
\end{equation}
where $P,P'$ are full blocks. For $k$-chains $x,y$ and $u\in P$, $u'\in P'$,
the two maps below therefore have the same image.
\[
 \begin{array}{c|c|c}
  \text{Grid} & \text{Map} & \text{Kernel}\\ \hline
  \mathcal K & \pi(x,u)=T_{k-1}(\partial_k x,u,0) & \mathcal Z_k\oplus 0\\
  \mathcal L & \pi'(y,u')=(\partial'_k y,u',0) & \mathcal Z'_k\oplus 0
 \end{array}
\]
The same two additions now match the stabilized $k$-cycles, giving $T_k$.

\smallskip
\emph{Why the lifts are local.}
A cycle whose cells lie in a ball bounds in the finite subcomplex formed by
the closed cells meeting the ball and their faces. Indeed, it bounds in the
ball in singular homology, which agrees with cellular homology on the subcomplex.
Passing from registers to whole cells enlarges the ball by a bounded amount.
Thus both maps admit uniformly nearby preimages (undo $T_{k-1}$ first for $\pi$).
Choosing one such preimage independently for each basis register gives
bounded-range lifts $f$ and $f'$. For $k=1$, the chain part of an edge
lift is a path joining the matched endpoints in a bounded ball.

\smallskip
\emph{The circuit.}
We implement only the final map $T_j$ on $Z$ labels. Local finiteness
makes each row finite, so we can apply $T_j^{-\mathsf T}$ to computational
labels by $z\gets z+f^{\mathsf T}v$ followed by $v\gets v-(f')^{\mathsf T}z$.
This Clifford circuit also matches the $X$ groups, since each is the
finite-support annihilator of its $Z$ group
(Sec.~\ref{sm:finite-stack}).
Group additions between the same two sites into one gate on finitely many
registers. We need no uniform bound on their number. The two blocks are
disjoint, so one round per offset suffices for each addition. For range
$s\in\mathbb N$ in the maximum norm, the depth is at most $2(2s+1)^D$.
\end{proof}

Apply Lemma~\ref{lem:change-toric-grid} to each factor with $\mathcal L$ the unit cubical lattice. The resulting stack
$\mathcal T_{\rm std}$ has the original degrees and cyclic orders.

\subsection{A local operator count under arbitrary FDLUs}
\label{sm:periodic-transport}

We now have $\Code\sim_{\mathrm{st}}\mathcal T_{\rm std}$ with both codes
translation invariant. The next lemma lets us transfer finiteness of the
excitation layers from the stack to the input code.

\begin{lemma}[Finiteness of excitation layers under stable FDLUs]\label{lem:finite-invariant}
Let $\Code$ and $\Code'$ be translation-invariant topological CSS codes with
$\Code\sim_{\mathrm{st}}\Code'$. All excitation layers of $\Code$
are finite if and only if all excitation layers of $\Code'$ are finite.
The circuit need not preserve translations or the CSS sectors.
\end{lemma}

Group the two codes into a common cell on the infinite lattice.
This leaves the underlying excitation groups unchanged (Sec.~\ref{sec:result}).

\emph{Which operators survive the nearby checks?}
For a finite region $U$, let $U^{+a}$ be its $a$-neighborhood in the maximum norm.
Let $\Pi_\Code(V)$ impose just the elementary checks centered in $V$, including the ancilla pins.
The number of independent operators on $U$ that survive the checks within distance $a$ is
\begin{equation}
 \nu_\Code(U,a)=\dim_{\mathbb C}
 \bigl\{\Pi_\Code(U^{+a})\,O\,\Pi_\Code(U^{+a}):\operatorname{supp}O\subseteq U\bigr\}.
 \label{sm:local-count}
\end{equation}
Product ancillas contribute only scalars. Widening the buffer can only decrease the count.
For example, place an independent qubit toric code in each horizontal $xy$ plane of $\Z^3$ (two qubits per cell, with infinite layer $E_X^1\cong\mathbb F_2[z^{\pm1}]$), and take $U$ to be the
four walls of a hollow square tube. A loop around the hole in each plane gives a separate
binary choice as long as the buffer leaves the hole open. The count grows with the height.
For a related example with a spherical shell, see Ref.~\cite[Remark~IV.7]{haah2016}.

\smallskip
Let $U$ range over unions of at most $2D$ axis-aligned boxes of arbitrary sizes and positions.
Section~\ref{sm:periodic-count} proves the following criterion, with both sectors included.
\begin{equation}
 \text{All excitation layers are finite}
 \quad\Longleftrightarrow\quad
 \sup_U\nu_\Code(U,a)<\infty\ \text{for some fixed }a .
 \label{sm:finite-count}
\end{equation}

\smallskip
\emph{Why an FDLU preserves the bound.}
Let $\alpha$ be the action of the FDLU taking $\Code$ to $\Code'$,
with propagation radius $r$ in both directions. For any output check projector $q$
centered at $x$, Eq.~\eqref{sm:vacuum-equality} gives
$\langle\alpha^{-1}(q)\rangle_\Code=\langle q\rangle_{\Code'}=1$.
Choose a fixed-radius box about $x$ containing the support of $\alpha^{-1}(q)$.
The projector $\alpha^{-1}(q)$ acts as the identity on the support of the reduced
input vacuum in that box.

By Sec.~\ref{sm:vacuum}, this support is exactly the common $+1$ subspace of
the product pins and the input stabilizers supported in the box. Up to translation, there are only
finitely many such stabilizers on the data registers. Express each as a finite
product of elementary checks. Since the \emph{input checks} repeat, one radius $b$
suffices at every site, regardless of how the gates vary.
For any finite $V$ we obtain
\begin{equation}
 \Pi_\Code(V^{+b})\le \alpha^{-1}\bigl(\Pi_{\Code'}(V)\bigr).
\end{equation}
If $\alpha(O)$ compresses to zero under $\Pi_{\Code'}(V)$, then $O$ compresses to zero under
$\Pi_\Code(V^{+b})$. Taking $V=U^{+(r+a)}$ and comparing kernels on the space of operators on $U$ gives
\begin{equation}
 \nu_\Code(U,r+a+b)\le \nu_{\Code'}(U^{+r},a).
 \label{sm:count-transport}
\end{equation}
A thickened union of $k$ boxes is still a union of at most $k$ boxes.
Thus a uniform bound for $\Code'$ gives one for $\Code$, and
applying Eq.~\eqref{sm:count-transport} to the inverse circuit gives
the converse. Together with Eq.~\eqref{sm:finite-count}, this proves
Lemma~\ref{lem:finite-invariant}. It remains to establish the criterion.

\subsection{How the local count detects all excitation layers}
\label{sm:periodic-count}

\emph{From operators to cycles.}
For $\sigma=X,Z$ let $\bar\sigma$ denote the other sector. Extend the presentations
of $M_\sigma$ and $M_{\bar\sigma}$ to free resolutions of finite rank in each degree.
Join the first to the adjoint of the second at the physical registers,
\begin{equation}
 \cdots\longrightarrow C_2^\sigma\longrightarrow C_1^\sigma
 \xrightarrow{\varphi_\sigma} C_0^\sigma
 \xrightarrow{\varphi_{\bar\sigma}^\dagger} C_{-1}^\sigma\longrightarrow C_{-2}^\sigma
 \longrightarrow\cdots .
\end{equation}
Suppress $\sigma$ and write $d_i:C_i\to C_{i-1}$. By construction and Eq.~\eqref{eq:exactness},
$H_i=0$ for $i\ge0$ and $H_{-j}=E_{\bar\sigma}^j$ for $j>0$.
Let $C_i(U)$ denote the chains supported in $U$. Count cycles modulo boundaries that can be filled nearby,
\begin{equation}
 Z_i(U)=C_i(U)\cap\ker d_i,\qquad
 Q_i(U,a)=\frac{Z_i(U)}{Z_i(U)\cap d_{i+1}C_{i+1}(U^{+a})},
 \qquad n_i(U,a)=|Q_i(U,a)|.
 \label{sm:box-cycles}
\end{equation}
For $a$ at least the check range, $\nu_\Code(U,a)=n_0^X(U,a)n_0^Z(U,a)$. Indeed a Pauli violating a check
compresses to zero. The surviving Paulis are cycles, and products of the imposed checks
identify their labels up to phase. Distinct classes are trace-orthogonal after compression,
as follows by expanding the projector as a group average.

\smallskip
\emph{Why $2D$ boxes?}
The boundary of a cube has $2D$ faces. We will see that classes represented deep inside
the cube can be distinguished by testing cycles near these faces. The intermediate degrees
$i>0$ let us do this even for excitations in higher layers.

\smallskip
\emph{One box.}
For any fixed $i$ there is a buffer $a_i$ such that $n_i(B,a_i)\le |H_i|$ for every box $B$.
Indeed, if a cycle in $B$ is a boundary, it has a filling in $B^{+a_i}$.
To see this, set $J=\im d_{i+1}$ and translate $B$ to $[0,\mathbf n]$. The graded module
\begin{equation}
 \bigoplus_{\mathbf n\ge0}
 \bigl(J\cap C_i([0,\mathbf n])\bigr)t^{\mathbf n}
\end{equation}
is a submodule of a finite free module over the Noetherian ring
$\Z_N[t_k,x_k t_k:1\le k\le D]$. Indeed, the degree-$\mathbf n$ monomials are exactly
$x^{\mathbf u}t^{\mathbf n}$ with $0\le u_k\le n_k$. Choose finitely many homogeneous
generators $g\,t^{\mathbf k}$ and one Laurent preimage of each $g$ under $d_{i+1}$.
Multiplication by a monomial places the generator's whole box inside the new box.
The largest distance by which any chosen preimage extends beyond its box therefore
suffices for every $B$.

\smallskip
\emph{Cutting a union of boxes.}
Write $U=A\cup B$ with $B$ the last box. Let $s$ bound the range of $d_i$ and
$I=A^{+s}\cap B^{+s}$. Then
\begin{equation}
 n_i(A\cup B,s+2a)\le
 n_{i-1}(I,a)\,n_i(A^{+(s+a)},a)\,n_i(B^{+(s+a)},a).
 \label{sm:cut-count}
\end{equation}
Split each cycle $z=u+v$ between $A$ and $B$ by assigning the overlap to $A$.
The two pieces have a common boundary $d_i u=-d_i v$ in $I$. Its class in $Q_{i-1}(I,a)$
gives the first factor. On the kernel of this map on cycles, $d_i u=d_i h$ for some $h$
supported in $I^{+a}$. Now $u-h$ and $v+h$ are cycles in the two enlarged sets.
Their fillings with buffer $a$ fit inside $U^{+(s+2a)}$. Thus the image of the kernel
in $Q_i(U,s+2a)$ has order at most the product of the last two factors.

Each region on the right uses fewer boxes, including $I$. If every layer is finite,
all $H_i$ are finite. Starting at $i=0$, each branch reaches a single box after at most $2D-1$ cuts.
Only finitely many degrees occur. At each cut take $a$ to be the largest buffer required
on the right of Eq.~\eqref{sm:cut-count}. This gives a uniform bound on $\nu_\Code$.

Conversely, suppose $\nu_\Code$ is uniformly bounded for some buffer. This bounds
both $n_0^\sigma$. For each fixed $i>0$, apply the same cuts, stopping at a single box
or upon reaching degree zero. Since $H_i=0$ in positive degrees, we obtain a uniform
bound on $n_i$ for some buffer depending only on $i$ and the code.

\emph{How the boundary of a box detects every layer.}
Fix $j\ge1$ and a buffer $a$ giving this bound for $n_{j-1}$. Let $B=[-L,L]^D$,
let $s$ bound the range of $d_j$, and put $V=[-L+s,L-s]^D$.
Thickening the $2D$ faces of $B$ gives a shell $U=(\partial B)^{+s}$ made of $2D$ boxes. Consider the finite map
\begin{equation}
 D_B:C_j(B)\longrightarrow C_{j-1}(V),\qquad
 \theta\longmapsto (d_j\theta)|_V .
\end{equation}
For $\theta\in\ker D_B$, the cycle $d_j\theta$ is supported in $U$.
Dualizing the positive-degree resolution gives
$E_\sigma^j=\ker d_{j+1}^\dagger/\im d_j^\dagger$.
Choose a representative $f\in\ker d_{j+1}^\dagger$ for each class of
$E_\sigma^j$ representable in the inner half of $B$, with $f$ supported there.
For large $L$, its support misses $U^{+a}$. It defines a character on the subgroup
of $Q_{j-1}(U,a)$ formed by these boundary classes,
\begin{equation}
 [d_j\theta]\longmapsto
 \exp\bigl(2\pi i\langle f,\theta\rangle/N\bigr),
 \qquad \theta\in\ker D_B ,
\end{equation}
where the pairing is the sitewise dot product summed modulo $N$.
Indeed, if $d_j\theta=d_j h$ with $h$ supported in $U^{+a}$, then $f$ pairs
trivially with $h$ by separation and with $\theta-h$ because $H_j=0$.

Distinct classes give distinct characters. If $f$ and $f'$ give the same character,
then $f-f'$ annihilates $\ker D_B$. By finite abelian group duality,
\begin{equation}
 f-f'\in(\ker D_B)^\perp=\im D_B^\dagger .
\end{equation}
This is a global coboundary, since $d_j^\dagger$ maps cochains supported in $V$ to
cochains supported in $B$. The subgroup has as many characters as elements, so at most
$n_{j-1}(U,a)$ classes have representatives in the inner half of $B$. This bound
is independent of $L$. Every class eventually occurs because its representative has
finite support. Thus $E_\sigma^j$ is finite, proving Eq.~\eqref{sm:finite-count}.

\subsection{From finite layers to a periodic circuit}
\label{sm:existence}

Each toric factor of $\mathcal T_{\rm std}$
has finite layers in both sectors by Sec.~\ref{sm:b:torictarget}
and its dual version. The local counts multiply over the finitely many factors, so
Eq.~\eqref{sm:finite-count} gives a uniform bound for $\mathcal T_{\rm std}$
even when the cyclic orders differ. Apply Eq.~\eqref{sm:count-transport}
to the composite circuit from $\Code$ to $\mathcal T_{\rm std}$.
Thus all layers of $\Code$ are finite.
We can now choose a period using only the input code.

\smallskip
\emph{Choosing the period of the new circuit.}
It now suffices to consider one sector $\sigma=X$ or $Z$ on the original lattice
$\Lambda=\Z^D$.
For $e\in E_\sigma^j$, let $\Lambda_e=\{v\in\Lambda:x^ve=e\}$.
Full mobility means that $\Lambda_e$ has rank $D$ for every $e$~\cite[Cor.~6.12]{shirley2026}.
For the corresponding criterion for local excitations, see
Ref.~\cite[Proposition~36 and Corollary~37]{rubayang2024}.
The translation orbit of $e$ has $[\Lambda:\Lambda_e]$ elements, so this is equivalent to
every orbit being finite.
Each layer is finitely generated over $R$ (Sec.~\ref{sec:coefficient}).
If every generator has finite orbit, the union of these orbits spans the layer over
the finite ring $\Z_N$, so the layer is finite. The converse follows because each orbit
lies in its layer.

If the layers are finite, there are only finitely many types in total, since
only degrees $1\le j<D$ occur (Sec.~\ref{sm:b:torictarget}).
Intersecting their mobility lattices gives a finite-index subgroup $\Lambda_0$ fixing all types.
Apply Theorem~\ref{sm:c:upper-bound} with starting lattice $\Lambda_0$.
The Smith factors of $N\Lambda_0\subseteq\Lambda_0$ all equal $N$, so the integral
profile splits on $N\Lambda_0$. Theorem~\ref{thm:recognition} supplies
a stack $\mathcal T'$ on $N\Lambda_0$ and a new
FDLU, invariant under $N\Lambda_0$ in every round. This proves
Theorem~\ref{thm:periodic}(ii).\hfill$\square$

% =======================================================================
% G. Proof of Theorem 4
% =======================================================================
\section{Proof of Theorem 4 --- Optimal universal coarse graining}
\label{sm:d:witnesses}

Fix $N$ and $D\ge2$. Take $\Z^D$ as the starting lattice after any
grouping needed to fix all excitation types. A candidate cell
$\Lambda\subseteq\Z^D$ has volume $[\Z^D:\Lambda]$ relative to this lattice.
By Sec.~\ref{sec:result}, restricting the native $X$ profile of the
original code to $S=\Z[\Lambda]$ gives $\F_X$ at this cell.
A universal cell must work for every code satisfying
the hypotheses of Theorem~\ref{thm:recognition} on $\Z^D$. The circuit and
target may depend on the code.
Let $d_1\mid\cdots\mid d_D$ be the Smith factors of
$\Lambda\hookrightarrow\Z^D$. For each prime power
$p^m\parallel N$, set $(h_p,k_p)=(p^{(m-1)/2},p^{(m+1)/2})$ for odd $m$
and $(p^{m/2},p^{m/2})$ for even $m$, and define
\begin{equation}
 h=\prod_{p^m\parallel N}h_p,
 \qquad
 k=\prod_{p^m\parallel N}k_p.
 \label{sm:d:hk}
\end{equation}
Thus $hk=N$ and $h\mid k$.
For $D\geq3$ we prove the criterion in the Letter,
\begin{equation}
 \Lambda\text{ is universal}
 \quad\Longleftrightarrow\quad N\mid d_1 d_2\ \text{ and }\ h\mid d_1
 \quad\Longleftrightarrow\quad h\mid d_1\ \text{ and }\ k\mid d_2 .
 \label{sm:f:universal-conditions}
\end{equation}
Indeed, since $d_1\mid d_2$, $N\mid d_1d_2$ implies $N\mid d_2^2$
and hence $k\mid d_2$, while $h\mid d_1$ and $k\mid d_2$ multiply to
$hk=N\mid d_1d_2$.
Under these two conditions, Theorem~\ref{sm:c:upper-bound} in
Sec.~\ref{sm:c:restriction} splits the integral $X$ profile of every code
in the class. Section~\ref{sm:b:torictarget} then gives the toric
decomposition. Sections~\ref{sm:d:free-witness} and~\ref{sm:d:constant-gsd}
prove the two necessary conditions, respectively.

\subsection{The optimal cell and the matching volume bound}
\label{sm:f:minimum}

For $D\geq3$, the Smith factors $(h,k,\ldots,k)$ satisfy both
conditions in Eq.~\eqref{sm:f:universal-conditions} and give volume
$hk^{D-1}$. Only the first condition is needed for the lower bound.

Indeed, every universal cell satisfies $N\mid d_1d_2$ by
Sec.~\ref{sm:d:free-witness}. Since $d_1\mid d_2$, we have $N\mid d_2^2$.
Thus $k\mid d_i$ for $i\geq2$, and
\begin{equation}
 hk^{D-1}=Nk^{D-2}\mid(d_1d_2)d_3\cdots d_D
 =[\Z^D:\Lambda].
 \label{sm:f:universal-volume-bound}
\end{equation}
Equality forces $d_i=k$ for $i\geq3$, then $d_2=k$ and $d_1=h$,
giving the unique minimum-volume Smith factors $(h,k,\ldots,k)$.
For $N=p^m$, the minimum volume is therefore $hk^{D-1}$, namely
$p^{D(m+1)/2-1}$ for odd $m$ and $p^{Dm/2}$ for even $m$, as claimed in
Theorem~\ref{thm:universal}.
The Smith factors also cover skew cells. In $D=2$, at most one layer
is nonzero, so every cell works and the minimum volume is one.

% =======================================================================
% G. Continued. Witnesses
% =======================================================================
\subsection{Realizing the witnesses on cyclic registers}
\label{sm:d:realization-section}

Fix $D\geq3$ and a proposed cell $\Lambda\subseteq\Z^D$. Choose a basis
of $\Z^D$ in which $\Lambda$ is generated by $d_i e_i$, with
$d_1\mid\cdots\mid d_D$. Write $x_i$ for translation by $e_i$ and
$L_i=rd_i$ for the side lengths of $\Z^D/(r\Lambda)$. The witnesses
may be chosen after $\Lambda$ is specified, but their checks remain fixed
as $r$ varies.

Construct the codes on $\Z^D$ with primitive translation ring
$\Rprim=\mathbb Z_N[\Z^D]$. Put $U_t=\mathbb Z_t$, including $U_1=0$.
For a finite abelian group $B$
killed by $N$, write $B[\Z^D]=B\otimes_{\mathbb Z}\mathbb Z[\Z^D]$.
Intermediate complexes can use these coefficient groups even though
every physical register below has dimension $N$.

\begin{lemma}[Realization of a two-layer complex]
\label{sm:d:realization}
Let $C^\bullet$ be a bounded complex of modules $B_i[\Z^D]$ with
finite Laurent differentials, zero above degree two. Suppose its only
possible cohomology groups are $H^1$ and $H^2$, both finite and fixed
by translations. There exists a topological CSS code with phase-free checks
on cyclic $N$-level registers such that
\begin{equation}
 \Prof_X\simeq C^\bullet\quad\text{in }D(\Rprim),\qquad
 G(r\Lambda)\cong H^0(C_L^\bullet).
 \label{sm:d:realization-claims}
\end{equation}
Here $\Prof_X$ is the profile before grouping, and $C_L^\bullet$
is obtained by imposing $x_i^{L_i}=1$ termwise.
\end{lemma}

\begin{proof}
Let $P=\Rprim^q$. Choose a sitewise surjection $\pi:P\to C^0$ and a
sitewise injection $j:C^1\to \Rprim^{r_X}$. On a cyclic summand of order
$t\mid N$, these are reduction modulo $t$ and multiplication by
$N/t$, respectively. Set
\begin{equation}
 \varphi_X^\dagger=j d^0\pi,\qquad
 \operatorname{im}\varphi_Z=\pi^{-1}(\operatorname{im}d^{-1}).
 \label{sm:d:realization-checks}
\end{equation}
For the columns of $\varphi_Z$, use the diagonal generators of
$\ker\pi$ and one Laurent lift of each column of $d^{-1}$. Since
$H^0(C)=0$, we have $\ker\varphi_X^\dagger=\operatorname{im}\varphi_Z$.
On every torus the sitewise maps remain surjective and injective,
respectively. The same chosen columns generate the full inverse image
of $\operatorname{im}d_L^{-1}$ under $\pi_L$. Consequently $\pi_L$
identifies the logical quotient with $H^0(C_L)$, including periods at
which new logical operators appear.

For the other exactness condition, write $Q^*=\operatorname{Hom}_{\Rprim}(Q,\Rprim)$
without the spatial involution. Each $U_t[\Z^D]$ is reflexive and
has vanishing positive $\operatorname{Ext}_{\Rprim}^\ell(-,\Rprim)$. For $t<N$
this follows from the resolution alternating multiplication by $t$
and $N/t$. For $t=N$ the module is free. The same facts hold for its dual,
and $j^*$ is onto. For a translation-trivial group $U_t$, tensor the
coefficient resolution with the spatial Koszul complex on $x_i-1$.
The spatial sequence is regular on $U_t[\Z^D]$. After dualizing,
the coefficient direction has cohomology only in degree zero and the
spatial direction only in degree $D$. Thus
\begin{equation}
 \operatorname{Ext}_{\Rprim}^\ell(H^i,\Rprim)=0
 \quad(0\leq\ell<D),\qquad i=1,2.
 \label{sm:d:ext-vanishing}
\end{equation}

Put $I^i=\operatorname{im}d^{i-1}$. Dualize the exact sequences
\begin{gather}
 0\longrightarrow I^2\longrightarrow C^2\longrightarrow H^2
 \longrightarrow0,\\
 0\longrightarrow H^1\longrightarrow C^1/I^1\longrightarrow I^2
 \longrightarrow0.
\end{gather}
Since $D\geq3$, Eq.~\eqref{sm:d:ext-vanishing} gives
$(C^2)^*\cong(C^1/I^1)^*$ and
$\operatorname{Ext}_{\Rprim}^1(C^1/I^1,\Rprim)=0$. Hence
$(C^1)^*\to(I^1)^*$ is onto with kernel $(C^2)^*$.
Also $P/\operatorname{im}\varphi_Z\cong I^1$. The annihilator of
$\operatorname{im}\varphi_Z$ in $P^*$ is therefore the image of
$(d^0\pi)^*$. Surjectivity of $j^*$ identifies this with the image
of $(\varphi_X^\dagger)^t$. Spatial inversion gives
$\ker\varphi_Z^\dagger=\operatorname{im}\varphi_X$.

Let $M=\operatorname{coker}\varphi_X$. With the involution included,
we have an exact sequence
\begin{equation}
 0\longrightarrow(C^2)^*\longrightarrow(C^1)^*
 \longrightarrow P^*\longrightarrow\overline M\longrightarrow0.
 \label{sm:d:profile-resolution}
\end{equation}
The first three terms have no positive Ext into $\Rprim$, so they compute
the derived dual. Reflexivity identifies that dual, up to conventional
termwise signs, with
\begin{equation}
 [P\xrightarrow{d^0\pi}C^1\xrightarrow{d^1}C^2]
\end{equation}
in degrees $0,1,2$. Its map to $C^\bullet$, given by $\pi$ and the
two identities, is an isomorphism on positive cohomology. Good
truncation proves the profile assertion.
\end{proof}

\subsection{A two-direction obstruction from the ground-state degeneracy}
\label{sm:d:free-witness}

For a finite abelian group $B$, let
\begin{equation}
 K_n(B)=B[\Z^D]\otimes_{\mathbb Z}\bigwedge^n\Z^D,
 \qquad \partial=\sum_i(x_i-1)\iota_i,
 \label{sm:d:spatial-koszul}
\end{equation}
where $\iota_i$ contracts with the $i$th coordinate covector and
$K_n=0$ outside $0\leq n\leq D$. On the infinite lattice its homology
is $B$ in degree zero. On a torus it has one copy of $B$ for each
coordinate $n$-torus. Indeed, the integral chain complex of each
circle splits into contractible pairs, a vertex, and the sum of all
edges. Tensor those integral splittings and then take coefficients in
$B$.

Take $A=\mathbb Z_N$ and define
\begin{equation}
 C^q=K_{1-q}(A)\oplus K_{2-q}(A),\qquad
 d=\begin{pmatrix}\partial&\iota_2\iota_1\\0&-\partial\end{pmatrix}.
 \label{sm:d:free-complex}
\end{equation}
The double contraction commutes with $\partial$, so $d^2=0$.
The subcomplex and quotient give $E^1=E^2=A$ and no other
cohomology. Lemma~\ref{sm:d:realization} supplies cyclic-register
checks.

On torus homology, $\iota_2\iota_1$ deletes directions 1 and 2
from any coordinate torus containing them and multiplies by
$L_1L_2$, up to sign. The parallel translates left by each contraction
are homologous. All other coordinate generators map to zero. The
circle splittings reduce the cone calculation to this induced map.
Every off-diagonal block incident to a contractible summand is
null-homotopic and removable by a triangular chain isomorphism.

In cohomological degree zero we obtain the cokernel of the map from
exterior degree three to one, together with the kernel of the map
from exterior degree two to zero. There are $D-2$ affected target
generators in the first map and one affected source generator in the
second. With $g=\gcd(N,L_1L_2)$,
\begin{align}
 G(r\Lambda)&\cong
 U_N^{\oplus(\binom D2+1)}\oplus U_g^{\oplus(D-1)},
 \label{sm:d:free-logical}\\
 |G(r\Lambda)|&=N^{D+\binom D2}(g/N)^{D-1}.
 \label{sm:d:free-gsd}
\end{align}

This directly proves the universal necessity of $N\mid d_1d_2$.
If that divisibility fails, then along the unbounded sequence of
periods coprime to $N$,
$g=\gcd(N,d_1d_2)<N$. Along the unbounded sequence $N\mid r$,
$g=N$. Equation~\eqref{sm:d:free-gsd} gives different degeneracies
on these two sequences. Every fixed untwisted toric stack has the same
degeneracy at every period. Pure product ancillas leave it unchanged,
and unitary ground-projector transport preserves rank.
By Sec.~\ref{sm:vacuum}, this rules out a decomposition preserving
$\Lambda$ for every fixed toric target.

\subsection{A one-direction obstruction at constant degeneracy}
\label{sm:d:constant-gsd}

To prove the necessity of $h\mid d_1$, we use a code whose logical
group can change with the period even though its order stays fixed.

Choose $u,v\geq2$ with $uv\mid N$. In degree $q$, introduce
generators $a_I$ for $|I|=1-q$ and $b_J$ for $|J|=2-q$ at each
site. Extend $a(e_I)=a_I$ and $b(e_J)=b_J$ linearly on integral
exterior chains. Impose
\begin{align}
 ua_I&=0,& vb_J&=a(\iota_1e_J),
 \label{sm:d:torsion-relations}\\
 da(z)&=a(\partial z),& db(z)&=-b(\partial z).
 \label{sm:d:torsion-differential}
\end{align}
Each $b_J$ with $1\in J$ pairs with $a_{J\setminus\{1\}}$ to
form a cyclic group of order $uv$. The remaining generators have
orders $u$ or $v$. All sitewise groups are thus killed by $N$.
The identity $\partial\iota_1=-\iota_1\partial$ makes the
differential well defined. The $a$ subcomplex and the quotient are
$K_{1-\bullet}(U_u)$ and $K_{2-\bullet}(U_v)$, with opposite
boundary signs. Therefore $E^1=U_u$, $E^2=U_v$, both with trivial
translations, and Lemma~\ref{sm:d:realization} applies.

On a torus, every coordinate cycle in the quotient lifts to a closed
sum of $b$ generators because its integral boundary telescopes. All
connecting homomorphisms vanish, giving
\begin{equation}
 0\longrightarrow U_u^{\oplus D}\longrightarrow G(r\Lambda)
 \longrightarrow U_v^{\oplus\binom D2}\longrightarrow0.
 \label{sm:d:logical-extension}
\end{equation}
In particular, the degeneracy is $u^D v^{\binom D2}$ at every period.
Let $A_j$ be the $a$ line sum along $j$, and $B_{ij}$ the lifted
$b$ surface sum along $i,j$, for $i<j$. Summing
Eq.~\eqref{sm:d:torsion-relations} gives
\begin{equation}
 uA_j=0,\qquad vB_{1j}=L_1A_j,\qquad vB_{ij}=0\ (1<i<j).
 \label{sm:d:logical-presentation}
\end{equation}
The factor $L_1$ counts homologous parallel lines. These generators
surject onto the logical group, and their displayed presentation has
the order dictated by Eq.~\eqref{sm:d:logical-extension}. Thus the
presentation is complete. Each coupled pair has Smith factors
$g=\gcd(u,v,L_1)$ and $uv/g$. Consequently
\begin{equation}
 G(r\Lambda)\cong U_u\oplus U_v^{\oplus\binom{D-1}{2}}
 \oplus\bigl(U_g\oplus U_{uv/g}\bigr)^{\oplus(D-1)}.
 \label{sm:d:torsion-logical}
\end{equation}

The split group has exponent $\operatorname{lcm}(u,v)$.
If $\gcd(u,v)\nmid L_1$, the last summand has an element of
strictly larger order. Otherwise the displayed group is isomorphic
to the split group. Recall $h,k$ from Eq.~\eqref{sm:d:hk}.
If $h\nmid d_1$, then $h>1$ and we can choose $u=h,v=k$. At arbitrarily large periods coprime to $N$,
$g=\gcd(h,d_1)<h$ and the logical group has exponent $N/g>k$.
At arbitrarily large periods divisible by $N$, $g=h$ and its
exponent is $k$. By Sec.~\ref{sm:vacuum} and Lemma~\ref{lem:recovery},
a decomposition preserving $\Lambda$ would make the logical group
constant up to isomorphism for all sufficiently large periods. The two sequences
contradict that conclusion. Thus $h\mid d_1$ is necessary, completing the proof of
Eq.~\eqref{sm:f:universal-conditions}.

\paragraph{Four-level three-dimensional example.}
We now fix the code and its physical axes as in
Fig.~\ref{fig:cells}(b); here $L_1$ is the period along axis~1, which
need not be the shortest side of the cell.
For $D=3$, $N=4$ and $u=v=2$, take physical coordinates
$(a_1,b_{12},b_{13},b_{23})$ after eliminating
$a_2=2b_{12}$ and $a_3=2b_{13}$. The degree-one generators
$(b_1,b_2,b_3)$ embed with weights $(1,2,2)$. With $t_i=x_i-1$,
one choice of checks modulo four is
\begin{align}
 \varphi_X^\dagger&=
 \begin{pmatrix}
 2t_1&t_2&t_3&0\\
 0&2t_1&0&2t_3\\
 0&0&2t_1&2t_2
 \end{pmatrix},\label{sm:d:ququart-x}\\
 \varphi_Z&=
 \begin{pmatrix}
 -t_2&-t_3&0&2&0\\
 2t_1&0&-t_3&0&0\\
 0&2t_1&t_2&0&0\\
 0&0&-t_1&0&2
 \end{pmatrix}.\label{sm:d:ququart-z}
\end{align}
The first three $Z$ columns lift the generators
$(a_{12},a_{13},b_{123})$ from degree minus one. The final two
generate $\ker\pi$. Its degeneracy is 64 for every rectangular
period, while
\begin{equation}
 G(L_1,L_2,L_3)\cong
 \begin{cases}
 U_2^{\oplus2}\oplus U_4^{\oplus2},&L_1\text{ odd},\\
 U_2^{\oplus6},&L_1\text{ even}.
 \end{cases}
 \label{sm:d:ququart-logical}
\end{equation}
In Eq.~\eqref{sm:d:logical-presentation}, the sheet $B_{1j}$
gives $2B_{1j}=L_1 A_j$ for $j=2,3$. The residual line runs
along $j$, and $L_1$ counts its translates in direction~1.
For the cell with sides $(2,1,1)$ the group at $r=1$ is
$U_2^{\oplus6}=W$. Equation~\eqref{sm:finite-test} gives a
decomposition into $\TC_1(U_2)\otimes\TC_2(U_2)$.
For $(1,4,4)$, the group at odd $r$ has elements of order four,
so this cell fails the test despite its larger volume.

% =======================================================================
% H. Splitting integral profiles by universal coarse graining
% =======================================================================
\section{Splitting integral profiles by universal coarse graining}
\label{sm:c:restriction}

Once translations fix every excitation type, which cells remove
the gluing between layers? Take $\Z^D$ as the starting lattice.
Theorems~\ref{thm:recognition} and~\ref{thm:periodic} need only the cell
$N\Z^D$ in these coordinates (Secs.~\ref{em:periods} and~\ref{sm:existence}).
Theorem~\ref{thm:universal} needs the sharper bound
for $(h,k,\ldots,k)$. The proof is independent of the circuit construction.

Let $\Lambda\subseteq\Z^D$ be a finite-index sublattice with Smith factors
$d_1\mid\cdots\mid d_D$. Set $S=\Z[\Lambda]$ and define
$h=\prod_{p^m\parallel N}h_p$ and $k=\prod_{p^m\parallel N}k_p$ as in
Eq.~\eqref{sm:d:hk}, so $hk=N$. The two conditions are
\begin{equation}
 \textup{(I)}\quad N\mid d_1d_2,
 \qquad
 \textup{(II)}\quad h\mid d_1.
 \label{sm:c:conditions}
\end{equation}

\begin{theorem}[Restriction bound]
\label{sm:c:upper-bound}
Let $Y\in\mathsf D(\mathbb Z_N[\Z^D])$ have finite cohomology groups
$E^j=H^j(Y)$, supported in $1\leq j<D$, with
$(t_\lambda-1)E^j=0$ for every $\lambda\in\Z^D$ and every $j$.
For $D\geq3$, conditions~\eqref{sm:c:conditions} imply
\begin{equation}
 \operatorname{Res}_S Y
 \simeq\bigoplus_j E^j[-j]
 \qquad\text{in }\mathsf D(S).
\end{equation}
For $D=2$, restriction to every sublattice of $\Z^D$ gives a split profile.
\end{theorem}

The native coefficient hypothesis
$Y\in\mathsf D(\mathbb Z_N[\Z^D])$ is part of the theorem.
In our CSS applications, $Y=\Prof_X$ on the starting lattice and
$\operatorname{Res}_S Y=\F_X$ at the chosen cell. The resulting bound concerns the
index $[\Z^D:\Lambda]$ measured after any preliminary grouping
needed to fix the layer actions.

In $D=2$ at most one cohomology group is
nonzero, so the claim follows from good truncation.  We henceforth take
$D\geq3$.  No finite projective dimension over the native Laurent ring is
assumed.

In Smith coordinates the generators of $\Lambda$ are $x_i^{d_i}$.
Chinese remainder idempotents decompose the complex, its cohomology, and
the restriction maps into prime-power components.  Fix
$p^m\parallel N$ and put $b_i=v_p(d_i)$, with
$(f,c)=((m-1)/2,(m+1)/2)$ for odd $m$ and $(m/2,m/2)$ for even $m$.
Condition~\textup{(I)} gives $b_1+b_2\geq m$, and
condition~\textup{(II)} gives $b_1\geq f$. Restriction can produce
products of gluing maps even when translations fix every layer.
We therefore keep track of the entire tower of attachments.

\subsection{A triangular Koszul model}
\label{sm:c:triangular-model}

We use cohomological grading and standard tensor-product, cone, and
Koszul-resolution conventions~\cite{weibel1994}.
Let $T$ be $\mathbb Z$ or $\mathbb Z_{p^m}$. Over $T[\Z^D]$ use
the cohomological Koszul resolution
\begin{equation}
 K^{-n}=T[\Z^D]\otimes_T\bigwedge^nT^D,
 \qquad
 \partial=\sum_i(x_i-1)\iota_i,
 \label{sm:c:koszul}
\end{equation}
where $\iota_i$ contracts with the $i$th coordinate covector.  Setting any
initial subset of the variables equal to one leaves multiplication by the
next $x_i-1$ injective.  Taking successive cones therefore gives a free
resolution of the trivial module $T$.

Write $\mathcal A_T=\bigwedge_T(\eta_1,\ldots,\eta_D)$, with
$|\eta_i|=1$.  On a graded free $T$-module $V$, use matrices acting on the
free right module $V\otimes_T\mathcal A_T$.  An entry
$v\mapsto w\eta_I$ acts on $V\otimes_TK$ by
\begin{equation}
 v\otimes z\longmapsto w\otimes\iota_Iz,
\end{equation}
with products in increasing index order and the rightmost contraction
applied first.  This convention preserves matrix composition.  The
Koszul differential on the tensor product is
$\partial_K(v\otimes z)=(-1)^{|v|}v\otimes\partial z$.
Moving $\partial$ past $\iota_I$ contributes $(-1)^{|I|}$,
so each homogeneous matrix graded-commutes with $\partial_K$.  The exterior-algebra
action is faithful, as follows by applying contractions to basis wedges
and projecting to exterior degree zero.

\begin{lemma}[Constant-coefficient Hom comparison and triangular model]
\label{sm:c:constant-hom}
Let $Y\in\mathsf D(T[\Z^D])$ have finitely many nonzero cohomology groups,
all with trivial translation action.  Suppose each admits a bounded
finite free $T$-resolution $V_j$ placed with cohomology in degree $j$.
Then $Y$ has a model
\begin{equation}
 \left(\bigoplus_jV_j\otimes_TK,\ \partial_K+\delta\right),
 \qquad
 \delta=d_V+\sum_{i<j}a_{ij},\qquad \delta^2=0,
 \label{sm:c:triangular}
\end{equation}
where $a_{ij}$ maps $V_j$ to $V_i\otimes_T\mathcal A_T$ and has total
degree one.  If $V_j$ is supported in degrees $j-1,j$, every $a_{ij}$ has
positive exterior degree.

For two single-layer coefficient resolutions, inclusion of the matrices
of constant contraction operators into the full Laurent-linear Hom
complex is a quasi-isomorphism of complexes of $T$-modules.  The same
comparison holds when the target is a triangular model as above.
\end{lemma}

\begin{proof}
For single-layer resolutions $U,W$, the formal matrices form a
subcomplex of
$\operatorname{Hom}_{T[\Z^D]}^{\bullet}(U\otimes_TK,W\otimes_TK)$.
On an entry $g\eta_I$ of total degree $b$, the differential in the
right-module convention is
\begin{equation}
 \bigl(d_Wg-(-1)^b gd_U\bigr)\eta_I.
\end{equation}
Postcompose with the augmentation $W\otimes_TK\to W$, where the
translation action on $W$ is trivial.  On the full Hom complex this is a
quasi-isomorphism because the source is bounded and free.  On the formal
matrices it is an isomorphism onto
$\operatorname{Hom}_{T[\Z^D]}^{\bullet}(U\otimes_TK,W)$ since
$x_i-1$ acts by zero on $W$ and the augmented contractions give the
dual exterior basis up to signs.  Thus inclusion is a quasi-isomorphism.
This is a $T$-linear comparison, or a $k$-linear comparison when $T=k$ is
a field. Each operator is $T[\Z^D]$-linear. The comparison only uses
the $T$-module structure of the constant-coefficient operators.  With a triangular target, filter both Hom
complexes by target layer and apply the single-layer comparison to each
successive quotient.

Build the model in increasing order of $j$.  In the truncation triangle
\begin{equation}
 \tau_{<j}Y\longrightarrow\tau_{\leq j}Y
 \longrightarrow H^j(Y)[-j]
 \longrightarrow(\tau_{<j}Y)[1],
\end{equation}
the last map has a closed degree-one representative from $V_j\otimes_TK$
to the model already constructed, by the Hom comparison.  Its shifted
cone adds the new column, with the sign fixed by the cone convention.
Closedness gives the square-zero identity for the enlarged differential.
Finally, when $i<j$, a degree-one map from $V_j$ to $V_i$ with no
contraction is impossible in the stated two-degree range.
\end{proof}

\subsection{Restriction along one axis}
\label{sm:c:one-axis}

Separate wedges without $e_i$ from those containing $e_i$.  Let $W$ be
the complex in the other variables obtained by dropping $x_i$ and all
terms containing $\eta_i$.  Identify the second summand with a shifted
copy by
\begin{equation}
 v\otimes(e_i\wedge z)\longmapsto(-1)^{|v|}v\otimes z.
\end{equation}
The two diagonal differentials become $d_W$ and $-d_W$, and the
off-diagonal differential is $x_i-1+T_i$.  Explicitly, a term
$v\mapsto w\eta_I$ with $i\in I$ contributes to $T_i$ the entry
\begin{equation}
 v\longmapsto
 (-1)^{|v|+\#\{j\in I:j>i\}}w\eta_{I\setminus\{i\}}.
\end{equation}
The square-zero identity makes $T_i$ a degree-zero chain map.  It
strictly lowers the layer, so $U_i=1-T_i$ is invertible by a finite
geometric series.

The model is therefore the cone of $x_i-U_i$ on $W[x_i^{\pm1}]$.
This map is termwise injective by the highest power of $x_i$.
Evaluation
\begin{equation}
 \sum_t x_i^tw_t\longmapsto\sum_t U_i^tw_t
\end{equation}
identifies its cokernel with $W$ carrying $x_i=U_i$ because the relations
$x_iw=U_iw$ eliminate both positive and negative powers.  The cone is
quasi-isomorphic to this cokernel.  Restriction to $y_i=x_i^{d_i}$ gives
the action $U_i^{d_i}$, so a cone in $y_i$ recovers the same type of model
with the substitution
\begin{equation}
 T_i\longmapsto1-(1-T_i)^{d_i}
 =\sum_{\ell\geq1}(-1)^{\ell+1}\binom{d_i}{\ell}T_i^\ell.
 \label{sm:c:substitution}
\end{equation}
Reinserting $\eta_i$ uses the same sign as its removal.  All maps retain
the other translation actions, so the procedure can be iterated.

After all substitutions, each contribution to the coefficient of
$\eta_I$, with $n=|I|\geq1$, is a signed ordered product of $t$ original
strictly layer-lowering entries times
\begin{equation}
 \prod_{i\in I}\binom{d_i}{\ell_i},
 \qquad
 t=1+\sum_{i\in I}(\ell_i-1),
 \qquad \ell_i\geq1.
 \label{sm:c:path-count}
\end{equation}
To obtain the count, trace the expansions backwards.  Undoing a power
$\ell_i$ replaces one factor by $\ell_i$ factors.  The other exterior
directions in those factors must be disjoint, because repeated
contractions vanish.  Each direction already processed in the forward
expansion can consequently occur in only one such factor and contributes
exactly one binomial coefficient to the final term.  A path from layer
$j$ to layer $j-g$ has $t\leq g$.

For $n\geq2$, condition~\textup{(I)} gives $b_2\geq c$ and hence
\begin{equation}
 \sum_{i\in I}b_i\geq m+(n-2)c,
 \qquad
 v_p\!\left(\prod_{i\in I}\binom{d_i}{\ell_i}\right)
 \geq\sum_{i\in I}b_i-(t-1).
 \label{sm:c:binomial-bound}
\end{equation}
The second bound follows from
$\ell\binom d\ell=d\binom{d-1}{\ell-1}$ and
$v_p(\ell)\leq\ell-1$.  We use $v_p(0)=+\infty$.

For layers free over $T=\mathbb Z_{p^m}$, choose $V_j$ concentrated in
degree $j$.  Total degree one forces $g=n-1$, so $n\geq2$ and
$t\leq n-1$.  Equation~\eqref{sm:c:binomial-bound} gives valuation at
least
\begin{equation}
 m+(n-2)(c-1)\geq m.
\end{equation}
All off-diagonal entries vanish in $T$. This covers every prime
component with $m=1$, since all layers are then vector spaces.

\subsection{The coefficient bound for one contraction}
\label{sm:c:one-contraction}

Now suppose $m\geq2$ and both conditions in
\eqref{sm:c:conditions} hold.  Restrict coefficients from
$\mathbb Z_{p^m}[\Z^D]$ to $\mathbb Z[\Z^D]$ and apply
Lemma~\ref{sm:c:constant-hom} with $T=\mathbb Z$.  Resolve each cyclic
summand of order $p^s$ in layer $j$ by
\begin{equation}
 L_{j,s}=\mathbb Z\xrightarrow{\ p^s\ }
 V_{j,s}=\mathbb Z
 \qquad\text{in degrees }j-1,j.
\end{equation}
Repeated copies have independent indices, suppressed below.  Write
$L,V$ for the sums of the left and right terms and
$P=\operatorname{diag}(p^s)$ for the coefficient differential.  Set
$\varepsilon(L)=-1$ and $\varepsilon(V)=0$.  An entry of exterior degree
$n$ lowering the layer by $g$ satisfies
\begin{equation}
 g=n-1+\varepsilon(\text{target})-\varepsilon(\text{source}).
 \label{sm:c:degree-count}
\end{equation}
Thus the only off-diagonal entries with one contraction run from
$L_{j,s}$ to $V_{j-1,u}$.

\begin{lemma}[One-contraction coefficient bound]
\label{sm:c:coefficient-bound}
Each such entry $\beta_{u,s}\eta_i$ before restriction satisfies
\begin{equation}
 v_p(\beta_{u,s})\geq(s+u-m)_+,
 \qquad z_+=\max\{z,0\}.
 \label{sm:c:one-contraction-bound}
\end{equation}
\end{lemma}

\begin{proof}
Forget the action of $x_i$ in the cone construction above.  The
endomorphism $x_i-1$ is represented on $W$ by $-T_i$.  Forget the other
variables one at a time.  At each step, inclusion of the constant terms
without the corresponding wedge generator is a quasi-isomorphism,
because it is a section of the evaluation quasi-isomorphism.  The
included subcomplex is preserved by $T_i$, whose contractions can only
remove generators.  In $\mathsf D(\mathbb Z)$ we therefore obtain
$L\xrightarrow{P}V$, with $x_i-1$ represented precisely by the
one-contraction coefficients $\pm\beta_{u,s}$.

The cohomology of the cone of this endomorphism is killed by $p^m$,
because the original map and its cone are defined over
$\mathbb Z_{p^m}$.  In degree $j-1$, the cone has generators $v_u$ from
the target and $w_s$ from the shifted source, with relations
\begin{equation}
 p^uv_u=0,
 \qquad
 p^sw_s=\sum_u\pm\beta_{u,s}v_u.
\end{equation}
The $v_u$ are independent and have orders $p^u$, because the
shifted-source differential $P$ is injective.  Multiplying the second
relation by $p^{m-s}$ gives
$p^u\mid p^{m-s}\beta_{u,s}$ for every $u$, proving the bound.
\end{proof}

This is the step that uses the original coefficient ring.  An arbitrary
integral complex whose cohomology is killed by $p^m$ need not satisfy
\eqref{sm:c:one-contraction-bound}.

\subsection{Valuations along a path}
\label{sm:c:path-valuations}

After restriction, write the formal differential in the order $(V,L)$ as
\begin{equation}
 \delta=\begin{pmatrix}A_0&B_0\\C_0&D_0\end{pmatrix},
 \qquad B_0=P+J.
\end{equation}
Every term except $P$ strictly lowers the layer.  When $m$ is odd, at
most one direction has $b_i=f$, by condition~\textup{(I)}, and all other
directions have $b_i\geq c$.  Define $\epsilon(I)=1/2$ if $m$ is odd and
$I$ contains that exceptional direction, and set $\epsilon(I)=0$ otherwise.
This weight is additive on disjoint sets.

\begin{lemma}[Path valuation bound]
\label{sm:c:path-bound}
All coefficients of $A_0,C_0,D_0$ are divisible by $p^m$.  The coefficient
of $\eta_I$ in the entry of $J$ from order $p^s$ to order $p^u$ obeys
\begin{equation}
 v_p(J_{u,s;I})\geq\frac{s+u}{2}-\epsilon(I).
 \label{sm:c:J-bound}
\end{equation}
\end{lemma}

\begin{proof}
For $n=1$, one has $t=g=1$.  Equation~\eqref{sm:c:one-contraction-bound}
therefore gives the lower bound $b_i+(s+u-m)_+$.  This suffices because
$b_i\geq m/2-\epsilon(\{i\})$ by conditions~\textup{(I)} and
\textup{(II)}.

For $n\geq2$, Eqs.~\eqref{sm:c:path-count} and
\eqref{sm:c:degree-count} give $t\leq g\leq n$.  If $t\leq n-1$, the
free-layer estimate already gives valuation at least $m$.  The only
remaining case is $t=g=n$.  Such a path runs from $L$ to $V$, drops one
layer at each step, and has binomial valuation at least $m-1$ by
\eqref{sm:c:binomial-bound}.

For a single layer drop in the original model, the corresponding
off-diagonal block anticommutes with the coefficient differential $P$,
by $\delta^2=0$.  An exterior-degree-three term would run from $V$ to
$L$ and must vanish by injectivity of $P$.  An exterior-degree-two term
preserves the endpoint type.  Its coefficients on $L$ and $V$, from
order $p^v$ to order $p^w$, satisfy
\begin{equation}
 p^w\lambda_L=-p^v\lambda_V,
 \qquad
 v_p(\lambda_L)\geq(v-w)_+,
 \qquad
 v_p(\lambda_V)\geq(w-v)_+.
\end{equation}
The path consequently changes type exactly once, at an
exterior-degree-one term.  If this step goes from order $p^v$ to order
$p^z$, the original entries along the path have total valuation at least
\begin{equation}
 (s-v)_+ +(v+z-m)_+ +(u-z)_+
 \geq(s+u-m)_+.
\end{equation}
Including the binomial factors gives
\begin{equation}
 m-1+(s+u-m)_+\geq\frac{s+u}{2},
\end{equation}
because $m\geq2$.  This includes the borderline case $p^m=4$ and proves
\eqref{sm:c:J-bound}.  The exceptional path just considered runs from
$L$ to $V$, so all contributions to the other three blocks are covered
by the valuation-at-least-$m$ case.
\end{proof}

\subsection{Integral elimination}
\label{sm:c:elimination}

Over the rational exterior algebra, $B_0$ is invertible because
$P^{-1}J$ strictly lowers the layer.  In fact
\begin{equation}
 B_0^{-1}A_0
 =\sum_{\ell\geq0}(-P^{-1}J)^\ell P^{-1}A_0
 \label{sm:c:integral-graph}
\end{equation}
has integral coefficients.  The sum is finite and its denominators
involve only $p$.  If the path through $A_0$ ends at exponent $s_0$ and
its successive $J$ steps end at $s_1,\ldots,s_\ell$, then the exterior
sets in any nonzero product are disjoint.  There can be at most one
exceptional direction in the entire product.
Lemma~\ref{sm:c:path-bound} bounds its valuation below by
\begin{equation}
 \begin{split}
 m+\sum_{i=1}^{\ell}\frac{s_{i-1}+s_i}{2}
   -\sum_{i=0}^{\ell}s_i-\frac12
 &=m-\frac{s_0+s_\ell}{2}-\frac12\\
 &\geq-\frac12.
 \end{split}
\end{equation}
The valuation is an integer and is therefore nonnegative.

Replace $V$ by the graph
$v\mapsto(v,-B_0^{-1}A_0v)$, leaving $L$ fixed.  This integral change of
basis has degree zero.  In the new differential the upper left block
vanishes and the upper right block is $B_0$.  Squaring the differential
and using injectivity of $B_0$ shows that both lower blocks vanish.

It remains to reduce $B_0$ to $P$.  In increasing exterior degree,
eliminate a term $q=J_{u,s;I}\eta_I$.
Equation~\eqref{sm:c:J-bound}, together with integrality of the valuation,
implies
\begin{equation}
 p^{\min\{s,u\}}\mid J_{u,s;I}.
\end{equation}
If $u\leq s$, subtract the target column times $q/p^u$ on the right
from the source column.  If $s<u$, subtract the source row multiplied
by $q/p^s$ on the left from the target row.  These are invertible
degree-zero changes of basis in $L$ and $V$, respectively, since the exterior
degree of a $J$ entry equals its layer drop.

New terms have higher exterior degree.  Each is a composite through an
intermediate exponent $v$, divided by $p^v$.  Overlapping exterior sets
give zero. For disjoint exterior sets we have
\begin{equation}
 \frac{s+v}{2}-\epsilon(I_1)
 +\frac{v+u}{2}-\epsilon(I_2)-v
 =\frac{s+u}{2}-\epsilon(I_1\cup I_2).
\end{equation}
Thus the bound~\eqref{sm:c:J-bound} is preserved throughout.  Exterior
degree is bounded by $D$, so elimination terminates.  All the changes
of basis commute with $\partial_K$ by their total degree.  The resulting
complex is the direct sum of the layer resolutions over
$S$.  Summing the prime-power components proves
Theorem~\ref{sm:c:upper-bound}.

% =======================================================================
% I. Split integral profile and nonsplit native profile
% =======================================================================
\section{Example --- A split integral profile with a nonsplit native profile}
\label{sm:finite-coefficient-witness}

Can a code decompose into toric codes at its original cell even when
its native profile does not split? We give a three-dimensional example.
We keep $\Lambda$ fixed throughout. The four-level code in the
Introduction, studied in Sec.~\ref{sm:d:constant-gsd}, is a different
example in which we vary the cell.

\emph{The checks.}
Put a four-level qudit on each face and edge of the cubic lattice,
giving six qudits per cell. Here $R=S_4=\Z_4[\Lambda]$.
Let $K^j=\bigwedge^j R^3$, with
$d_j u=\sum_{i=1}^3(x_i-1)e_i\wedge u$ for $u\in K^j$, where the $x_i$
generate $\Lambda$. The physical labels form $K^2\oplus K^1$ in face
and edge order. Take
\begin{equation}
 \varphi_X=\begin{pmatrix}d_1&0\\2I&-d_0\end{pmatrix},
 \qquad
 \varphi_Z^\dagger=\begin{pmatrix}d_2&0\\2I&-d_1\end{pmatrix}.
 \label{sm:ququart-checks}
\end{equation}
The blocks $2I$ couple the face and edge qudits.

\emph{Why the code is topological.}
The product $\varphi_Z^\dagger\varphi_X$ vanishes since $d^2=0$.
The sequence $x_1-1,x_2-1,x_3-1$ is regular in $R$ since
each relation is monic in a new variable. The Koszul complex and its
adjoint are therefore exact at the two middle terms. We check both
kernels in Eq.~\eqref{eq:exactness} explicitly.
\begin{itemize}
\item If $\varphi_Z^\dagger(A,B)=0$, then $d_2A=0$ and $2A=d_1B$.
Write $A=d_1u$. Now $d_1(2u-B)=0$, so $2u-B=d_0v$.
Hence $(A,B)=\varphi_X(u,v)$.
\item If $\varphi_X^\dagger(A,B)=0$, then $d_0^\dagger B=0$ and
$d_1^\dagger A+2B=0$. Write $B=-d_1^\dagger t$.
Now $d_1^\dagger(A-2t)=0$, so $A-2t=d_2^\dagger s$.
Hence $(A,B)=\varphi_Z(s,t)$.
\end{itemize}

\emph{Computing both sectors.}
The two check maps in Eq.~\eqref{sm:ququart-checks} are the arrows
into and out of degree zero in
\begin{equation}
 C^j=K^{j+2}\oplus K^{j+1},\qquad
 \delta(A,B)=(dA,2A-dB).
\end{equation}
Write $C^\#$ for the complex with degrees reversed and arrows replaced
by their adjoints. Each Koszul row of $C$ has cohomology only at $K^3$,
where setting $x_i=1$ gives $\Z_4$. In $C^\#$ the same statement holds
at the dual of $K^0$. Projecting each row onto its cohomology commutes
with the coupling $2I$, so it gives a quasi-isomorphism of each of the
two complexes to
\begin{equation}
 T=\bigl[\,\Z_4\xrightarrow{\ 2\ }\Z_4\,\bigr]
 \quad\text{in degrees 1 and 2, with trivial translations.}
\end{equation}
Thus the terms of $C$ and $C^\#$ in degrees $-2,-1,0$ give finite free
resolutions of length two over $R$ for $M_X$ and $M_Z$, respectively.
Dualizing these resolutions and keeping positive degrees gives
\begin{equation}
 \Prof_X(\Code)\simeq_R C^\#\simeq_R T,\qquad
 \Prof_Z(\Code)\simeq_R C\simeq_R T .
\end{equation}
Each sector has one $\Z_2$ layer in each of degrees 1 and 2.
Write $L=\Z_2[-1]\oplus\Z_2[-2]$ for their direct sum.

\emph{What changes over the integers?}
The gluing of the two layers of $T$ is represented by
\begin{equation}
 0\longrightarrow\Z_2\xrightarrow{\,1\mapsto2\,}\Z_4
 \xrightarrow{\ 2\ }\Z_4\longrightarrow\Z_2\longrightarrow0 .
\end{equation}
Forget translations. This sequence represents the generator of
$\Ext^2_{\Z_4}(\Z_2,\Z_2)\cong\Z_2$, as seen from the periodic free
resolution with every differential equal to $2$. For the two sectors
together the gluing is the $2\times2$ identity over $\mathbb F_2$.
Changing the basis in either layer preserves its rank, even if the
basis change mixes the two sectors.

Over $\Z$ the same extension vanishes because $\Ext^2_\Z(\Z_2,\Z_2)=0$.
Translations act trivially on the complex $T$ itself, so restriction
along the augmentation $S\to\Z$ carries this splitting to $S$. Thus
$\F_X(\Code)\simeq_S\F_Z(\Code)\simeq_S L$, and for the total profiles
\begin{equation}
 \Prof(\Code)\not\simeq_R L^{\oplus2},\qquad
 \F(\Code)\simeq_S L^{\oplus2}.
 \label{sm:total-splitting}
\end{equation}

\emph{The toric target and the comparison modulus.}
Since $\F_X$ splits, Theorem~\ref{thm:recognition} gives
a decomposition into $\TC_1(\Z_2)\otimes\TC_2(\Z_2)$
without enlarging the cell. The toric pair has native $X$ profile $L$.
We have $T\not\simeq_{S_4}L$, but $T\simeq_{S_8}L$ by
Lemma~\ref{lem:witness} with $N_1=4$ and $N_2=2$.
Here eight is the smallest multiple of four that witnesses agreement of
the profiles. This calculation imposes no lower bound on gate dimension.

\emph{Why a $\Z_4$-Clifford circuit cannot implement this decomposition.}
Fix the cyclic four-level Pauli structure. Embedding
$\TC_1(\Z_2)\otimes\TC_2(\Z_2)$ via Eq.~\eqref{eq:embedding} gives total
native profile $L^{\oplus2}$ over $R=S_4$ by Eq.~\eqref{eq:thickprofile}
and its $Z$ counterpart. By Eq.~\eqref{eq:exactness}, finitely supported
Pauli labels modulo those fixing the vacuum up to phase form
$M_X\oplus M_Z$. Any $\Lambda$-covariant Clifford unitary identifies
these quotients $R$-linearly, even if it mixes sectors, while periodic
product-state ancillas add only summands induced from finite
$\Z_4$-modules---copies of $R$ or $R/2R$, both with vanishing higher
$\Ext$ into $R$. Such a stable Clifford circuit therefore preserves
$\Prof$, contradicting Eq.~\eqref{sm:total-splitting}.

% =======================================================================
% J. Counterexample
% =======================================================================
\section{Counterexample --- Noninvariance of excitation profiles under FDLUs}
\label{sm:scope}
\label{sm:e:noninvariance}

Do the converses of Corollary~\ref{cor:native} and
Theorem~\ref{thm:integral} hold, or does Theorem~\ref{thm:recognition}
extend beyond a toric target? Below we construct a six-dimensional
counterexample, the \emph{Toffoli-twisted pair} of topological qubit CSS
codes $(\mathcal C_0,\mathcal C_1)$, in which a circuit connects two
codes with distinct nonsplit integral $X$ profiles. We also distinguish
the total profiles without requiring an isomorphism to respect the two
sectors. An isomorphism of native profiles would restrict to an integral
one, so the pair disproves both converses and shows that
Theorem~\ref{thm:recognition} requires a toric target.

\begin{proposition}[Toffoli-twisted pair: integral-profile noninvariance]\label{sm:e:counterexample}
There exist two topological qubit CSS codes $\mathcal C_0,\mathcal C_1$ on
$\Lambda=\mathbb Z^6$ with identical excitation layers in each sector.
In either sector these have dimensions $(1,2,3,2,1)$ in degrees
$1,\ldots,5$, and translations act trivially on every layer.
An ancilla-free FDLU of uniform depth and range satisfies
\begin{equation}
 V \Pi_{0\sigma}V^\dagger=\Pi_{1\sigma},\qquad\sigma=X,Z,
\end{equation}
on every finite periodic quotient. The circuit admits a uniformly local
path preserving primitive translations. Both integral $X$ profiles are
nonsplit. At this cell,
\begin{equation}
 \F_X(\Code_0)\not\simeq_S\F_X(\Code_1),\qquad
 \F(\Code_0)\not\simeq_S\F(\Code_1).
\end{equation}
\end{proposition}

\paragraph{Construction.}
Put $S=\mathbb Z[\Lambda]$, $R=S_2=S/(2)$, $u_i=1+x_i$ and
$k=R/(u_1,\ldots,u_6)=\mathbb F_2$. With $|e_i|=1$ and $|t|=-1$,
let $K$ be the exterior algebra over $R$ (writing
$e_{i_1\cdots i_r}=e_{i_1}\wedge\cdots\wedge e_{i_r}$) and set
\begin{align}
 K&=\bigwedge\nolimits_R(e_1,\ldots,e_6),\qquad C=K[t]/(t^3),\\
 (A_1,\ldots,A_9)
   &=(u_1e_1,\ldots,u_6e_6,te_{12},te_{34},te_{56}),\\
 d&=\sum_i A_i,\qquad T=\sum_{i<j}A_iA_j.
\end{align}
The $A_i$ commute and square to zero. Define
\begin{gather}
 L_\alpha^j=C^j\oplus C^{j+1}\oplus C^{j+2},\\
 D_\alpha=\begin{pmatrix}d&0&0\\\alpha T&d&0\\0&\alpha T&d\end{pmatrix},
 \quad\alpha=0,1.
\end{gather}
These are complexes. Put qubits in $L_\alpha^1$ and use
$\varphi_{\alpha X}=D_\alpha^0$ and
$\varphi_{\alpha Z}=(D_\alpha^1)^\dagger$.
The physical module has $41+50+41=132$ qubits per cell. Equivalently,
$L_\alpha=C[z]/(z^3)$ with $|z|=-1$ and differential $d+\alpha zT$.
The twist $zT$ couples the three otherwise independent blocks of
$D_0$. We call the pair Toffoli-twisted because the circuit below
realizes this coupling using only local Toffoli and CNOT gates.

\paragraph{The full-projector circuit.}
For this argument split $u_ie_i$ into $e_i,x_ie_i$, in that order. Their
product is zero, so the fifteen monomial moves $m_i$ give the same $d,T$.
Each move preserves the pointwise product $\odot$ of bit arrays. Set
\begin{align}
 H(a,b)&=\sum_{i<j}m_ia\odot m_jb,\qquad\gamma(a)=H(a,a),\\
 Q(a)&=\sum_{\{I,J\}\ {\mathrm{crossing}}}m_Ia\odot m_Ja.
\end{align}
Here $I,J$ are two-element subsets, $m_I=\prod_{i\in I}m_i$.
List ordered two-step paths lexicographically by last move and then first
move. Each unordered pair appears twice. Its two occurrences define an arc,
and two arcs cross when their endpoints alternate. Retain move labels
when periodization identifies inputs. Writing
$\Delta f(a,b)=f(a+b)+f(a)+f(b)$, one has
\begin{align}
 \Delta\gamma(a,b)&=da\odot db+d(a\odot b),\label{sm:e:carry-polar}\\
 dH(a,b)+H(da,db)&=T(a\odot b)+\Delta Q(a,b),\label{sm:e:carry-cross}\\
 d\gamma(a)+\gamma(da)&=Ta,\label{sm:e:carry-first}\\
 dQ(a)+Q(da)&=T\gamma(a).\label{sm:e:carry-second}
\end{align}
For the first identity separate equal and unequal move labels. In the
expanded two-step row, equal last moves give $dH$ and different last
moves give $H(da,db)$. An arc pairs with itself once. Distinct arcs
contribute with odd parity exactly when they cross. This proves the
second identity, whose diagonal gives the third.

For the last identity let $B=dQ+Qd+T\gamma$. Applying $d$ to
\eqref{sm:e:carry-cross}, adding the same identity at $(da,db)$,
and using \eqref{sm:e:carry-polar} gives $\Delta B=0$.
To test an output $w$, write $f(I)=(m_Ia)_w$ for all subsets of move
labels. The map $a\mapsto f$ preserves pointwise products and intertwines
each $m_i$ with the shift $s_i$ defined by
\begin{equation}
 (s_if)(I)=\begin{cases}f(I\cup\{i\}),&i\notin I,\\0,&i\in I.\end{cases}
\end{equation}
These shifts commute, square to zero and preserve pointwise products, so
the same linearity argument holds for arbitrary $f$. At the empty set only
three-element subsets enter $B(f)$. On an indicator of one such subset,
$dQ$ and $T\gamma$ vanish because each product reads distinct subsets.
For $i<j<k$, label the pairs $ij,ik,jk$ by $1,2,3$, respectively:
their endpoints occur in the order $1,2,1,3,2,3$, so arc~$2$ crosses
both other arcs while arcs~$1$ and~$3$ do not cross, and the two
contributions to $Qd$ cancel over $\mathbb F_2$. Hence $B=0$.

The triangular bijection
\begin{equation}
 \Phi(a,b,c)=(a,b+\gamma(a),c+\gamma(b)+Q(a))
\end{equation}
satisfies $D_1\Phi=\Phi D_0$. For $r=(a,b,c)$ and
$v=(w,u,h)\in\ker D_0$, the polarization identities also give
\begin{equation}
 \Delta\Phi(r,v)=D_1(0,a\odot w,b\odot u+H(a,w)).
\end{equation}
The first identity matches zero syndromes and maps
$B_0=\operatorname{im}D_0^0$ onto $B_1=\operatorname{im}D_1^0$.
The second maps every coset $r+B_0$ onto $\Phi(r)+B_1$, including
nonzero syndromes. Thus $V|r\rangle=|\Phi(r)\rangle$ transports the
full $Z$ projector and the normalized $X$ orbit average.
Update $c$ before $b$. Each stage is a product of commuting local
Toffoli gates with controls and targets in different registers;
coincident controls reduce to a CNOT. Bounded overlap gives finite
depth by coloring. Identical commuting local logarithms on all
translates give the required $\Z^6$-invariant path, with no added qubits.
The same local rule on the infinite lattice thus gives
$\Code_0\sim_{\mathrm{st},\Z^6}\Code_1$ by Sec.~\ref{sm:vacuum}.

\paragraph{Exactness and profiles.}
The $t$-filtration has quotients $K[s]$, $s=0,1,2$, with one copy of
$k$ in degree $6-s$. All connecting maps vanish by degree, hence
$H^j(C)=k$ for $j=4,5,6$ and zero otherwise. The identities for $\Phi$
give additive translation-equivariant isomorphisms on finite-support
cohomology. Thus the cohomology of both $L_\alpha$ is
$(k,k^2,k^3,k^2,k)$ in degrees $2,\ldots,6$ and zero elsewhere.

Write $Y^\#=\operatorname{Hom}_R(\overline Y,R)$ with reversed degrees.
The coefficient of $t^2z^2e_{123456}$ pairs complementary monomials,
giving $L_\alpha^\#\cong\overline{L_\alpha}[2]$.
The vanishings $H^1L_\alpha=H^{-1}L_\alpha^\#=0$ give both local
exactness conditions. Resolving the check cokernels by the exact tails
and dualizing yields
\begin{equation}
 \Prof_X(\Code_\alpha)\simeq_R\overline{L_\alpha}[1],
 \qquad \Prof_Z(\Code_\alpha)\simeq_R L_\alpha[1].
\end{equation}

\paragraph{A nonlinear boundary that is not a linear boundary.}
Put $\omega_1=e_{12}$, $\omega_2=e_{34}$, $\omega_3=e_{56}$,
$\omega=\sum_i\omega_i$, and $\eta=\sum_{i<j}\omega_i\omega_j$.
For a matched pair $\{i,j\}$, projection $N_i$ onto wedges containing
$e_i$ obeys $dN_i+N_id=u_ie_i+te_{ij}$. Thus all three moves belonging
to one matched pair have the same class in the endomorphism cohomology
of $C$. Products of classes within a pair vanish since $e_{ij}^2=0$. Two different pairs contribute
nine equal terms. Therefore
\begin{equation}
 [T]=[t^2\eta]\quad\text{in }H^2\operatorname{Hom}_R^\bullet(C,C).
\end{equation}
Use the formal-Hom comparison of Lemma~\ref{sm:c:constant-hom} to
restrict to matrices of constant wedge multiplications between the
summands $t^sK$. This is a comparison of complexes of $k$-vector spaces,
not an $R$-linear inclusion of the constant-wedge algebra. Filtering by
row minus column, including negative differences, reduces the claim
entrywise to the single-layer comparison because the twist $[t\omega,-]$
raises this finite filtration. A boundary in this constant-matrix complex
has its $(2,0)$ entry in $\omega\bigwedge^2k^6$. But
\begin{equation}
 \omega^2=0,\qquad\omega\eta=e_{123456}\ne0.
\end{equation}
Hence $\eta\notin\omega\bigwedge^2k^6$ and $[T]\ne0$.

\paragraph{Distinguishing the integral profiles.}
Let $J=L_1/(z^2)$. Lift the move matrices in the monomial basis to $S$ with unsigned
coefficients (so the lifted moves still commute and square to zero), giving $\widehat d^2=2\widehat T$. On free $S$-modules
with the same bases set
\begin{equation}
 P^j=\widehat C^j\oplus\widehat C^{j+1},\qquad
 \nabla=\begin{pmatrix}\widehat d&2\\-\widehat T&-\widehat d\end{pmatrix}.
\end{equation}
Then $\nabla^2=0$ and $P/2P=J$. Projection $(v,w)\mapsto v\bmod2$
is a quasi-isomorphism $P\to C$, since $(2a,b)\mapsto(0,a)$ contracts
its kernel. Reduction $P\to J$ therefore splits $J\to C$ in $\Dcat(S)$,
giving $J\simeq_S C\oplus C[1]$.

For the complexes below define
\begin{equation}
 b(Y)=\dim_k\operatorname{Hom}_{\Dcat(S)}(P,Y)
 =\dim_kH^0\operatorname{Hom}_R^\bullet(J,Y).
\end{equation}
Finiteness follows by filtering by the finitely many source degrees
and using finite cohomology of the target. Apply
$\operatorname{Hom}_R^\bullet(J,-)$ to the degreewise split sequence
$0\to C[2]\to L_1\to J\to0$. The connecting map sends
$\operatorname{id}_J$ to $(a,b)\mapsto Tb$. Restriction to
$C[1]\subset J$ detects the nonzero class $[T]$. Thus
\begin{equation}
 b(L_1)<b(C[2])+b(J)=b(L_0).
\end{equation}
This distinguishes the two integral $Z$ profiles. Translation inversion
is an equivalence of $\Dcat(S)$, so the integral $X$ profiles also differ.

\emph{Allowing the sectors to mix.}
After restriction to $S$ we have
$\F(\Code_\alpha)[-1]\simeq_S L_\alpha\oplus\overline{L_\alpha}$.
Apply $\Hom_{\Dcat(S)}(P,-)$ to the translation-inverted triangle
$\overline C[2]\to\overline{L_1}\to\overline J\to\overline C[3]$.
Exactness and the splitting of $J$ give
\begin{equation}
 b(\overline{L_1})\le b(\overline C[2])+b(\overline J)
 =b(\overline{L_0}).
\end{equation}
Adding this bound to the strict inequality for $L_1$ gives
$b(\F(\Code_1)[-1])<b(\F(\Code_0)[-1])$. Thus even the total
integral profiles differ. Product ancillas in $|0\rangle$ or
$|+\rangle$ have zero profile in both sectors and leave this
distinction intact.

\paragraph{Why neither integral $X$ profile splits.}
On the primitive one-cell torus, $D_0=t\omega$. Multiplication by
$\omega$ in wedge degrees $0,\ldots,4$ has ranks $(1,6,14,6,1)$.
In degree two the twelve cross-pair monomials have independent images
and the three matched pairs contribute rank two. Degree one is
injective, and complementary wedges give the remaining ranks.
The incoming and outgoing maps at $L_0^1$ therefore both have
rank $47$. The circuit preserves the degeneracy at this period,
so for both codes
\begin{equation}
 \dim_k G(\Lambda)=132-2\cdot47=38,\qquad
 \dim_k W=\binom61+2\binom62+3\binom63+2\binom64+\binom65=132.
\end{equation}
Equation~\eqref{sm:finite-test} rules out splitting of $\F_X$ for either code.
\hfill$\square$

% =======================================================================
% K. Physical duality and its consequences
% =======================================================================
\section{Physical duality and its consequences}
\label{sm:duality}

In a topological CSS code on the infinite lattice, every finitely supported
$Z$ Pauli that commutes with all $X$ checks is a product of $Z$ checks up to phase.
Does the $X$ \emph{profile} alone determine the $Z$ profile?
After reversing degrees, $\F_X\oplus\F_Z$ is quasi-isomorphic to
the Pauli fusion complex~\cite[Sec.~3B]{shirley2026}; for the
corresponding sector duality, see
Ref.~\cite[Theorem~3.11 and Remark~3.12]{wickenden2026}. We give a
direct proof over both coefficient rings.
As in Sec.~\ref{sec:result}, fix $N\ge2$ and write $S=\Z[\Lambda]$,
$R=\Z_N[\Lambda]$ and $\mathbb D_T C=\RHom_T(\overline C,T)$.

\begin{proposition}[Physical duality]\label{prop:physical-duality}
For a topological CSS code over $R$,
\begin{equation}
 \Prof_Z\simeq_R\mathbb D_R\Prof_X,\qquad
 \F_Z\simeq_S(\mathbb D_S\F_X)[1].
\end{equation}
Both hold with $X$ and $Z$ interchanged.
\end{proposition}

\begin{proof}
We first check biduality without assuming a finite free resolution over $R$.
For a bounded complex $C$ of finitely generated $R$-modules, the shifts
in Eq.~\eqref{eq:change-rings} cancel on dualizing twice.
Thus $C\to\mathbb D_R^2 C$ restricts to the evaluation map over $S$,
an isomorphism since $S$ has finite global dimension.
Restriction leaves cohomology unchanged, so the original map is an isomorphism.

Put $P=R^\nu$, $I_X=\im\varphi_X$ and $I_Z=\im\varphi_Z$.
Local exactness identifies the degree-zero part of each dual with
the opposite checks, $H^0(\mathbb D_R M_X)=I_Z$ and
$H^0(\mathbb D_R M_Z)=I_X$.
Dualize the sequence $0\to I_Z\to P\to M_Z\to0$ and the truncation
triangle $I_Z\to\mathbb D_R M_X\to\Prof_X\to I_Z[1]$. Using biduality
and the physical basis of $P$ gives a map of triangles
\[
\begin{array}{ccccc}
 \mathbb D_R M_Z &\longrightarrow& P   &\longrightarrow& \mathbb D_R I_Z\\
 \downarrow && \downarrow && \Vert\\
 \mathbb D_R\Prof_X &\longrightarrow& M_X &\longrightarrow& \mathbb D_R I_Z .
\end{array}
\]
The middle arrow is the quotient by $I_X$. The right square commutes
by naturality of evaluation. In physical terms, a $Z$ check gives the
same phase on labels that differ by an $X$ shift.

The top row gives $\ker(P\to H^0(\mathbb D_R I_Z))=I_X$, so the
induced map from $M_X$ is injective. The bottom row then gives
$H^{\le0}(\mathbb D_R\Prof_X)=0$. The maps from $P$ and $M_X$ have the
same image, so the left arrow induces an isomorphism in degree one,
and the two rows agree in all higher degrees. This identifies
$\mathbb D_R\Prof_X\simeq_R\tau_{\ge1}\mathbb D_R M_Z=\Prof_Z$,
including the gluing. Equation~\eqref{eq:change-rings} gives the integral identity.
Interchange $X$ and $Z$ for the reverse identity.
\end{proof}

\begin{corollary}[Equivalence of sector comparisons]\label{cor:sector-comparison}
Let $\Code,\Code'$ be topological CSS codes on $\Z^D$ with $\Z_{N_1}$ and $\Z_{N_2}$ qudits and a common choice of cell $\Lambda$. Even for infinite excitation layers,
\begin{equation}
 \F_X(\Code)\simeq_S\F_X(\Code')
 \quad\Longleftrightarrow\quad
 \F_Z(\Code)\simeq_S\F_Z(\Code').
\end{equation}
The same equivalence holds for the native profiles over a common coefficient ring.
\end{corollary}

\begin{proof}
Apply $\mathbb D_S(-)[1]$ to either isomorphism and use
Proposition~\ref{prop:physical-duality}. For native profiles,
Lemma~\ref{lem:coinduction} lets us dualize both codes over the
same $S_N$.
\end{proof}

\begin{corollary}[Complementary layers and simultaneous splitting]\label{cor:simultaneous-splitting}
Let $\Code$ be a topological CSS code on $\Z_N$ qudits.
If the layers in one sector are finite and fixed pointwise by $\Lambda$,
then so are those in the other sector, and
\begin{equation}
 E_Z^{D-j}\cong\widehat{E_X^j},\qquad
 \F_X\text{ splits}\ \Longleftrightarrow\
 \F_Z\text{ splits}\ \Longleftrightarrow\ \F\text{ splits},
\end{equation}
where $\widehat A=\Hom_\Z(A,\mathbb Q/\Z)$ and $\F=\F_X\oplus\F_Z$.
\end{corollary}

\begin{proof}
Take the given sector to be $X$. The Koszul resolution on the translation
differences $x_i-1$ gives $\RHom_S(\Z,S)\simeq_\Z\Z[-D]$.
For a finite layer $A$ with trivial translations,
$\RHom_\Z(A,\Z)\simeq_\Z\widehat A[-1]$. Adjunction along $S\to\Z$ gives
\begin{equation}
 (\mathbb D_S(A[-j]))[1]\simeq_S\widehat A[-(D-j)].
\end{equation}
By Proposition~\ref{prop:physical-duality} we can compute $\F_Z$ by dualizing
the successive truncations $\tau_{\le j}\F_X$ and shifting by one.
The new layer in degree $j$ contributes
a dual layer in degree $D-j$, below all previously dualized layers.
The long exact sequences give the stated layer formula even when the layers
are glued. A splitting of either sector dualizes to a splitting of the other.

If both sectors split, their direct sum splits. Conversely, a splitting of $\F$
gives maps $H^j(\F)[-j]\to\F$ that we can normalize to induce the identity in degree $j$.
Restrict each map to $E_X^j[-j]$ and project its target onto $\F_X$.
Their sum induces an isomorphism in every degree, so it splits $\F_X$
even if the original splitting mixes the sectors.
\end{proof}

% =======================================================================
% L. Stable equivalence on the infinite lattice
% =======================================================================
\begingroup
\section{Stable FDLU equivalence on the infinite lattice}
\label{sm:vacuum}

\emph{Locality and the gap.}
The gates $U_{j,x}$ may vary with $x$ or equal $I$. Only gates in the
finite causal cone of a local observable $O$ enter $\alpha(O)=UOU^\dagger$.
Each round enlarges the support by at most $2r_0$.
Turn on one round at a time, replacing each gate $U_{j,x}=e^{iH_{j,x}}$
by $e^{itH_{j,x}}$ for $0\le t\le1$~\cite{chenguwen2010}; for a
$\Lambda$-invariant FDLU, choosing $H_{j,x}=\tau_x(H_{j,0})$ makes this
evolution $\Lambda$-invariant on the infinite lattice and on every
compatible torus.
The action on each local $O$ is norm continuous. Conjugating a gapped
parent Hamiltonian term by term keeps its range bounded and its gap
fixed. The endpoint is a parent Hamiltonian for the output vacuum.

\smallskip
\emph{What must the circuit preserve?}
Vacuum expectations include all product-state ancillas, each fixed
by a clock check in a suitable on-site basis.
Equation~\eqref{eq:equivalence} asks that measuring the image of each input
check in the output vacuum give $+1$ with certainty. Indeed, for a unitary $v$,
$\langle v\rangle=1$ implies $\langle(v-I)^\dagger(v-I)\rangle=0$.
The toric factors need not be periodic. Each $UsU^\dagger$ involves only finitely
many toric factors, even when the definition allows an infinite stack.
The check test is equivalent to
\begin{equation}
 \langle\alpha(O)\rangle_{\Code'}=\langle O\rangle_\Code
 \qquad\text{for every local observable }O .
 \label{sm:vacuum-equality}
\end{equation}

\smallskip
\emph{Why does checking the input generators suffice?}
The phase-free CSS checks admit a common $+1$ state.
On a finite region $B$ of Hilbert space dimension $d_B$, its density
matrix is
\begin{equation}
 \rho_B=\frac{1}{d_B}\sum_{s\in\mathcal S(B)}s ,
\end{equation}
where $\mathcal S(B)$ consists of all finite products of checks
supported as a whole in $B$. The individual checks may extend outside
$B$. This sum is proportional to the common $+1$ projector. Only
the identity contributes to the trace. Partial trace over any subset
of $B$ gives the same formula on the remaining sites.

For uniqueness, consider any state $\omega$ satisfying all checks.
For each check $s$, Cauchy--Schwarz and $\omega((s-I)^\dagger(s-I))=0$
give $\omega(s^\dagger O s)=\omega(O)$. A Pauli that fails to commute with a check
therefore has zero expectation. By Eq.~\eqref{eq:exactness}, every other
finitely supported Pauli is a finite product of checks up to a scalar
phase, which fixes its expectation. Local Paulis span each finite
matrix algebra. Thus the pulled-back output state in
Eq.~\eqref{eq:equivalence} is the input vacuum. Equation~\eqref{sm:vacuum-equality}
gives the reverse test for $U^\dagger$. Two circuits compose after
adding the ancillary registers needed by the other circuit.

\smallskip
\emph{What does the choice of cell impose?}
For $\sim_{\mathrm{st},\Lambda}$ we repeat the ancillary states in every
cell and require
\begin{equation}
 \alpha(\tau_v O)=\tau'_v\alpha(O)
 \qquad(v\in\Lambda)
 \label{sm:covariance}
\end{equation}
for the input and output translations $\tau_v,\tau'_v$.
The full circuit may satisfy Eq.~\eqref{sm:covariance} even if individual
rounds break translation symmetry. A $\Lambda$-invariant FDLU preserves
translations in every round. For this distinction and the comparison of
code states by such circuits, see Ref.~\cite[Defs.~4.2, 4.3, and 4.8]{wickenden2026}.
The relation
$\sim_{\mathrm{st}}$ alone imposes no translation requirement.
For a fixed-cell toric target, translations shift cells within each factor.
A compatible torus has period lattice $\Gamma\subseteq\Lambda$ of finite index.

\smallskip
\emph{Passing to a large torus.}
For every sufficiently large integer $r$, Eq.~\eqref{sm:covariance}
lets us define the action on $\Z^D/(r\Lambda)$.
Lift one cell to the infinite lattice, apply $\alpha$ to its matrix
algebra and reduce the image modulo $r\Lambda$. Covariance makes the
result independent of the lift. Images of distinct cells commute.
Nearby cells and their images lift together, and distant cells have
disjoint images. The maps thus extend to the tensor product.
The same construction for $\alpha^{-1}$ gives the inverse, since
both compositions can be checked on one cell in a bounded neighborhood.
The resulting isomorphism of finite matrix algebras is implemented
by a unitary $W_r$. Conjugation in either direction increases supports
by a distance bounded independently of $r$.

Every torus code state agrees with the vacuum on balls of fixed radius
once $r$ is large. A Pauli on such a ball either violates a nearby
check or has a finite check expression on the infinite lattice that
reduces to the torus. There are finitely many labels up to translation,
so one size threshold suffices. Hence for every output code state
$|\psi'\rangle$, the vector $W_r^\dagger|\psi'\rangle$ satisfies every input check
by Eq.~\eqref{eq:equivalence}. The reverse test gives the opposite inclusion.
Thus
\begin{equation}
 W_r(\Pi_{\Code,r}\otimes \Pi_{\rm in})W_r^\dagger
       =\Pi_{\Code',r}\otimes \Pi_{\rm out},
 \qquad \Pi_{\Code,r}=\Pi_X\Pi_Z .
 \label{sm:torus-transport}
\end{equation}
Here $\Pi_X,\Pi_Z$ impose all checks of the respective types on the torus,
and $\Pi_{\rm in},\Pi_{\rm out}$ fix the repeated product states.
For necessity, Sec.~\ref{sm:recovery} uses only this identity and the two
support bounds, with no assumption on the circuit depth of $W_r$.

\smallskip
\emph{Returning to the infinite lattice.}
Our constructions use the same translated gate rules at every size.
For any fixed check, take a torus large enough to contain its causal
cone without identifications. The projector identities give expectation $+1$
for the transported check on that torus and hence in the infinite
vacuum. An arbitrary nonperiodic circuit need not descend to a torus.
\par\endgroup
\end{document}